\documentclass[10pt,aps,prb,showpacs,superscriptaddress,floatfix,nofootinbib]{revtex4-2}

\pdfoutput=1
\usepackage[utf8]{inputenc}
\usepackage[english]{babel}
\usepackage[T1]{fontenc}
\usepackage{physics} % contains things like abs, Tr, and bra-ket notation
\usepackage{csquotes}
\usepackage{graphicx}
\usepackage{bbm}

\usepackage{amsmath,amsfonts}
\usepackage{bbm} % mathbb for lowercase (call with \mathbbm{})

\usepackage{booktabs} % for table lines
\usepackage[table,xcdraw]{xcolor} % coloured cells in table

\usepackage{subcaption} % For the subfigures/minipage captions
\usepackage[dvipsnames]{xcolor}
\usepackage[colorlinks=true]{hyperref}
\usepackage[capitalise]{cleveref}
\Crefname{app}{Appendix}{Appendices} % Makes \label[app]{ref} appear as Appendix <blah> rather than Section <blah>

\usepackage{multirow}

\usepackage{listings}

\usepackage{bm} 

\usepackage{xcolor}
\usepackage[normalem]{ulem}

\renewcommand{\vec}[1]{\bm{#1}}
\newcommand{\dul}[1]{\underline{\underline{#1}}}

\begin{document}

\title{Unified Neural Ansatz for SU(2) Lattice Gauge Theory with Dynamical Fermions in 2+1 Dimensions}

\author{Thomas Spriggs}
\email{t.e.spriggs@tudelft.nl}
\affiliation{QuTech and Kavli Institute of Nanoscience, Delft University of Technology, 2628 CJ, Delft, The Netherlands}
\author{Simon Hands}
\affiliation{Department of Mathematical Sciences, University of Liverpool, Liverpool L69 3BX, United Kingdom}
\author{Juan Carrasquilla}
\affiliation{Institute for Theoretical Physics, ETH Zürich, 8093, Switzerland}
\author{Eliska Greplova}
\affiliation{QuTech and Kavli Institute of Nanoscience, Delft University of Technology, 2628 CJ, Delft, The Netherlands}
\author{Jannes Nys}
\affiliation{Institute for Theoretical Physics, ETH Zürich, 8093, Switzerland}

\begin{abstract}
Performing efficient numerical simulations of lattice gauge theories is a task fraught with challenges. The ability to simulate quarks and gluons, quantum spin liquids, and cuprate superconductors all call for controlled simulations of gauge theories with dynamical fermions, yet the path to real-time simulations in sign-problem-afflicted regimes is long and arduous. In this work we present a step forward in this direction: a unified neural network ansatz capable of representing the ground state of SU(2) lattice gauge theory with staggered fermions across the whole range of strong to weak coupling. By combining gauge-equivariant neural networks and a flexible family of fermionic variational states, we create an expressive ansatz for the wavefunction that respects the gauge freedom exactly, requires no truncation of the gauge fields, and can be used to efficiently compute observables on large lattices. Due to a principled construction, our ansatz agrees with exact solutions up to numerical precision, and thanks to favourable scaling, we present meson correlation functions on systems up to $28\times 28$ lattice sites. With an eye on bringing these simulations closer to the physical systems they represent, we show that even with staggered fermions there is an additive renormalisation to the fermion mass, and that the mass term in this theory is not natively parity invariant. We also show the effect of dynamical fermions on the Yang-Mills coupling through vacuum polarisation by comparing the ground state energies with the pure-gauge case. Our ansatz, therefore, not only possesses favourable scaling and flexibility, but also makes steps towards extracting physical parameters in sign-problem-affected regimes. 
\end{abstract}

\maketitle

\tableofcontents

\section{Introduction}

Gauge field theories arise in several different areas of physics as models describing strong and weak nuclear forces, electromagnetism, effective theories of quantum spin liquids, and many more. In many of these descriptions, rich phenomena occur as a result of interactions between gauge fields and fermions, phenomena that do not occur in the presence of either sector alone. There are, however, significant challenges simulating such interactions, especially in the regimes where perturbative methods fail. 

Lattice gauge theories (LGTs), that is, discrete versions of the continuum theories, are a particularly fruitful description of gauge theories that are amenable to robust and systematically improvable numerical simulations. Such simulations have been pivotal in high-energy and nuclear physics. Notable achievements include first-principles calculations of the hadron spectrum in QCD~\cite{Green:2026jgv} and related gauge theories proposed to model the Higgs sector~\cite{Lucini:2026aot}, exploration of the deconfining phase transition in QCD at non-zero temperature and baryon density~\cite{Ding:2026gao}, and more recently computation of the hadron vacuum polarisation contribution to the anomalous magnetic moment of the muon~\cite{Davies:2025pmx}.

Beyond applications in high-energy physics, 2+1$d$ gauge theories with fermions, the subject of this paper, are increasingly
important in effective descriptions of phenomena in condensed matter systems.
We distinguish between {\it irreducible}
formulations in which fermion fields $\psi,\bar\psi$  are described by two-component spinors, and {\it
reducible} models which invoke spinors with four components. In the former case, the fermion mass term 
changes sign under a discrete parity transformation which inverts the $x$-axis leaving $y$ and $t$ unchanged. As a result, quantum corrections induce a Chern-Simons term which endows gauge degrees of freedom with
mass. Such theories describe excitations with fractional statistics, and form
the basis for effective descriptions of the fractional quantum Hall
effect~\cite{Fradkin:1991wy}.
Reducible theories, by contrast, admit
parity-invariant fermion masses. The prototype model involving reducible fermions is
QED$_3$, an asymptotically-free theory with
non-trivial dynamics in the infra-red, investigated as a toy
model of walking technicolour~\cite{Pisarski:1984dj}. In condensed matter physics reducible fermions feature in effective
descriptions of the spin-liquid phase of quantum antiferromagnets~\cite{Wen:2002zz}, the
pseudogap phase of cuprate superconductors~\cite{Herbut:2002yq,Franz:2002qy}, surface states of topological insulators, and the electronic structure of layered materials such as graphene~\cite{Semenoff:1984dq,Khveshchenko:2001zz,Son:2007ja}.

When formulated on a lattice, a path integral approach can be applied to gauge theories, where measuring observables can be written as integrals over all possible configurations of the degrees of freedom (usually gauge fields and fermions). Such integrals are still intractable, however, due to the sheer number of dimensions in the integral. Formulating the theory on a Euclidean lattice -- where time becomes periodic and imaginary -- is one way to get a handle on computing observables: in this Euclidean formulation the exponentiated action acts as a valid probability distribution which makes one able to write such computations as an expectation value over a finite number of samples. Lattice field theory simulations have historically been performed in this regime, and when applied to non-relativistic theories this goes by the name quantum Monte Carlo (QMC). The Euclidean formulation has historically been the dominant tool for studying these theories. The wrinkle in this is that time is not imaginary. There are techniques for overcoming this obstacle, extracting scattering amplitudes despite not having access to real time~\cite{Luscher:1986pf,Luscher:1990ux}, for example, but even then there are two problems: lots of real-time and non-equilibrium physics cannot be accessed from Euclidean simulations, and the action is not always a real and valid probability distribution meaning that importance sampling can fail -- an issue known as the \textit{sign problem}~\cite{nagata2022finite, bauer2023quantum, alexandru2022complex, usqcd2019hot, troyer2005computational,Danzer:2009dk}.

Lattice gauge theories in the Euclidean regime are amenable to a plethora of machine learning techniques, with many focusing on improving the efficiency of sampling routines. Sampling is known to get significantly more costly as one approaches physical limits, caused by problems known as \textit{critical slowing down} and \textit{topological freezing} ~\cite{SCHAEFER201193,ALLES1996107,DELDEBBIO2004315}. Reviews of the contribution of machine learning to Euclidean LGT can be found in Refs~\cite{Cranmer:2023xbe,Aarts:2025gyp,Tomiya:2025quf}, with the main lines of development with applications in LGTs being in normalising flows~\cite{kanwar2020equivariant,PhysRevD.103.074504,Abbott:2023thq,PhysRevD.104.114507,Albergo:2022qfi,PhysRevD.106.074506,Abbott:2022hkm}, stochastic normalising flows~\cite{Bonanno:2025pdp,Bonanno:2026/Y,Bulgarelli:2024cqc}, and diffusions models~\cite{Vega:2025hgz,Aarts:2026zzr,Zhu:2025pmw,Vega:2026yl,Alharazin:2026lcb,Komijani:2026lan,Aarts:2026yim}. Despite this progress, however, the sign problem and the use of imaginary time still persists, and so whilst these improved sampling routines can be used alongside the method proposed in this work, one must leave the Euclidean spacetime to access a wider range of phenomena.

In light of these challenges, one can turn to the Hamiltonian formulation of LGTs. Pioneered by Kogut and Susskind~\cite{PhysRevD.11.395}, they enable one to remain in Minkowski spacetime and treat the theory as a quantum many-body problem. What one loses in return for real, continuous time, is a pre-defined probability distribution from which to sample to keep the size of the computation manageable. For some methods, this is not an issue. Digital and analogue quantum simulations of LGTs can be performed without sampling the gauge group, and have made great progress in the pure-gauge case~\cite{byrnes2006simulating,klco20202,a2022self,balaji2025quantumcircuitssu3lattice,ciavarella2022preparation,vlpv-n8dy,Xu:2026ibi,Mueller:2024mmk} and with the inclusion of fermions~\cite{martinez2016real,kokail2019self,d2025adiabatic,mil2020scalable,yang2020observation,zhou2022thermalization,schweizer2019floquet,gorg2019realization,atas20212,PRXQuantum.3.040316,Gonzalez-Cuadra:2024xul,Gyawali:2024tpz}, and the field is bolstered with many theoretical proposals~\cite{mathis2020toward,paulson2021simulating,bauer2023quantum,farrell2023preparations,farrell2023preparations2}, reviews~\cite{aidelsburger2022cold,Halimeh:2025vvp,banuls2020simulating,halimeh2025cold,zohar2022quantum}, and roadmaps~\cite{PRXQuantum.4.027001,DiMeglio:2023nsa}. The dimensionality of the systems is a limitation, currently, for quantum simulations, with fewer works beyond one spatial dimension~\cite{ciavarella2022preparation, balaji2025quantumcircuitssu3lattice,vlpv-n8dy,Gonzalez-Cuadra:2024xul,Gyawali:2024tpz,Xu:2026ibi,Mueller:2024mmk}. Tensor networks (TNs) are a classical approach to solving quantum many-body problems and have excelled in $(1+1)$-dimensional problems in condensed matter. When it comes to LGT in the Hamiltonian formalism, TNs also do not require sampling and have shown promise in low dimensional problems, both for pure gauge~\cite{emonts2023finding,knaute2024entanglement,xjvk-hks4} and finite density~\cite{haegeman2015gauging, buyens2014matrix,silvi2014lattice,byrnes2002density,pichler2016real,funcke2020topological,rico2014tensor,silvi2017finite,buyens2017finite,banuls2017density,ercolessi2018phase,magnifico2019symmetry,sala2018gaussian,banuls2017efficient,rigobello2021entanglement,angelides2023computing,schmoll2023hamiltonian,osborne2023probing,kebrivc2023confinement,belyansky2024high,papaefstathiou2025real,calajo2024quantum,felser2020two,magnifico2021lattice,Cataldi_2024,magnifico2020real,jha2026nonstabilizernessentanglement21dimensionalsu2,52gk-hh7y} (see reviews~\cite{banuls2018tensor,magnifico2024tensor,silvi2019tensor} for more details). However, just as for quantum simulations, there are not nearly as many works in higher dimensions~\cite{felser2020two, emonts2023finding, magnifico2021lattice, knaute2024entanglement,Cataldi_2024,balaji2025quantumcircuitssu3lattice,52gk-hh7y}. Beyond the difficulties in higher dimensions, both methods suffer from the same representation issue: to avoid tackling the infinite Hilbert space introduced by the continuous degrees of freedom, both methods apply some kind of reduction to the theory. Such a reduction can either come in the form of writing the LGT as a quantum link model~\cite{brower1999qcdquantumlink,HORN1981149,ORLAND1990647,PhysRevD.60.094502,CHANDRASEKHARAN1997455,PhysRevResearch.2.023015,byrnes2006simulating,PhysRevResearch.3.043209,bauer2023quantum} where the link variables that represent gauge fields are no longer unitary (a relic that must be removed before comparisons can be made with the original theory), or by truncating this continuous nature, either explicitly or by using a discrete subgroup of the gauge group~\cite{k9p6-c649, magnifico2024tensor, ercolessi2018phase,magnifico2020real}. 

To avoid any of these truncation issues we can return to the paradigm where importance sampling is used. The challenge is that to simulate LGTs in the Hamiltonian formulation, without truncations, one must learn a representation of the wavefunction. This wavefunction is what acts as the probability distribution used for sampling. Such a class of approaches, ones where one learns a representation of the wavefunction via sampling, goes by the name of variational Monte Carlo (VMC) and has a long history of addressing quantum many-body problems~\cite{becca2017quantum}. Initially, progress was made in LGTs using hand-crafted ans\"atze to represent physical wavefunctions of LGTs~\cite{PhysRevD.31.3201, chin1988exact,HEYS198519,Arisue:1982tt,HUANG1988733,Greensite:2003bk,Greensite:1979yn,Greensite:1987rg,Greensite:1988rr,Greensite:2010tm,Greensite:2011pj,Greensite:2013rva}. However, since the advent of neural networks as flexible function approximators, much work has gone into using them as ans\"atze for quantum wavefunctions under the name of neural quantum states (NQS). Since their inception, NQS have proven to be an efficient and flexible way to simulated quantum many body problems, in the context of condensed matter physics~\cite{Carleo:2016svm,Hibat-Allah:2020egr,chen2024empowering, viteritti2023transformer, Rende_2025, pescia2024message, kim2024neural, linteau2024phase, robledo2022fermionic, medvidovic2024neural, Spriggs_2025, Hernandes:2025buh, wu2024variational,Raikos:2026gwp,roth2025superconductivity,Rende:2026sme,roth2026largescaleneuralquantum,s3kd-bc4q,Rende:2026dzf,Mauron:2026qmi,sb8g-qvn6,2kq2-5g5q,graham2026nonabelianquantumhallstates,Viteritti:2026bga}, quantum chemistry~\cite{pfau2024accurate, pfau2020ab, qian2024deep, gao2023generalizing, hermann2020deep, scherbela2023towards, li2022ab, schatzle2023deepqmc, scherbela2025accurate,Gao:2026lmw,Foster_2026}, and nuclear and high-energy physics~\cite{fore2023dilute, gnech2024distilling, rinaldi2022matrix,Lovato:2026erx,tlqz-nw28,wmxg-cnrg,ZHANG2026140285,Zhang:2026iex,Fore:2026spn,Bedaque:2026drs}. There is even a small body of work applying them to Abelian~\cite{luo2021gauge,PhysRevB.110.165133,luo2022gauge,Chen:2022asj} and non-Abelian gauge theories~\cite{spriggs_PRL, rouxinol2026neural,Rouxinol:2026vjl}.

In this work we present an NQS ansatz that acts on both fermionic and gauge degrees of freedom to represent the ground state wavefunction of SU(2) lattice gauge theory in $2+1$ dimensions. Using a combination of SU(2)-equivariant neural networks, an SU(2)-invariant Jastrow factor, and an SU(2)-invariant Bogoliubov-Valatin transformation, we create a flexible and expressive ansatz for the wavefunction that respects the gauge freedom exactly, requires no truncation of the gauge fields, and can be used to efficiently compute observables on lattices with nearly 2,000 sites. We benchmark the quality of these ground state representations by comparing the variational energies against three known benchmarks: one at weak coupling and two at strong coupling, achieving agreement up to machine precision. We then take this verified ansatz and find ground state representations at intermediate couplings, showing the individual contributions to the total energy from the gauge and fermionic sectors. After this, we show the effects of vacuum polarisation by comparing the contributions to the gauge sector for simulations with and without dynamical fermions. We also provide an analytic argument that staggered fermions gain an additive renormalisation in $2+1$ dimensions, as well as propose one possibility for tuning this shift that also restores the parity of the mass term.

This paper is laid out as follows. In~\cref{sec:methods} we outline the tools used and developed to represent the ground state of SU(2) LGT with dynamical fermions. Specifically, in~\cref{sec:Hamiltonian} we state the Hamiltonian and show that, contrary to the Euclidean case, staggered fermions receive an additive renormalisation and the theory does not have a parity-invariant mass term, in~\cref{sec:VMC} we introduce the variational paradigm for finding the ground state of the aforementioned Hamiltonian, and in~\cref{sec:ansatz_construction} we construct our specific variational ansatz that efficiently represents both gauge and fermion degrees of freedom. In~\cref{sec:all_benchmarks} we benchmark our ansatz against three solvable cases, before, in~\cref{sec:intermediate_g}, presenting meson correlation functions and the ground state energy at a range of couplings lying between the exactly-solvable limits and alongside related works. We close in~\cref{sec:conclusions} by highlighting the implications of this work in both the realms of high-energy, and condensed matter, physics.

\section{Methods} \label{sec:methods}

\subsection{Hamiltonian}\label{sec:Hamiltonian}

\subsubsection{Lattice Formulation}

The theory that we consider lives on a square, $(L \, a_s) \times (L \, a_s)$, lattice denoted $\Lambda$ -- with even integer $L$, lattice spacing $a_s$, and spanned by unit vectors $\hat{1},\hat{2}$ -- whose points can be written in units of the lattice spacing, $\vec{n} = (n_1,n_2)$. The fermion fields living on the nodes of the lattice are denoted $\chi_\alpha(\vec{n})$, they do not contain spinor indices, rather, $\alpha=1,2$ denotes colour. Between nodes, on the links reside the gauge fields; we write the link that originates at node $\vec{n}$, contains colour indices $\alpha, \beta$, and points in direction $\mu$ a distance of one lattice spacing as $U_{\mu, \alpha, \beta}(\vec{n})$. We will always consider periodic boundary conditions, and often it will be cleaner to keep the colour index implicit and consider $\chi(\vec{n})$ a vector and $U_\mu(\vec{n})$ a matrix. 

The form of the SU(2) lattice gauge theory Hamiltonian with staggered fermions that will be used throughout this work is as follows:
\begin{equation}
    \begin{split}
        H =& H_E + H_B + H_M + H_{GM};\\
        H_E =&\frac{g^2}{2}\sum_{\mu,a} E_{\mu,a}(\vec{n}) E_{\mu,a}(\vec{n}), \\
        H_B =&\frac{4}{g^2} \frac{1}{a_s^2} \sum_{\substack{\vec{n}\in\Lambda\\ \nu>\mu}} \left[1 - \frac{1}{2}\text{Tr} \mathcal{P}_{\mu,\nu}(\vec{n})\right],\\
        H_M = &m\sum_{\substack{\vec{n}\in\Lambda\\ \alpha=1,2}}(-1)^{\vec{n}}\chi^\dagger_{\alpha}(\vec{n})\chi_{\alpha}(\vec{n}),\\
        H_{GM} =&\frac{i}{2a_s}\left(\sum_{\substack{\vec{n}\in\Lambda\\ \alpha,\beta=1,2}}\chi^\dagger_{\alpha}(\vec{n})U_{1,\alpha, \beta}(\vec{n})\chi_{\beta}(\vec{n}+\hat{1}) - \text{H.c.}\right),\\
        -&\frac{1}{2a_s}\left(\sum_{\substack{\vec{n}\in\Lambda\\ \alpha,\beta=1,2}}(-1)^{\vec{n}}\chi^\dagger_{\alpha}(\vec{n})U_{2,\alpha,\beta}(\vec{n})\chi_{\beta}(\vec{n}+\hat{2}) + \text{H.c.}\right).\\
    \end{split}
\label{eq:Ham_all_constants}
\end{equation}
Here, $g$ is the coupling constant, $E_{\mu,a}(\vec{n})$ is the Lie derivative of the gauge field $U_\mu(x)$ with respect to the $a^{\text{th}}$ algebra element of the link, $\mathcal{P}_{\mu,\nu}(\vec{n})$ is the plaquette (the product of four links in the smallest anti-clockwise loop originating at the node $\vec{n}$), $m$ is the bare mass of the fermions, the phase factor $(-1)^{\vec{n}}$ identifies nodes as even (odd) if $n_1 + n_2$ is even (odd) and is thus $1$ ($-1$), and $\chi^\dagger, \chi$ are the fermionic creation and annihilation operators respectively. The four components in this Hamiltonian correspond to the electric field, $H_E$, the magnetic field, $H_B$, the fermion mass term, $H_M$, and the gauge-matter coupling, $H_{GM}$.

The fermion mass and the gauge-matter terms can also be written as:
\begin{equation}
    H_{GM} = \sum_{\substack{\vec{n},\vec{m}\in\Lambda\\ \alpha,\beta=1,2}}\chi^\dagger_{\alpha}(\vec{n}) (h_{GM})_{\vec{n},\vec{m}, \alpha, \beta}\chi_\beta(\vec{m}), \hspace{3em}
    H_{M} = \sum_{\substack{\vec{n},\vec{m}\in\Lambda\\ \alpha,\beta=1,2}}\chi^\dagger_{\alpha}(\vec{n}) (h_{M})_{\vec{n},\vec{m}, \alpha, \beta}\chi_\beta(\vec{m}),
\label{eq:fermionic_terms_as_hs}
\end{equation}
where 
\begin{equation}
\begin{split}
    (h_{GM})_{\vec{n},\vec{m}, \alpha, \beta} =&  \frac{i}{2a_s}U_{1,\alpha,\beta}(\vec{n})\delta_{\textbf{n}+\hat{1},\textbf{m}} - \frac{i}{2a_s}(U_{1}^\dagger( \textbf{n}-\hat{1}))_{\alpha,\beta}\delta_{\textbf{n}-\hat{1},\textbf{m}} \\
    -&\frac{1}{2a_s}(-1)^\textbf{n}U_{2,\alpha,\beta}(\textbf{n})\delta_{\textbf{n}+\hat{2},\textbf{m}} + \frac{1}{2a_s}(-1)^\textbf{n}(U^\dagger_{2}(\textbf{n}-\hat{2}))_{\alpha,\beta}\delta_{\textbf{n}-\hat{2}, \textbf{m}}.
\label{eq:h_GM_in_deltas}
\end{split}
\end{equation}
and $(h_M)_{\vec{n},\vec{m}, \alpha, \beta} = m (-1)^{\vec{n}}\delta_{\alpha, \beta}\delta_{\vec{n},\vec{m}}$. Here, $\delta$s are Kronecker-$\delta$s. Clearly $h_{GM}$ is explicitly a function of the gauge fields, $U$, but this will often be suppressed in the notation. The reformulation in~\cref{eq:fermionic_terms_as_hs} is useful to highlight how the fermionic terms in~\cref{eq:Ham_all_constants} can both be written as fermion bilinears, a fact that will be exploited when we construct the ansatz in~\cref{sec:ansatz_construction}. 

There a various ways to arrive at this Hamiltonian and various forms reported in literature\footnote{For example, Ref~\cite{rouxinol2026neural}, which can be reached by the transform: $\chi(\vec{n}) \rightarrow (-1)^{n_1}(i)^{n_2\text{mod}2}\chi'(\vec{n})$.}, in~\cref{sec:app:staggered_fermions} we derive~\cref{eq:Ham_all_constants} from the continuum Lagrangian density as well as relate this form to the Minkowski analogue of the conventional formulation for Euclidean staggered fermions~\cite{Kawamoto:1981hw}.

\subsubsection{Gauge Transformations} \label{sec:gauge_transformations}
A central feature of this Hamiltonian (\cref{eq:Ham_all_constants}) is that it is gauge invariant: at every node one can perform a local transformation and the Hamiltonian is unchanged. We will impose that our wavefunction is gauge invariant, too, so it is worth defining the notation here. Denoting one such local transformation at node $\vec{n}$ as $\Omega_{\alpha,\beta}(\vec{n}) \in$ SU(2) (whose colour indices we will usually make implicit), the gauge and fermion fields transform as 
\begin{equation}
    U_\mu(\vec{n}) \rightarrow \Omega(\vec{n})U_\mu(\vec{n})\Omega^\dagger_\mu(\vec{n}+\mu), \hspace{5em} 
     \chi(\vec{n}) \rightarrow \Omega(\vec{n})\chi(\vec{n}).
\end{equation}
The combined effect on transforming many links can be combined into a single matrix: $\dul{\Omega}_{\vec{n},\vec{m},\alpha, \beta} = \delta_{\vec{n}\vec{m}}\Omega_{\alpha, \beta}(\vec{n})$. The hopping matrices (like~\cref{eq:h_GM_in_deltas}) and the whole lattice of fermions transform as 
\begin{equation}
    h \rightarrow \dul{\Omega} h \dul{\Omega}^\dagger, \hspace{5em}   \chi \rightarrow \dul{\Omega}\chi,
\label{eq:big_equivariance}
\end{equation}
respectively. Numerical evidence that our ansatz is gauge invariant is shown in~\cref{sec:app:gauge_invariant}.

\subsubsection{Symmetry Analysis}
\label{sec:symanal}
Whilst the majority of this paper will be dedicated to finding a variational approximation to the ground state of~\cref{eq:Ham_all_constants}, we would first like to make some remarks on the Hamiltonian itself. One arrives at the form in~\cref{eq:Ham_all_constants} by formally splitting the lattice into two sublattices: even and odd. Once this has been done, the spinor indices of the fermions can be ``spread out'' over these sublattices (a two-component spinor per pair of sites, leaving one spinor index for each fermion). This is what is shown in~\cref{sec:app:staggered_derivation}. In doing this, however, one moves further away from the original theory. Something like this is necessary since the Nielsen–Ninomiya no-go theorem prohibits writing down a theory of chiral fermions on a lattice without making some sacrifices~\cite{NIELSEN1981219,NIELSEN198120,NIELSEN1981173}, and so we will dedicate this section to presenting two results that are gleaned by observing the remaining symmetries of the Hamiltonian. Firstly, the fermionic mass term is not protected from additive or multiplicative renormalisation by any symmetry, with the consequence being that one cannot know the location in parameter space of the massless point \textit{a priori}, and secondly, the mass term is not parity invariant, in contrast to the continuum theory formulated in terms of reducible (ie. four-component) spinors. Both are shown in more detail in~\cref{sec:app:spinorflavor}.

To show both of these results it will require some field redefinitions, firstly from our form to one reminiscent of the Kawamoto-Smit form~\cite{Kawamoto:1981hw} used in Euclidean lattice gauge theory, and then to forms where the fermions are promoted back to continuum spinors. The two discretised dimensions available in 2+1$d$ yield four zeroes of the dispersion $E(k)$ in the first Brillouin zone for each fermion flavour which each can be related to the components of a continuum spinor. This suggests the possibility of identifying degrees of freedom in some continuum-like description using either two flavours of two-spinor component fermion or one flavour of four-component fermion. Appendix \ref{sec:app:spinorflavor} details this assignment, first by specifying a local unitary transformation relating fermions in the 
original basis in \cref{eq:Ham_all_constants} to one resembling the form used in \cite{Kawamoto:1981hw}, and then reinterpreting 
the field variables in terms of a four-component object $\psi(\vec{y})$ localised at every second lattice point following the path first taken in \cite{Kluberg-Stern:1983lmr}. The resulting Hamiltonian can be recast as
\begin{equation}
H=\sum_{\vec{y}}\psi^\dagger\gamma_0({\textstyle\sum_\mu}\gamma_\mu\Delta_\mu)\psi
-i\psi^\dagger\gamma_0(\gamma_3\dd^2_1+\gamma_5\dd^2_2)\psi+m\psi^\dagger\gamma_0\psi,
\label{eq:Ham_in_psi_basis}
\end{equation}
where the finite difference operator $\Delta_\mu$ resembles $\partial_\mu$ in the long-wavelength limit, and $\dd^2_\mu$ is formally irrelevant.

Two lessons particularly relevant for 2+1$d$ emerge: first, with only four spinor components it is impossible to identify a symmetry protecting the fermions from additive mass renormalisation under quantum corrections; the symmetry counterparts of the continuum theory are spoiled by the $\dd^2_\mu$ terms. This implies the need for fine-tuning in order to identify the massless limit of the theory, a technical problem well-understood in Euclidean treatments using Wilson fermions, but hitherto not encountered for staggered fermions. Second, the local mass term in \cref{eq:Ham_all_constants} is not invariant under the most natural definition of a discrete parity symmetry,
\begin{equation}
x_1\mapsto-x_1;\;\;\;x_2\mapsto x_2,
\end{equation} 
where $\vec{x} = (x_1,x_2)$, when defined on a 2$d$ square lattice.
2+1$d$ gauge theories fall into two distinct categories depending on whether parity is preserved or broken, with very different infrared properties in each case. A parity-invariant formulation with a local mass term seems to require an even number of fermion flavours. 

We can engineer terms that share the same structure as the $\dd^2$ terms in~\cref{eq:Ham_in_psi_basis} which generate the additive mass renormalisation. Such terms take the form
\begin{equation}
H_{M3} = m_3 \sum_{\vec{n}} \chi^\dagger(\vec{n}) (-1)^{n_2}\left( \frac{U_1(\vec{n})\chi(\vec{n}+\hat{1}) + U_{-1}(\vec{n})\chi(\vec{n}-\hat{1})}{2}\right)\sim m_3\sum_{\vec{y}}\psi^\dagger(\vec{y})i\gamma_0\gamma_3\psi(\vec{y}),
\label{eq:m3}
\end{equation}
\begin{equation}
H_{M5} = m_5 \sum_{\vec{n}} \chi^\dagger(\vec{n}) \left( \frac{U_2(\vec{n})\chi(\vec{n}+\hat{2}) + U_{-2}(\vec{n})\chi(\vec{n}-\hat{2})}{2}\right)\sim m_5\sum_{\vec{y}}\psi^\dagger(\vec{y})i\gamma_0\gamma_5\psi(\vec{y}).
\label{eq:m5}
\end{equation}
If we were also to enforce that the wavefunction is invariant to $\pi/4$ rotations (which can be achieved by projecting over all four rotations), then we should find that $\expval{H_{M3}}=\expval{H_{M5}}$. As these have the same structure as $\dd^2$ then the masses $m_3,m_5$ can be tuned to cancel additive renormalisation, thereby yielding the massless point. In addition, the mass terms (\cref{eq:m3,eq:m5}) are parity invariant, resembling QCD.

It is clear that there are rich symmetries surrounding this physical system, with works exploring these in 1+1~\cite{Dempsey:2022nys,PhysRevLett.134.021601}, 2+1~\cite{Misumi:2026xfu}, and 3+1 dimensions~\cite{Misumi:2026ckr,pbm8-bv9w}, however, as the rest of the paper will be focused on variational methods, we will stick to the Hamiltonian laid out in~\cref{eq:Ham_all_constants}, leaving the study of this additive renormalisation as further work.

\subsection{Variational Monte Carlo}\label{sec:VMC}

To study this Hamiltonian, or any quantum many-body system, one is often interested in properties of the ground state wavefunction. Unfortunately, computing many interesting physical observables is often computationally intractable for large systems if done exactly. In the case of many interacting spins, exact methods tap out at systems with $\mathcal{O}(10)$ spins, but for theories with continuous degrees of freedom, like lattice gauge theories, exact methods are only solvable with heavy basis truncation, and gauge theory simulations become difficult on $3\times 3$ lattices even for Abelian theories~\cite{Crippa:2024cqr}. VMC, however, offers ways to estimate observables using finite sampling methods that scale to much larger systems: a 2D cluster of $42\times 42$ spins for the spin-$\frac{1}{2}$ triangular-lattice Heisenberg antiferromagnet~\cite{Viteritti:2026bga}, and $12\times 12$ ($4\times 4\times 4$) links for SU(2) pure-gauge theory on a 2D square (3D cubic) lattice~\cite{spriggs_PRL}, for example.

The central challenge with using VMC to compute, for example, ground state properties, is that one must learn a representation of the ground state wavefunction. For this work, that amounts to learning a function, $f$, that maps from the degrees of freedom of the system, $x$, (gauge fields and fermions) to wavefunction amplitudes, $\bra{x}\ket{\Phi_{GS}} $, whose square captures the probability of that specific configuration of degrees of freedom occurring in the ground state, $\ket{\Phi_{GS}}$. When the learnable function, $f$, is made to contain a neural network, this goes by the name of \textit{neural quantum states} (NQS).

The process of learning a representation of the ground state wavefunction of LGTs with fermions comes in two parts. The first is to design a variational ansatz that is simultaneously gauge invariant, expressive, trainable, and capable of capturing both fermionic and gauge degrees of freedom; this will be addressed in~\cref{sec:ansatz_construction}. The second part is tuning the parameters, or \textit{training}, this ansatz; for the case of finding the ground state wavefunction, this follows a well-worn path that we will cover now. 

We rely on the fact that, by definition, any variational energy, $E_\theta$, is an upper bound on the ground state energy, $E_{GS}$,
\begin{equation}
    E_{GS} \leq E_\theta = \frac{\bra{\Psi_\theta}\mathcal{H}\ket{\Psi_\theta}}{\bra{\Psi_\theta }\ket{\Psi_\theta}},
\label{eq:variational_principle}
\end{equation}
for a given Hamiltonian, $\mathcal{H}$. Here and throughout, $\theta$ will denote the variational parameters, and $\ket{\Psi_\theta}$ will be a general variational wavefunction. Given this bound, the best representation that our variational ansatz can achieve is the one whose values of $\theta$ minimise this expectation value.

Computing the variational energy of the form shown in~\cref{eq:variational_principle} appears computationally prohibitive: the wavefunction is a sum over all basis states, yet the basis is continuous. However, we will now briefly explain how this can be estimated using importance sampling, the details of which will be elucidated in \cref{sec:reduced_observables} and \cref{sec:app:reduced_observables}. Whilst this depends on the specific details of the wavefunction ansatz and Hamiltonian, in this work we will show how this expectation value can be written in terms of a sum over a \textit{local estimator}, $H_{loc},$ that can be computed on one configuration at a time:
\begin{equation}
    E_\theta = \frac{\bra{\Psi_\theta}\mathcal{H}\ket{\Psi_\theta}}{\bra{\Psi_\theta }\ket{\Psi_\theta}} = \frac{\sum_x |\bra{x}\ket{\Psi_\theta}|^2 H_{loc}(x)}{\sum_{x'} |\bra{x'}\ket{\Psi_\theta}|^2}.
\end{equation}
This local estimator, whilst being non-local in space, is called local precisely because it can be measured on a single configuration at a time, thus it is local in terms of being a single matrix element. The benefit of this form is that it can be written as an expectation value without requiring that the probability distribution that we are learning be normalised. Specifically, we are free to write 
\begin{equation}
    E_\theta = \frac{\sum_x |\bra{x}\ket{\Psi_\theta}|^2 H_{loc}(x)}{\sum_{x'} |\bra{x'}\ket{\Psi_\theta}|^2} = \mathbb{E}_{x\sim |\Psi_\theta|^2} \left[H_{loc}(x)\right] \approx \frac{1}{N_{s}}\sum_{x\sim |\Psi_\theta|^2} [H_{loc}(x)].
\end{equation}
Thus we have reduced the computation of the variational energy to a form that can be estimated using $N_s$ samples drawn from $|\Psi_\theta|^2$. These expectations are measured using Markov chain Monte Carlo, and we use the Gelman-Rubin metric, $\hat{R}$, to assess if the Markov chains are sufficiently decorrelated: from each other (multiple chains are used) and from themselves~\cite{10.1214/ss/1177011136}. Further details of how we gather these samples are covered in~\cref{sec:app:gauge_field_sampling}.

Similarly, the gradient of the energy with respect to the variational parameters, $\partial_\theta E_\theta$, can also be cast in this form: we do not take the gradient through the sampling procedure, we measure the gradient of the energy on the same set of samples. This gradient is used to change the variational parameters in the ansatz to lower the variational energy. The process of \textit{sampling} $\rightarrow$ \textit{computing} $E_\theta, \partial_\theta E_\theta$ $\rightarrow$ \textit{updating the parameters} constitutes a single iteration, and this is repeated until the energy is lowered to such a point that a pre-defined convergence criterion is met.

For this work we consider three things when deciding if we have reached convergence. Firstly, we look to see the energy has reached a plateau, secondly we track the gradients of all of the variational parameters to see if these are near 0 (suggesting that we are at a minimum in each parameter), and finally we can estimate the \textit{variance}. The variance measures how far away a variational state is from being an eigenstate of the system, $\mathbbm{v}_\theta=\mel{\Psi_\theta}{H^2}{\Psi_\theta} - \mel{\Psi_\theta}{H}{\Psi_\theta}^2$. However, in this work we will integrate out the fermions and so we only get access to the variance of the local estimator. This is an underestimate of the total variance and thus cannot be used to bound how far a state is from being an eigenstate. 

\begin{figure}
    \centering
    \includegraphics{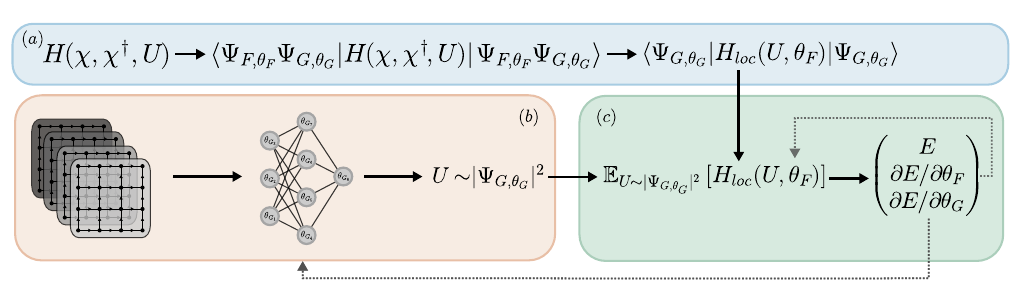}
    \caption{The workflow of training the variational ansatz to find the ground state of SU(2) lattice gauge theory with dynamical fermions. Panel (a): combining the Hamiltonian with the general form of the ansatz to integrate out the fermions leaving behind a \textit{local estimator}, $H_{loc}$, that contains fermionic parameters, $\theta_F$, but can be computed using purely gauge degrees of freedom, $U$. Panel (b): the Markov chain procedure of gathering an ensemble of gauge field samples distributed under the probability distribution defined by the gauge part of the variational ansatz, $\Psi_{G, \theta_{G}}$. Panel (c): combining the samples and local estimator to compute the variational energy along with gradients to update the variational parameters, the aim being to lower the energy in the next iteration. Panel (a) need only be performed once, panels (b) and (c) are two parts of a single iteration, and are repeated until an energy-based convergence is met.}
    \label{fig:workflow_figure}
\end{figure}

Where this work diverges from the common NQS paradigm is that some variational parameters end up in the local observables; this occurs when we integrate out the fermionic part of the ansatz, and will be covered in~\cref{sec:reduced_observables} and~\cref{sec:app:reduced_observables}. This causes an extra set of gradients to be needed. Beyond that, however, the process remains structurally the same. The workflow is outlined in~\cref{fig:workflow_figure}.

We have worked here in generalities, with $x$ being a generic configuration. Once we specify gauge fields and fermions as the field variables, the form of the equations and the arguments will remain unchanged. However, we will now introduce the Hamiltonian (\cref{sec:Hamiltonian}) and ansatz (\cref{sec:ansatz_construction}) in detail; only then can we state all of the final forms of the local estimators and sampling procedure (\cref{sec:reduced_observables}).

\subsection{Ansatz Construction} \label{sec:ansatz_construction}

\subsubsection{Variational State of Fermions and Gauge Fields}

To develop a unified ansatz that can represent a variational state of both fermions and gauge fields, we opt to pair a fermionic ansatz that is conditioned on gauge fields with a purely gauge field component. All of the machinery that was developed for the pure gauge part can be reused from previous work, Ref.~\cite{spriggs_PRL}. The motivation for this specific choice of gauge-field-conditioned fermionic ansatz is gleaned from the fact that the Hamiltonian of \cref{eq:Ham_all_constants} contains only terms with either no fermions or fermion bilinears. This is important because the ground state of all Hamiltonians containing only fermionic bilinear terms can be solved using a family of variational states known as \textit{fermionic Gaussian states} (FGS). As this family can represent the ground state of the fermionic terms \textit{for any values of the gauge fields}, the ansatz can be manipulated before the gauge fields have even been sampled. This leads to another benefit to FGS: when we want to compute expectation values we can integrate out the fermionic operators using certain analytic properties of FGS, meaning that we do not have to sample any fermionic degrees of freedom -- a notoriously difficult task. The end result is that, before any gauge fields have been considered, we can write out the expectation values of specific operators with respect to our ansatz and then integrate out the fermions completely, leaving behind objects that still contain free parameters related to the fermions (and some for the gauge fields) but that can be measured purely on gauge fields. This approach was previously applied to U(1) lattice gauge theory in Ref.~\cite{bender2023variational}, and here we extend this to the non-Abelian case of SU(2). Note that parallel work has also recently been presented in \cite{rouxinol2026neural,Rouxinol:2026vjl} that also uses FGS, however the actual ansatz constructed by each work is different, as are the benchmarks and subsequent validation of the results (that we will show in~\cref{sec:all_results}). The workflow of how we train this ansatz to best represent the ground state wavefunction is depicted in~\cref{fig:workflow_figure}.

Our variational wavefunction takes the form
\begin{equation}
    \ket{\Psi_{\theta_G, \theta_F}} =  \int_U \mathcal{D} U \ket{\Psi_F(U; \theta_F)} \Psi_G(U; \theta_G) \ket{U},
\label{eq:formal_form_of_ansatz}
\end{equation}
where $\theta_G, \theta_F$ are the variational parameters for the gauge fields and fermion fields respectively; $\mathcal{D} U$ is the Haar measure for the integral over all possible gauge fields; $\ket{\Psi_F(U; \theta_F)}$ is the gauge-field-dependent fermionic component of the ansatz that will be integrated out; $\Psi_G(U; \theta_G)$ is a (complex) wavefunction amplitude for gauge fields only; and $\ket{U}$ is a general magnetic basis state.

The pure gauge component is handled by a combination of a gauge-equivariant neural network and a physics-informed, gauge-invariant ansatz; the specifics can be found in Ref.~\cite{spriggs_PRL} and are recapped in~\cref{sec:app:gauge_field_sampling}. The details of the fermionic component will be elucidated now.

To construct a variational state of fermions we opt for the family of FGS. For those unfamiliar with these methods, we have included a primer in~\cref{sec:app:FGS}. There are two components needed: a reference state that carries the information about fermion occupation, and a unitary rotation that transforms the reference state into the desired parametrised state. We denote these two components as
\begin{equation}
    \ket{\Psi_F(U; \theta_F)} = \mathcal{U}_F(U;\theta_F)\ket{D},
\label{eq:unitary_rotation_definition}
\end{equation}
with reference state $\ket{D}$ and rotation $\mathcal{U}_F(U;\theta_F)$. As we want the whole ansatz to be gauge invariant, it will prove advantageous to enforce that $\ket{D}$ is gauge invariant and $\mathcal{U}_F(U;\theta_F)$ transforms equivariantly (\textit{i.e.} according to~\cref{eq:big_equivariance}). 

Creating an ansatz that scales favourably with system size, remains trainable, is expressive enough to contain the ground state of the system, and is gauge invariant is a challenging task. We will develop an ansatz that is specific to the case of one fermion of each colour for every two lattice sites -- half filling -- as in this case we can better meet all of these conditions. The extension of this method to other fillings will be left for further work.

\subsubsection{Fermionic Unitary Rotation}\label{sec:unitary_rotation}

The majority of the complexity comes from how one defines $\mathcal{U}_F(U;\theta_F)$, which is where the model's expressivity originates. We will therefore introduce the design principles alongside the equations, and rely on appendices to prove the results we build upon. 

Were the Hamiltonian in~\cref{eq:Ham_all_constants} only made from fermionic terms, with no pure gauge components, then the key to finding the ground state using a FGS would be to diagonalise $H_{GM} + H_M$ (achieved by diagonalising $h_M + h_{GM}$ in~\cref{eq:fermionic_terms_as_hs}). The presence of electric and magnetic gauge terms, $H_E$ and $H_B$, however, means that the ground state of the fermionic sector is unlikely to be exactly that of the Hamiltonian as a whole. We therefore construct our unitary rotation to be a parametrised function that contains, but is not limited to, the ground state of the fermionic terms. The result is that the ansatz has the ability to represent the ground state of the fermion terms, but also to rotate away from this fermionic ground state to account for the contributions of the gauge field terms. 

Since we want an object that is well-behaved under gauge transformations, but also one that contains both fermionic and gauge degrees of freedom, a natural starting point is the gauge-matter hopping $h_{GM}$. To achieve this parametrised function that contains the ground state of the fermionic terms, we exploit the fact that the matrix $h_{GM}$ has one further property that stems from the bipartiteness of the staggered fermion formalism: it can be broken down into a direct sum of $2\times 2$ matrices: $h_{GM} = \bigoplus_{i=0}^{L^2-1} h_{GM,i}^{2 \times 2}$ (shown in~\cref{sec:app:h_gm_as_sum}). The eigenvalues within each block come in pairs, $\pm\tau_i$. 

This is where we will tailor our ansatz with the half-filling case in mind; that doesn't necessarily exclude the ansatz from working in other cases, but we will be building on heuristics that certainly apply at half-filling but not at other fillings. For a half-filled Fermi sea, the ansatz must simply find the eigenvector corresponding to the eigenvalue $-\tau_i$ in each of the sub-blocks of $h_{GM}$. At other fillings some blocks will be doubly-filled or left empty, and so more/fewer solutions will lie in each block, but for half filling there will be exactly one per block. The task now is to find an efficient way to span each of these blocks, and make our ansatz a function of those.

To navigate all of these subspaces simultaneously, we propose three matrices:
\begin{equation}
    \varepsilon_{\vec{n},\alpha,\vec{m},\beta} = (-1)^{\vec{n}}\delta_{\vec{n}\vec{m}}\delta_{\alpha\beta}; \hspace{5em} h_{GM}; \hspace{5em} \Gamma = ih_{GM}\varepsilon.
    \label{eq:generators}
\end{equation}
These three terms act as a Pauli triple in each of the 2-dimensional subspaces of $h_{GM}$, meaning that we can use them to rotate our state in each of the $L^2$ subspaces at once. The demonstration that they act as a Pauli triple is shown in~\cref{sec:app:Pauli_triples}. These three matrices are thus generators of rotation in these spaces, but it remains to be seen how much to rotate. This is where the variational nature of the fermionic ansatz comes in. One can construct a gauge-equivariant, parametrised function by combining powers of $h^2_{GM}$ with these three generators\footnote{Measuring $\expval{H_{GM}}$ with $h_{GM}$ in the exponent can cause the variational parameters to cancel out when too many things commute, thus we chose to use $h_{GM}^2$ in the polynomial.}. To create a parametrised function of $h_{GM}^2$ that has a fixed number of parameters, independent of the system size, we opt to parametrise Chebyshev polynomials of the first kind. The $(n+1)^{\text{th}}$ Chebyshev polynomial is given by the recursion relation $T_{n+1}(X) = 2XT_n - T_{n-1}$, with $T_1 = X, T_0 = 1$. We then parametrise the contribution from each polynomial as 
\begin{equation}
    f_b(h^2_{GM}; \theta_{F,b}) = \sum_{n=0}^{n'}\theta_{F,b,n}T_{n}(h^2_{GM}),
    \label{eq:cheby_clarification}
\end{equation}
for a fixed maximum Chebyshev polynomial order $n'$. Here, $\theta_{F,b,n}$ are variational parameters for a specific generator indexed by $b$. As Chebyshev polynomials are $\mathcal{O}(1)$ by design, these parameters should be easier to train that had we used ordinary powers of $h^2_{GM}$. \cref{eq:cheby_clarification} depicts the function used to approximate a single angle for one generator, to create an ansatz that can rotate our reference state in the three desired directions we create
\begin{equation}
    F(U; \theta_F) = \sum_{b=1}^{3} [f_b(h^2_{GM}; \theta_{F,b}), G_b],
\label{eq:chebychev_form_of_F}
\end{equation}
where $b=1,2,3$, and the three generators in~\cref{eq:generators} are given by $G_b$. The final form of the fermionic, gauge invariant, gauge-field-conditioned, unitary rotation is 
\begin{equation}
    \mathcal{U}_F(U; \theta_F) = e^{i \chi^\dagger F(U; \theta_F) \chi}.
    \label{eq:U_ito_Cheby}
\end{equation}

The choice of Chebyshev polynomials comes with four immediate benefits. Firstly, as previously mentioned, the individual $T_n$s are $\mathcal{O}(1)$, and so the parameters do not need to account for largely varying orders of magnitude. Secondly, as we are now trying to approximate a fixed number of polynomial coefficients, and this number does not scale with the system size, this means that the parameter count for the fermionic part of the ansatz does not need to scale when going to larger systems. In this work we choose a form of the pure-gauge ansatz that also does not require more parameters to scale to larger systems. This is beneficial for reducing computational costs in two ways: it means that there are not more gradients with larger systems, and that we can use smaller, cheaper simulations to pre-train the parameters in our ansatz before training them on the larger systems. Thirdly, the eigenvalues of $h_{GM}$ are gauge invariant, but eigenvalue decomposition is expensive and troublesome with degenerate eigenvalues\footnote{Automatic differentiation of eigenvalue decomposition is numerically unstable when there are degenerate eigenvalues because the gradient is proportional to the inverse of the gap between eigenvalues~\cite{giles2008extended}.}. By using Chebyshev polynomials we can mimic acting on the eigenvalues by instead acting on higher powers of $h_{GM}$, retaining the gauge equivariance that $h_{GM}$ offers -- which we exploit to make the ansatz gauge invariant -- but avoiding eigenvalue decomposition. Finally, $h_{GM}$ contains single links, but higher powers of $h_{GM}$ combine these links into longer paths. Therefore, when we make the combination $\chi^\dagger F(U; \theta_F) \chi$ we are connecting fermions separated by long paths of links without having to explicitly construct such paths. This creates a highly non-local fermionic ansatz without an extensive number of parameters. Throughout this work we will work with the Chebyshev polynomials up to order 3, balancing computational cost with expressivity.

\subsubsection{Fermionic Reference State} \label{sec:reference_state}

The reference state that we provide for our ansatz contains the information about the number of fermions. It can, in principle, be constructed to transform as~\cref{eq:big_equivariance}. However it can also be constructed to be gauge invariant; either choice allows the whole ansatz to be gauge invariant. We opt for the latter and place $L^2$ fermions (half-filling) in a checker-board pattern of occupied odd sites, $\mathcal{O}$, in the position basis. Thus the reference state is
\begin{equation}
    \ket{D} = \prod_{\substack{\vec{n} \in \mathcal{O}\\ \alpha = 1,2}} \chi^\dagger_{\alpha}(\vec{n})\ket{0}.
    \label{eq:|D>}
\end{equation}
One feature of this choice is that the correlation matrix between $\ket{D}$ and itself,
\begin{equation}
    P^D_{\vec{n},\alpha, \vec{m},\beta} = \bra{D} \chi^\dagger _{\beta}(\vec{m})\chi_{\alpha}(\vec{n})\ket{D},
\end{equation}
is diagonal, which simplifies the handling of the gauge invariance constraint for the whole ansatz.

Note that this reference state, rather clearly, favours the odd sublattice, where the mass term is negative. In~\cref{sec:app:positive_negative_mass} we show that the spectrum of the Hamiltonian is unchanged by transforming $m\rightarrow -m$. However, due to the bias introduced by the choice of reference state, the best variational solutions found are not the same for $m$ and $-m$, rather, $\min_{\theta}E^{odd}_\theta(m)<\min_{\theta}E^{odd}_\theta(-m)$. Swapping the reference state for one that is occupied only on even sites reverses this relation; in fact, swapping odd for even reference states also swaps the best energies found for each regime, \textit{i.e.} $\min_{\theta}E^{odd}_\theta(m)\approx \min_{\theta}E^{even}_\theta(-m)$ and $\min_{\theta}E^{odd}_\theta(-m)\approx \min_{\theta}E^{even}_\theta(m)$. As we focus on positive bare mass in this work, we will continue with this odd reference state and leave the interplay between the symmetry breaking and the variational landscape to further work.

\subsubsection{Reduced Observables}\label{sec:reduced_observables}

Equipped with the specifics of the new ansatz, we can begin the aforementioned process of integrating out the fermions, leaving new observables that still contain remnant physics from the fermions, but which can be measured purely on the gauge fields; thus we add the final details to the narrative from~\cref{sec:VMC}. From now on we will use units such that $a_s=1$. The general process is that the expectation values be simplified by acting on the fermionic part of the ansatz with each term in the Hamiltonian operator, to leave a form amenable to integrating out the (normalised) fermionic state. Writing each term in~\cref{eq:Ham_all_constants} as a matrix element,
\begin{equation}
    \expval{H_i} = \frac{\bra{\Psi_{\theta_G, \theta_F}} H_i\ket{\Psi_{\theta_F,\theta_{G}}}}{\bra{\Psi_{\theta_F,\theta_{G}}}\ket{\Psi_{\theta_F,\theta_{G}}}},
\end{equation}
inserting the form of the ansatz from~\cref{eq:formal_form_of_ansatz}, and acting with $H_i$ on $\ket{\Psi_{\theta_F,\theta_{G}}}$ leaves the expectation value in a form that can be approximated with importance sampling:
\begin{equation}
    E_i = \expval{H_i} = 
    \frac{\int_{U}dU |\Psi_G(U)|^2 H_{i,loc}(U) }{\int_{U'}dU'  |\Psi^*_G(U')|^2 } = \mathbb{E}_{U\sim |\Psi_G(U)|^2} \left[ H_{i,loc}(U)\right] \approx \frac{1}{N_{s}}\sum_{U\sim |\Psi_G(U)|^2}H_{i,loc}(U).
\end{equation}
$H_{i,loc}$ is the \textit{local estimator} of each observable. The fermionic operators have been integrated out, and the remaining $H_{i,loc}$ can be computed on a single gauge field configuration. The local estimators for each term in~\cref{eq:Ham_all_constants} are:
\begin{equation}
    \begin{split}
        H_{E,loc} =&   g^2\Bigg\{
        \frac{-1}{2} \left(\frac{\partial^2}{\partial \rho^2} + \cot (\frac{\rho}{2}) \frac{\partial}{\partial \rho} + \frac{1}{4\sin^2 (\frac{\rho}{2})} \left[\frac{\partial^2}{\partial \zeta^2} + \cot \zeta \frac{\partial}{\partial \zeta} +  \frac{1}{\sin^2 \zeta}\frac{\partial^2}{\partial \phi^2}\right]\right)\\
        &\frac{-1}{2} \left( \left(\frac{\partial }{\partial \rho}\right)^2 +  \left(\frac{1}{2\sin \frac{\rho}{2}}\frac{\partial }{\partial \zeta}\right)^2 + \left(\frac{1}{2\sin \frac{\rho}{2} \sin \zeta}\frac{\partial }{\partial \phi}\right)^2  \right)\\
        &\frac{-1}{8} (\mathfrak{g}^{i})^{-1} \left(A_2^{ii} + 2 \left[\partial_i \log\Psi_G A_1^i\right]\right)
        \Bigg\}, \\
        H_{B,loc} =& \frac{4}{g^2} \sum_{x, \nu>\mu} \left[1 - \frac{1}{2}\text{Tr} \mathcal{P}_{\mu,\nu}(x)\right],\\
        H_{M,loc} =& m \Tr\left[ P^{\Psi} \cdot \varepsilon \right], \\
        H_{GM,loc} =& \Tr[P^{\Psi} \cdot h_{GM}].
    \end{split}
\label{eq:all_local_estimators}
\end{equation}
The angles $\rho, \zeta, \phi$ parametrise the gauge fields, $\mathfrak{g}^i$ is the metric of the curved space in which the gauge fields live when parametrised by said angles, and $P^\Psi$ is the correlation matrix of the parametrised fermionic state defined by $P^\Psi_{\vec{m},\beta, \vec{n},\alpha} = \bra{\Psi_F} \chi^\dagger _{\alpha}(\vec{n})\chi_{\beta}(\vec{m})\ket{\Psi_F}$. $A_1$ and $A_2$ are both expected values of the derivative of the fermionic ansatz; if we define such a derivative
\begin{equation}
    \partial^i \ket{\Psi_F} := iO^i\ket{\Psi_F},
\end{equation}
we can write this in a form that is itself quadratic in fermionic operators:
\begin{equation}
    O^i = \sum_{\textbf{x},\alpha; \textbf{y},\beta} \chi^\dagger_{\textbf{x},\alpha} Q^i_{\textbf{x},\alpha; \textbf{y},\beta} \chi_{\textbf{y},\beta}.
\end{equation}
With this in hand, $A_1$ and $A_2$ read
\begin{equation}
    \begin{split}
        A_1^i &=  i\mel{\Psi_F}{O^i}{\Psi_F} = i\Tr\left[P^\Psi Q^i\right], \\
        A_2^{ij} &= -\mel{\Psi_F}{O^j O^i}{\Psi_F} =- \left( \Tr[P^\Psi Q^j]\Tr[P^\Psi Q^i] + \Tr\left[ P^\Psi Q^j (\mathbb{I} - P^\Psi) Q^i \right] \right),
    \end{split}
\end{equation}
respectively. The full derivation of each term in~\cref{eq:all_local_estimators} alongside a more detailed definition of the subsequent terms in shown in~\cref{sec:app:reduced_observables}. More details about the angle representation of the gauge fields are given in~\cref{sec:app:gauge_field_sampling}. 

Along with finalising the form of the local estimators, this also clears up the sampling: the gauge fields are sampled from the gauge-only neural network ansatz. This ansatz is taken from~\cite{spriggs_PRL}, and it contains only parameters dedicated to the gauge fields. The fermionic parameters live only in the local estimators (in $A_1, A_2,$ and $P^\Psi$). Both sets of parameters inform the value of the variational energy and so we train them simultaneously.

\section{Results}\label{sec:all_results}
This work proposes a principled ansatz that can capture the behaviour of both fermions and gauge fields simultaneously. Before presenting the results for the full Hamiltonian, we will compare with two limiting cases: first we test the purely fermionic sector in both free and strong coupling limits, and next we will compare to a strong coupling perturbative estimate recently reported in~\cite{rouxinol2026neural}. Each can be solved exactly; however the range of validity of the perturbative estimate has not been established. We will then explore how the fermion correlations and energy contribution from the different terms in the Hamiltonian evolve with $g^2$.

Our algorithm for finding a good ground state representation is robust. Most of the hyperparameters involved can be left fixed for all of the experiments shown in this work, with the only changes needed to adjust to larger systems or extreme values of $g^2$. All hyperparameters are shown in~\cref{tab:app:all_constant_hyperparams} of~\cref{sec:app:optimisation_details}. 

As depicted in~\cref{fig:workflow_figure}, a single \textit{iteration} consists of one round of sampling gauge fields, measuring expectation values of the energy and its gradient, and updating the parameters -- thus panels (b) and (c) combine to a single iteration. Gradients with respect to both gauge and fermionic parameters are computed at the same time, and both are updated concurrently in every iteration. Computing expectation values alone, \textit{i.e.} not also computing the gradients or updating the parameters, can be performed on systems larger than the ones the ansatz was trained on. In~\cref{sec:intermediate_g} we will exploit this to measure the ground state energy of a system of size $14 \times 14$ and meson correlation functions on systems up to $26 \times 26$. The scaling of measuring observables and training the ansatz are shown in~\cref{sec:app:optimisation_details}.

For all runs with $g^2 > 0.1$ over all system sizes the Markov chains are well converged with Gelman-Rubin metric $1.00 \leq \hat{R} \leq 1.10$ (and even $1.00 \leq \hat{R} \leq 1.02$ for $g^2>1$). However, for $g^2 = 0.1$ this was not the case, instead $1.00 \leq \hat{R} \leq 1.15$, and thus there may be slightly fewer \textit{effective samples} (\textit{i.e.} the equivalent number of independent samples to the number of samples collected) than for other values of $g^2$. The result is just that one should consider a slightly larger error for these points than is shown. The cause is well understood: the wavefunction is very peaked at small $g$, and thus it is hard to propose new but highly likely configurations, and more sophisticated samplers would likely alleviate this. However, alterations to the sampling routine lie outside the scope of this work.

\subsection{Benchmarks}\label{sec:all_benchmarks}

\subsubsection{Fermionic Sector}\label{sec:fermionic_sector_benchmark}

To ensure that the fermionic part of our ansatz is capable of reliably finding ground states we will explore one case where analytic solutions are known: fixed gauge fields. If we fix the gauge fields then the $H_E$ and $H_B$ terms in the Hamiltonian are constant and can be ignored. What is left is the fermionic sector:
\begin{equation}
    H_{\text{fermionic}} = H_{M} + H_{GM} =    \sum_{\substack{\vec{n},\vec{m}\in\Lambda\\ \alpha,\beta=1,2}}\chi^\dagger_{\alpha}(\vec{n}) (h_{M}+h_{GM}) _{\vec{n},\vec{m}, \alpha, \beta}\chi_\beta(\vec{m}),
\end{equation}
using the compact notation of~\cref{eq:fermionic_terms_as_hs}. This can be solved using fermionic Gaussian states (see~\cref{sec:app:FGS}) furnishing an exact solution for reference. It should be noted that, with fixed gauge fields, the way we attain the variational solution is slightly different to the general case: given that we do not need to sample gauge fields, we are training only the fermionic parameters. We will assess the interplay of the fermionic and gauge field components in the following Section.

There are two interesting cases of fixed gauge fields: purely random gauge fields, which is associated with the \textit{strong coupling limit}; and  the case where all links are the identity (or can be gauge-transformed into the identity). This second case describes \textit{free fermionic theory}, because such a diagonal link variable decouples the two fermion colours. 

As the colours decouple, the free fermionic theory should be easier to solve. With that being said, we can artificially add back in some complexity by starting with a configuration where $U_\mu(\vec{n})=\mathbb{I} \;\;\forall \vec{n},\mu$, but then applying randomly-chosen gauge transformations to every node. This does not change the physics; we are dealing with non-interacting fermions, but with a numerically more complicated gauge field configuration.

\begin{figure}
    \centering
    \includegraphics{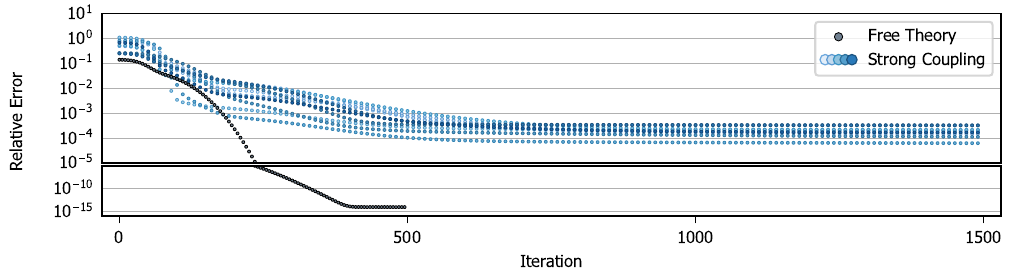}
    \caption{The relative error in the energy, defined as $(E_\text{exact} - E_\theta)/E_\text{exact}$, for up to 1,500 training iterations. Shades of blue are for the cases where the links are given fixed but random values, with each shade being one of 10 random seeds: these seeds affect the random links and the initial parameters of the ansatz. The grey data are for the free theory where all the links are equivalent to $\mathbb{I}_{2\times 2}$ -- \textit{equivalent} because we performed one random gauge transformation per node upon the all-$\mathbb{I}_{2\times 2}$ configuration, leaving the physics unchanged, but possibly providing more challenging a task than all links being equal. Note that the vertical scale is much larger in the bottom panel than the top. All simulations were performed on a lattice of size $4\times 4$, with $m=0.5$.}
    \label{fig:fermion_sector}
\end{figure}

We tested our ansatz by finding the lowest ground state energy that could be reached, and comparing against the analytic solution. \cref{fig:fermion_sector} shows the relative energy error, defined as $(E_\text{exact} - E_\theta)/E_\text{exact}$ during the training of the ansatz. All energies in this Section are negative and so the ordering of the terms in the relative error is chosen to be positive. We present results for both the free theory (where we start with $U_\mu(\vec{n})=\mathbb{I} \;\;\forall \vec{n},\mu$ and then gauge transform every node), and 10 independent random gauge configurations. All simulations in this Figure were performed on a lattice of size $4\times 4$, with $m=0.5$. It is clear that there is a difference between the solutions to the case with random links, and that of the free theory: the free theory quickly reaches the exact solution to a relative error below $10^{-14}$. As our ansatz is designed to be gauge invariant, the gauge transformations introduced to add some numerical complexity have no effect. Gauge invariance alone is not enough to solve this problem, however, and it is certainly a non-trivial result that the \textit{exact} ground state of this Hamiltonian lies within the class of functions that our ansatz can represent.

Even in the case of random gauge configurations corresponding to the strong coupling limit, where each of the 10 random seeds yields an essentially distinct fermionic Hamiltonian to solve, every realisation reaches sub-$0.1\%$ error within $\sim 600$ iterations. This shows that even solutions to interacting fermionic systems can be expressed by our ansatz.

Whilst it is more challenging to solve the strong coupling limit than the free theory, clearly the ansatz is quite capable of representing the ground state of the fermionic sector of the SU(2) gauge theory Hamiltonian.

\subsubsection{Strong Coupling}\label{sec:strong_coupling_benchmark}
One can also consider the Hamiltonian in the limit of large, but finite, $g^2$ -- in effect a perturbative expansion in powers of $g^{-2}$ away from the random links of the previous Section. Via this expansion, gauge fields dynamics return and so we are testing the interactions between the gauge fields and fermions explicitly. In Ref.~\cite{rouxinol2026neural}, the authors propose a spin$-\frac{1}{2}$ Hamiltonian that is, to second order in perturbation theory, such a limit of the same staggered fermion Hamiltonian used here, with two trivial modifications. In their work they add a prefactor, $t$, to the $H_{GM}$ term and remove the constant $4L^2/(g^2a_s)$ in $H_B$ that comes from the sum over 1, meaning that, in terms of~\cref{eq:Ham_all_constants}, for this Section only, we will consider the Hamiltonian:
\begin{equation}
    H' = H_E + H_B - \frac{4L^2}{g^2a_s} +  H_M + t H_{GM}.
\label{eq:Hamiltonian_Emonts_form}
\end{equation}
With $t$ now inserted, we can clarify that the perturbative expansion is for $g^2\gg m,t$ (\textit{i.e.} $H_E$ dominates, with $H_M$ and $H_{GM}$ as corrections). The resulting effective Hamiltonian is given by
\begin{equation}
    H'_{\text{eff}} = \sum_{\vec{n}}m(-1)^{\vec{n}}(1+\sigma^z(\vec{n})) + \frac{2t^2}{3g^2}\sum_{\vec{n}, \mu}\Big( \vec{\sigma}(\vec{n})\cdot \vec{\sigma}(\vec{n}+\mu)- 1 \Big).
\label{eq:spin_Hamiltonian}
\end{equation}
Here, $\vec{\sigma}(\vec{n})$ are Pauli matrix-valued variables defined at each lattice site. 
The derivation is shown in~\cref{sec:app:strong_pert}\footnote{Note, however, that this form differs from that presented in~\cite{rouxinol2026neural}.}. This form agrees with~\cite{PhysRevD.37.2300} in that in this limit the lattice SU(2) gauge theory Hamiltonian with staggered fermions resembles the Heisenberg antiferromagnetic model. 

\begin{figure}
    \centering
    \includegraphics{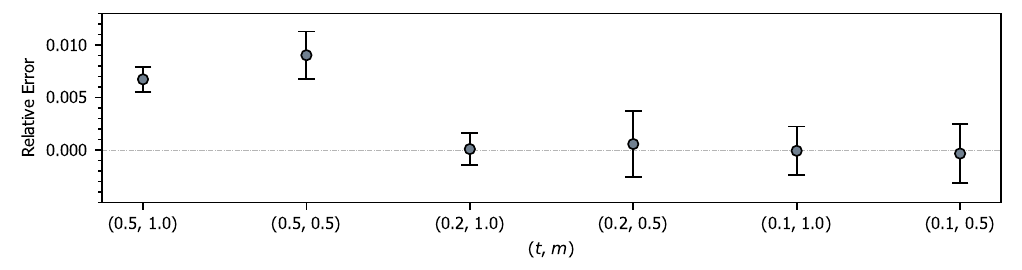}
    \caption{The relative error between the exact solution of the effective Hamiltonian in~\cref{eq:spin_Hamiltonian} and the variational solution found for the full Hamiltonian of~\cref{eq:Hamiltonian_Emonts_form} with $g^2=20$. The relative error is defined as $(E_{\text{eff}} - E_\theta)/E_{\text{eff}}$ (with all negative energies). All simulations were performed on a $4\times 4$ lattice and run for 1,000 iterations. The individual data for $E_\theta$ and $E_{\text{eff}}$ can be found in~\cref{tab:app:data_for_benchmarks}.}
    \label{fig:strong_coupling}
\end{figure}

For small systems, this spin Hamiltonian can be analytically solved; we can find the ground state using Lanczos methods~\cite{lanczos1950iteration} and this will act as our reference energy, $E_{\text{eff}}$. We will compare the energy found by our variational algorithm applied to the Hamiltonian~\cref{eq:Hamiltonian_Emonts_form} with $g^2=20$ against the exact ground state energy from the spin Hamiltonian~\cref{eq:spin_Hamiltonian}. However, as the exact energies originate from solving a different Hamiltonian which differs by perturbative corrections of $\mathcal{O}(mt^2g^{-4})$, the energies are not guaranteed to match exactly. The comparison is shown in~\cref{fig:strong_coupling} and the individual energies are reported in~\cref{tab:app:data_for_benchmarks} of~\cref{sec:app:data_in_tables}.

The first thing apparent from~\cref{fig:strong_coupling} is that for $t\leq 0.2$ the results agree remarkably, well within errors. The errors for these data are purely statistical: they are the standard error on the mean over the ensemble of gauge fields in the final iteration of training, and therefore do not capture any variance resulting from small changes to the ansatz during the final iterations of training; they also do not capture errors arising from truncating the perturbative expansion. For $t=0.5$, however, the data do not agree within errors. As the perturbative expansion assumes $g\gg t,m$, this could be a sign either that for larger $t$ the expansion is less valid, or that these variational states only agree with the ground state energy up to a relative error of $\sim 10^{-2}$. Given that in~\cref{fig:fermion_sector} we showed that the ansatz was capable of representing the ground state of the strong coupling limit (with $t=1.0$) to a relative error of $\sim10^{-4}$, and that the data in~\cref{fig:strong_coupling} where the perturbation theory is most valid are the ones with the strongest agreement, it seems more likely that the discrepancies are caused by truncating the perturbative expansion. 

Regardless of the origins of the slight differences in~\cref{fig:strong_coupling}, we have shown that our ansatz is able to capture the ground state of the free fermionic theory to a relative error of $10^{-14}$, the infinitely-strong coupling limit to a relative error of $\sim10^{-4}$, and the perturbative expansion of $g \gg m,t$ to a relative error ranging from $\sim10^{-5}$ to $\sim10^{-2}$. It remains to be seen if these final differences are attributable to harder-to-find ground states or perturbative errors. 

\subsection{Intermediate Couplings} \label{sec:intermediate_g}

Now that we have shown that our ansatz can accurately capture the ground state energy in both the strong and weak coupling limits, it is interesting to ask how the ground state energy changes at intermediate $g^2$. For this Section we will work with fixed $m=0.5$.

One of the design features that we chose for our ansatz is to allow for smaller systems to seed the training of larger systems: the parameter count does not grow with system size, and so we can train our ansatz for longer on smaller (cheaper) lattices, and then fine-tune on larger lattices. We therefore train for 2,000, 500, 250, and 25 iterations on lattices of size $4\times 4, 6\times 6, 8\times 8,$ and $10\times 10$ respectively, with the training for the larger system starting with the final variational parameters emerging from the smaller system's training. More details of this training regime are given in~\cref{sec:app:optimisation_details}. The cost of training the ansatz, as well as the cost of just estimating the variational energy, is also shown in~\cref{sec:app:optimisation_details}, with the result being that the time taken for computing the energy scales proportional to $N^{3.4}$, for $N$ lattice sites, and similar for the full iteration of training (computing expectation values as well as gradients to the variational parameters)\footnote{The time taken for a full iteration of training seems to be a constant factor larger than this, but given GPU memory limitations we could not extract a faithful enough fit to present a scaling behaviour.}. Therefore, it is very advantageous to be able to transfer learning from smaller systems. Furthermore, once trained, the ansatz can be applied to larger systems where training may not be possible.

\begin{figure}
\centering
  \includegraphics{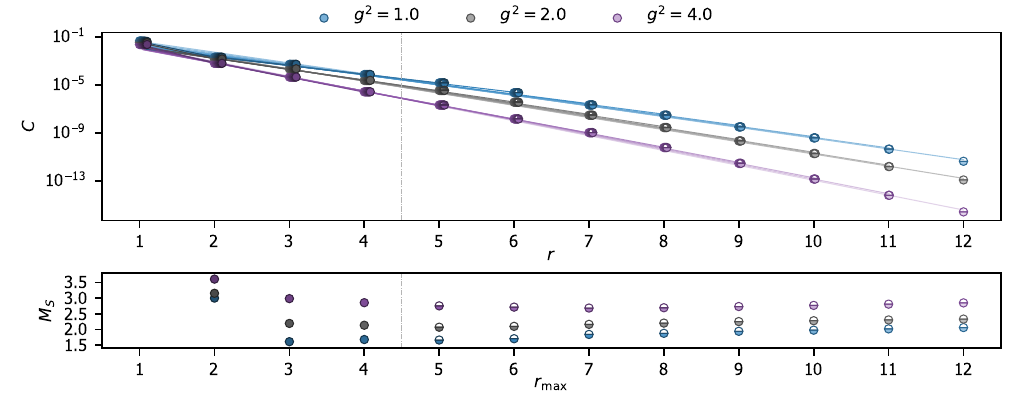}
\caption{(top) The meson correlation function defined in~\cref{eq:meson_correlator} for a range of fermion separations, $r$. Data are computed on a range of lattice sizes, from $L=4$ to $L=26$, with the lighter shades for larger lattices. Measured data are shown as markers, and the fits for the screening mass are shown as the many overlapping solid lines. The data are shifted horizontally slightly to highlight the agreement between different sized lattices. (bottom) Screening masses, $M_S$, fit to to correlators using $C(r) = Ae^{-M_S r}$ from the range $r\in[1,r_{\text{max}}]$. Filled markers are for data measured on lattices for which the ansatz was trained, half-filled markers are for measurements on larger lattices that what was trained for. Error bars do not contribute significantly on this scale and are thus suppressed for clarity. }
\label{fig:correlator_plot}
\end{figure}

This, however, is not the end of the story when it comes to measuring observables at scale: the computational cost of measuring the energy is dominated by the electric term; we can compute observables that do not contain this on much larger systems. To see if our ansatz is able to capture long range correlations, even on systems beyond that upon which is what trained, we measured the fermion correlation function, $C(r)$, defined, for the number operator $\mathfrak{n}_{\vec{n}}=\sum_{\alpha=1,2}\chi^\dagger_\alpha(\vec{n})\chi_\alpha(\vec{n})$, as
\begin{equation}
    C(r) = \frac{1}{2L^2} \sum_{\substack{\vec{n}\in \Lambda \\ R \in [0,L)}} \left( \left[\big\langle \mathfrak{n}_{(n_{1},n_{2})} \mathfrak{n}_{(n_{1}+r,n_{2}+R)}\big\rangle - \big\langle  \mathfrak{n}_{(n_{1},n_{2})} \big\rangle \big\langle \mathfrak{n}_{(n_{1}+r,n_{2}+R)}\big\rangle \right ] + \left[r \leftrightarrow R\right] \right),
    \label{eq:meson_correlator}
\end{equation}
for fermion separation, $r$, and all transverse distances, $R$. By loose analogy with QCD we will refer to this as a meson correlation function, but note that in contrast to the timeslice propagators used for hadron spectroscopy in lattice QCD, $C(r)$ probes a {\em spacelike} displacement. The local estimator for this, when $r>0$, is
\begin{equation}
    C_{loc}(r) = -\frac{1}{2L^2} \sum_{\substack{\vec{n}\in \Lambda \\ R \in [0,L) \\ \alpha,\beta=1,2}} \left( 
    P^\Psi_{(n_{1}+r,n_{2}+R), \beta, (n_{1}, n_{2}), \alpha} 
    P^\Psi_{(n_{1},n_{2}), \alpha, (n_{1}+r, n_{2}+R), \beta}
    + \left[r \leftrightarrow R\right] \right),
\end{equation}
as shown in~\cref{sec:app:meson_correlator_local_estimator}. This observable is much cheaper to compute and thus allows us to explore larger lattices. In~\cref{sec:app:optimisation_details} we show that until $L=28$ the time taken to compute the correlation function scales as $N^{1.3}$, and whilst on lattices beyond this and up to a $44\times 44$ lattice the scaling is slightly worse ($N^{2.4}$), this is still only $~\sim 15$ minutes per $r$ at $L=44$ on a single GPU\footnote{It is not yet clear if it is wise to extrapolate to $L=44$, and so we show the correlation functions only for more modest sized lattices.}.  In~\cref{fig:correlator_plot} we show the correlation function computed on lattices up to $L=26$. The correlation functions for $L=4,6,8,$ and $10$ are measured after training the ansatz for those system sizes respectively, for data on $L=12$ and above the parameters corresponding to the ansatz trained on $L=10$ are used. From this correlator we can extract the \textit{screening mass}, $M_S$, by fitting the form $C(r) = A e^{-M_Sr}$. For relativistic fermions, there is a contribution from ``backwards-moving'' states which has exactly the same form but with a negative mass, so we show the data only for the first half of the lattice, where the positive mass dominates. \cref{fig:correlator_plot} also contains the fitted $M_S$, using the range $r=[1,r_{\text{max}}]$, where we choose $r_{\text{max}} = L/2-1$ for each lattice. One can see that for $r_{\text{max}} = 2$ the fitted mass is significantly higher than the rest. Considering now $r_{\text{max}} > 2$, for $g^2=1.0$ there is some change in the fitted mass when extending beyond the lattice upon which the ansatz was trained, but for other values of $g^2$ this is less pronounced. The origin of these differences is not clear: at small $r$ there could be  ``excited state'' contributions to the correlator\footnote{This terminology strictly only applies to the temporal correlations studied in Euclidean field theory, but one could equally well define a transfer matrix for spatial displacement.}, and thus the screening mass only becomes dominated by the ground state at sufficiently large $r$, however these could also be caused by correlations not learned during the training of our ansatz. Whilst the physical interpretation of this screening mass is non-trivial -- one must first establish the fermion mass renormalisation and then take continuum and infinite volume extrapolations -- we have demonstrated that our ansatz is not only able to be used on larger systems, but may also be able to extract meson masses in large systems. Furthermore, the behaviour of these correlators is in qualitative agreement with expectations: at large $g$ the electric field dominates and individual links become more random, this decreases longer range correlations and increases the screening mass; both effects can be seen in~\cref{fig:correlator_plot}.

\begin{figure}
    \centering
    \begin{subfigure}{0.49\textwidth}
         \centering
         \includegraphics{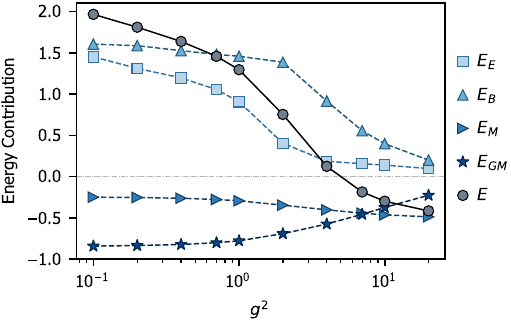}
     \end{subfigure}
    \begin{subfigure}{0.49\textwidth}
         \centering
         \includegraphics{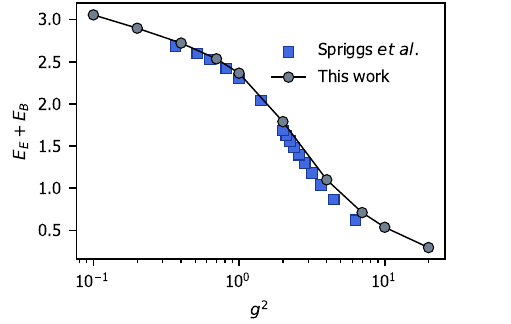}
     \end{subfigure}
    \caption{(left) The contribution to the ground state energy from each of the components of the Hamiltonian, $E_E, E_B, E_M,$ and $ E_{GM}$, as well as the total ground state energy $E$, found by the neural network wavefunction on a lattice of size $14\times 14$ with $m=0.5$. (right) The total energy from the pure gauge terms ($E_E+E_B$) from this work compared to a similar analysis in pure gauge SU(2) from~\cite{spriggs_PRL,spriggs_zenodo} at $L=12$. The error bars do not contribute meaningfully on either scale and are thus omitted for clarity.}
    \label{fig:final_g_sweep}
\end{figure}

Having established that our ansatz is capable of capturing non-local correlations, it is worth noting that the Hamiltonian does not appear to be particularly sensitive to an increase in system size at the couplings considered in this work. Due to the computational cost involved with computing $\expval{H_{E,loc}}$, the largest system upon which we can currently compute the energy on a single Nvidia H100 GPU is $L=14$. Despite training the ansatz on lattices of increasing size, there is little change in the energy beyond statistical noise; the relative change of the energy with system size is shown in~\cref{sec:app:optimisation_details}. Given this, then, we will explore how the energy varies with $g^2$ at $L=14$. \cref{fig:final_g_sweep}~(left) shows the contributions from each of the individual terms in the Hamiltonian (\cref{eq:Ham_all_constants}), as well as the total energy, against $g^2$. The variances of these variational solutions are presented in~\cref{sec:app:data_in_tables}. One immediate observation of this Figure is that, as we are at half filling, the contributions from the fermionic terms are negative as we are correctly filling the states below the Fermi level. Furthermore, these data are in line with the expectation that the magnetic term should drop across the crossover region (from small $g$ to large). This agreement is further compounded by~\cref{fig:final_g_sweep}~(right) where we show the energy from the pure gauge sector ($E_E+E_B$) compared to the same energy sources measured for pure gauge SU(2) in~\cite{spriggs_PRL,spriggs_zenodo} (albeit measured at $L=12$). The pattern of these data can be explained as follows: to leading order, fermion dynamics renormalise the coupling, $g$, such that this renormalised coupling is smaller than the bare coupling; thus, in essence, the bare coupling used for this work needs to be larger than it does in the absence of fermions, and so the data with fermions should be shifted to the right relative to the pure gauge case. This effect is small, however, suggesting that at this value of bare fermion mass there is not much fermion feedback on the pure gauge sector.

\section{Conclusion}\label{sec:conclusions}
In this work we have presented a unified ansatz that is able to learn a representation of the ground state wavefunction of SU(2) lattice gauge theory with staggered fermions: we have demonstrated this in both the strong and weak coupling limits where exact solutions lie. In the weak coupling limit we achieve a relative error of $10^{-14}$, in the strong coupling limit a relative error of $\sim 10^{-4}$, and a relative error of between $10^{-2}$ and $10^{-5}$ in a strong coupling perturbative expansion -- and even here, perturbative corrections cannot be ruled out as the cause of the larger deviations. It would be interesting to see how things compare to higher orders of this perturbative expansion. Beyond benchmarking, we have shown that the ansatz is capable of capturing long-range correlations by being comprised of long paths of links connecting distant fermions yet built from inexpensive operations, and even that this ansatz can be easily applied to systems beyond those upon which it was trained. We were able to show the increased screening effect caused by the large electric field contributions at large $g$, and even make an initial attempt to extract screening masses of mesons. We also showed the contributions to the total energy from each of the individual sources, with the fermionic contributions demonstrating that the energy levels below the Fermi-level are correctly filled, and that the pure gauge sector receives only minor changes relative the earlier work in the pure gauge theory: a change that aligns with the expected effect of the fermions to polarise the vacuum, renormalising the Yang-Mills coupling. In an effort to maintain a close relationship between these variational approaches and the physical systems with which they represent, we argued that there are two technical considerations when studying SU(2) lattice gauge theory with staggered fermions in $2+1$~dimensions: firstly, the mass term as written in~\cref{eq:Ham_all_constants} is not parity invariant in the most natural definition of parity, and thus one must be aware that this lattice system may then not represent the desired continuum physics; secondly, there is no symmetry protecting the fermion mass from acquiring an additive renormalisation, and so it is non-trivial to find the massless point. We also present an alternative mass term that is parity invariant and could perhaps be used to tune to zero fermion mass. 

In order to achieve the principled ansatz that we presented here, we specialised to the case of half-filling: one electron of each colour per site. It would be interesting to extend this ansatz to other fillings to explore another range of physical phenomena. We also showed that despite being able to capture correlations over large distances, our variational energies did not change significantly with energy. This could suggest that the Hamiltonian is not sensitive enough to such long-range order at the couplings we studied here, and that perhaps other observables would be needed to verify the quality of the learned representation of the wavefunction. We also showed that the ability to measure observables on large systems strongly depends on the nature of the observable, with correlators scaling in time as $N^{1.3}$ (for $N=L^2$ lattice sites) up until $L=28$, and $N^{2.4}$ up to $L=44$ (with the increase likely caused by finite memory on a single GPU); however, the equivalent scaling for the Hamiltonian is $N^{3.4}$ (up to $L=14$). The final increase is due to the electric term in the Hamiltonian; exploring a model with a simpler Jacobian, $\partial e^{iF}$, would reduce the use of expensive matrix exponential operations, or trying to replace computations of this Jacobian with Jacobi-vector products could improve scaling. Such alterations would be interesting to follow up on in further work. Furthermore, the fermionic component of the ansatz was chosen as it can represent the ground state of any fermionic bilinear Hamiltonian, however, as there are pure gauge terms present, it remains to be seen if these can strongly dominate the dynamics enough to go beyond the fermionic states that can be represented by our ansatz. 

By introducing an ansatz that can verifiably represent the ground state wavefunction in the known limits, can capture long range correlations on large systems, and possibly even tune the renormalised fermionic mass, we make possible the study of gauge theories with dynamical fermions in a reliable way that can be done both at scale and at physically relevant parameter regimes. This further creates a bridge between the Euclidean and Hamiltonian formulations of lattice gauge theories, both in system size and in the physical parameter ranges simulated. Beyond this, with verifiable ans\"atze where solutions exist, we are now better equipped to explore regimes where there are no known solutions; we showed with at intermediate $g$, but in principle this can be extended to non-equilibrium phenomena or time evolved systems, or to systems away from half-filling, corresponding to a non-zero baryon density. Both of these final extensions serve more than just the high-energy physics community: as we have shown that we can simulate gauge theories with a non-parity-invariant mass, reminiscent of Chern-Simons theories, it would be interesting to explore the phenomena more of interest to the condensed matter communities such as the fractional quantum Hall effect. We also proposed an alteration to the Hamiltonian of SU(2) lattice gauge theory with staggered fermions to permit a parity-invariant mass term, and thus could explore theories such as cuprate superconductors, topological insulators, and graphene.

\section{Data Availability}
All of the code and data required to run the simulations in this work, or to reproduce the figures, are available at \cite{spriggs_fermion_gitlab,spriggs_fermion_zenodo}. This code is built upon \textsc{NetKet}~\cite{netket3:2022,netket2:2019}, \textsc{JAX}~\cite{jax2018github,deepmind2020jax}, and \textsc{Flax}\cite{flax2020github}.

\section{Acknowledgements}
TS would like to thank Patrick Emonts, Julian Bender, and Agnes Valenti for interesting discussions, and Lena Funcke for bringing our attention to Refs.~\cite{Dempsey:2022nys,angelides2023computing}. JN would like to thank Gabriel Rouxinol and Jad C Halimeh for early discussions. This research was supported in part by grant NSF PHY-2309135 to the Kavli Institute for Theoretical Physics (KITP). This work is part of the project Engineered Topological Quantum Networks (Project No.VI.Veni.212.278) of the research program NWO Talent Programme Veni Science domain 2021 which is financed by the Dutch Research Council (NWO). This publication is also part of the project Optimal Digital-Analog Quantum Circuits with file number NGF.1582.22.026 of the research programme NGF-Quantum Delta NL 2022 which is (partly) financed by the Dutch Research Council (NWO) and the Dutch National Growth Fund initiative Quantum Delta NL. This project was supported by the Kavli Foundation. \textit{AI usage statement:} The transformation presented in \cref{sec:app:positive_negative_mass} was found by GPT-6 Astra, and Claude was used to streamline existing code used for this paper (Fable 6), for adjustments to the Figures (Sonnet 5.5), and to help write up, and assess the third order contributions to, the expansion in~\cref{sec:app:strong_pert} (Sonnet 5.5). The authors take full responsibility for these additions.

\bibliography{bibliography}

\appendix

\section{$h_{GM}$ as a Direct Sum}\label[app]{sec:app:h_gm_as_sum}

To achieve a parametrised function that contains the ground state of the fermionic terms in the Hamiltonian (\cref{eq:Ham_all_constants}), we exploit the fact that the matrix $h_{GM}$ has one further property that stems from the bipartiteness of the staggered fermion formalism: it can be broken down into a direct sum of smaller matrices. If one rearranges the rows and columns such that all the even $\vec{n},\vec{m}$ are first, followed by all of the odd $\vec{n},\vec{m}$, then as there are only links of length one this means that $h_{GM}$ contains only zero entries for all even-even or odd-odd matrix elements. In this ordering
\begin{equation}
    h_{GM} = \begin{pmatrix}
        0 & K \\
        K^\dagger & 0
    \end{pmatrix},
\end{equation}
where $K$ is a $D \times D$ square matrix. By performing singular value decomposition (SVD) on of $K$ we get $K=W_e \Sigma W_o^\dagger$, where $\Sigma=\text{diag}(\tau_0, \tau_1,\dots,\tau_{D-1})$ contains the real-valued singular values of $K$ along its diagonal. If we combine the $W_e$ and $W_o$ matrices into a larger matrix, we can rotate $h_{GM}$ into a simpler form
\begin{equation}
    h_{GM} = \begin{pmatrix}
        W_e & 0 \\ 0 & W_o
    \end{pmatrix}^\dagger\begin{pmatrix}
        0 & K \\
        K^\dagger & 0
    \end{pmatrix}\begin{pmatrix}
        W_e & 0 \\ 0 & W_o
    \end{pmatrix} =
    \begin{pmatrix}
        0 & W_e^\dagger K W_o \\ W_o^\dagger K^\dagger W_e & 0 
    \end{pmatrix} = 
    \begin{pmatrix}
        0 & \Sigma \\ \Sigma & 0 
    \end{pmatrix} =
    \begin{pmatrix}
        0 & 0 & \dots &\tau_0 & 0 & \dots\\
        0 & 0 & \dots & 0 & \tau_1 & \dots \\
        \vdots & \vdots & \ddots & \vdots & \vdots & \ddots\\
        \tau_0 & 0 & \dots & 0 & 0 & \dots \\
        0 & \tau_1 & \dots & 0 & 0 & \dots \\
        \vdots & \vdots & \ddots & \vdots & \vdots & \ddots \\
    \end{pmatrix}.
\end{equation}
Returning back to the original ordering of $\vec{n},\vec{m}$ yields
\begin{equation}
    h_{GM} = \begin{pmatrix}
        0 & \tau_0 & 0 & 0 & \dots \\
        \tau_0 & 0 & 0 & 0 & \dots \\
        0 & 0 & 0 & \tau_1 & \dots \\
        0 & 0 & \tau_1 & 0 & \dots \\
        \vdots & \vdots & \vdots & \vdots & \ddots
    \end{pmatrix} = h_{GM,0} \oplus h_{GM,1} \oplus \dots\oplus h_{GM,D-1}.
\label{eq:h_GM_as_subsytems}
\end{equation}

\section{Spanning the Subspaces of $h_{GM}$}\label[app]{sec:app:Pauli_triples}
In the main text we claimed that three specific matrices act as a Pauli triple in each subspace of $h_{GM}$: $\varepsilon,h_{GM},$ and $\Gamma$ from~\cref{eq:generators}. In this Appendix we will verify this claim (and provide a normalisation that we left out of the main text for simplicity). As we saw in~\cref{sec:app:h_gm_as_sum}, $h_{GM}$ can be decomposed into a direct sum of $2\times 2$ subspaces using a combination of reordering the basis to-and-from `even,even,even,...odd,odd,odd` and SVD. We can further use these SVD matrices to show that in each subspace the three matrices act like the three Pauli matrices. 

Staring with the decomposition $K=W_e\Sigma W_o^\dagger$ and multiplying on the right by $W_o$ yields $K W_o =W_e\Sigma$, taking the $i^\text{th}$ column of each side gives
\begin{equation}
    (K W_o)_i = K w_o^{(i)} = (W_e \Sigma)_i = \tau_i w_e^{(i)},
\end{equation}
where $w_e^{(i)}, w_o^{(i)}$ are the $i^\text{th}$ column of $W_e, W_o$ respectively. Doing a similar treatment but starting with $K^\dagger$ gives the relation 
\begin{equation}
    K^\dagger w_e^{(i)} = \tau_i w_o^{(i)}.
\end{equation}
We now elevate these $w_e$ ($w_o$) columns, that are vectors on only the even (odd) sites, to vectors on the whole lattice by defining: 
\begin{equation}
    u^{(i)} = \begin{pmatrix}
        w_e^{(i)}\\0
    \end{pmatrix}
    , v^{(i)} = \begin{pmatrix}
        0\\w_o^{(i)}
    \end{pmatrix}.
\end{equation}
These are now two orthonormal vectors in the $i^\text{th}$ subspace of $h_{GM}$: orthogonal as their inner product is trivially 0, and normal as they are each composed of a single column of a unitary matrix. We will now show that they span the subspace of $h_{GM}$.

By acting on $u^{(i)}$ and $v^{(i)}$ with $h_{GM}$ we will see that we never leave the subspace spanned by $u^{(i)}$ and $v^{(i)}$:
\begin{equation}
    \begin{split}
        h_{GM} u^{(i)} &= \begin{pmatrix}
            0 & K \\ K^\dagger & 0
        \end{pmatrix} 
        \begin{pmatrix}
            w_e^{(i)} \\ 0
        \end{pmatrix} = 
        \begin{pmatrix}
            0 \\ K^\dagger w_e^{(i)}
        \end{pmatrix} =
        \begin{pmatrix}
            0 \\ \tau_i w_o^{(i)}
        \end{pmatrix} = \tau_i v^{(i)}, 
        \\
        h_{GM} v^{(i)} &= \begin{pmatrix}
            0 & K \\ K^\dagger & 0
        \end{pmatrix} 
        \begin{pmatrix}
            0 \\ w_o^{(i)}
        \end{pmatrix} = 
        \begin{pmatrix}
            K^\dagger w_o^{(i)} \\ 0
        \end{pmatrix} =
        \begin{pmatrix}
            \tau_i w_x^{(i)} \\ 0
        \end{pmatrix} = \tau_i u^{(i)}.
    \end{split}
\end{equation}
Therefore $u^{(i)}$ and $v^{(i)}$ are the 2-dimensional invariant subspace of the  $i^\text{th}$ subspace of $h_{GM}$. 

In a similar fashion, acting on $u^{(i)}$ and $v^{(i)}$ with the other two generators will establish them as a valid choice of a Pauli triple in each subspace, meaning that linear combinations of these generators (along with the identity matrix\footnote{When these generators enter the ansatz of~\cref{eq:U_ito_Cheby} the identity will only contribute a global phase, and so we do not consider it going forward.}) form general vectors in each subspace.

Starting with $\varepsilon$, remembering that we are in the ordering where all even sites are first, we have:
\begin{equation}
\begin{split}
    \varepsilon u^{(i)} &= \begin{pmatrix}
        1 & 0 \\ 0 & -1
    \end{pmatrix}
    \begin{pmatrix}
            w_e^{(i)} \\ 0
    \end{pmatrix} =
    \begin{pmatrix}
            w_e^{(i)} \\ 0
    \end{pmatrix} = u^{(i)}, 
    \\
    \varepsilon v^{(i)} &= \begin{pmatrix}
        1 & 0 \\ 0 & -1
    \end{pmatrix}
    \begin{pmatrix}
            0 \\ w_o^{(i)} 
    \end{pmatrix} =
    \begin{pmatrix}
            0 \\ -w_o^{(i)}
    \end{pmatrix} = -v^{(i)}. \\
\end{split}
\end{equation}
Finally, $\Gamma = ih_{GM}\varepsilon $ acting on the same vectors gives:
\begin{equation}
\begin{split}
    \Gamma u^{(i)} &= i\begin{pmatrix}
        0 & -K \\ K^\dagger & 0
    \end{pmatrix}
    \begin{pmatrix}
            w_e^{(i)} \\ 0
    \end{pmatrix} =
    \begin{pmatrix}
            0 \\i K^\dagger w_e^{(i)} 
    \end{pmatrix} = 
    \begin{pmatrix}
            0 \\ i \tau_i w_o^{(i)}
    \end{pmatrix} = i \tau_i v^{(i)}
    \\
    \Gamma v^{(i)} &= i\begin{pmatrix}
        0 & -K \\ K^\dagger & 0
    \end{pmatrix}
    \begin{pmatrix}
            0 \\ w_o^{(i)} 
    \end{pmatrix} =
    \begin{pmatrix}
            -i K w_o^{(i)} \\ 0
    \end{pmatrix} = 
    \begin{pmatrix}
            -i \tau_i w_e^{(i)} \\0
    \end{pmatrix} = -i \tau_i v^{(i)}.
\end{split}
\end{equation}

These actions on the invariant subspaces of $h_{GM}$ can be identified as analogies of the action of the three Pauli matrices: $h_{GM}\leftrightarrow \tau_i\sigma_1, \Gamma \leftrightarrow \tau_i\sigma_2, \varepsilon \leftrightarrow \sigma_3$, assuming the following convention:
\begin{equation}
    \sigma_1 = \begin{pmatrix}
        0 & 1 \\ 1 & 0
    \end{pmatrix}, 
        \sigma_2 = \begin{pmatrix}
        0 & -i \\ i & 0
    \end{pmatrix}, 
        \sigma_3 = \begin{pmatrix}
        1 & 0 \\ 0 & -1
    \end{pmatrix}.
\end{equation}

One can also show that, providing one normalises by $\tau_i$ for $h_{GM}$ and $\Gamma$, the usual relations of $\{\sigma_a, \sigma_b\} = 2 \delta_{a,b}$ hold for the generators, too. 

Therefore, providing that we account for the factors of $\tau_i$, we are free to treat these generators as a Pauli triple in each of the subspaces of $h_{GM}$. They are the ideal candidates for exploring the variational space in which our ground state may lie. As we want to avoid having to explicitly do any eigenvalue decomposition, we will use $\varepsilon, h_{GM}$, and $\Gamma$ without any normalisation, as each will get a prefactor in the ansatz anyway, and so the required rescaling can be learned.

\section{Gauge Field Sampling} \label[app]{sec:app:gauge_field_sampling}
As this remains unchanged from our previous work on pure gauge SU(2) lattice gauge theory -- because the samples are still drawn from the pure gauge distribution, and the fermionic physics remains in the observables -- we will point the reader to that work for a more thorough introduction~\cite{spriggs_PRL}. Here, however, will be all of the final results required to fully understand how we sample the gauge fields, just in a more condensed form. 

The two main features of the gauge field sampling are: representing the gauge fields in a way that allows for simple computation of expectation values, and providing a flexible ansatz that maps from a configuration of gauge fields to a complex number. 

Working in the magnetic basis, meaning working with the actual matrix-valued link variables as basis vectors, the most difficult term in the Hamiltonian is the derivative term ($H_E$ from~\cref{eq:Ham_all_constants}). However, as was shown in~\cite{PhysRevD.31.3201}, if one writes the SU(2)-valued link variables in the Euler angle parametrisation:
\begin{equation}
    U_\mu(x) = \cos\left(\frac{\rho}{2}\right) \mathbb{I} - i \mathbbm{n} \cdot\vec{\sigma}\sin\left(\frac{\rho}{2}\right),
    \label{eq:link_ito_polars}
\end{equation}
where $\mathbbm{n} = (\sin\zeta\cos\phi, \sin\zeta\sin\phi, \cos\zeta)$ given $0\leq \rho \leq 2\pi$, $0\leq \zeta \leq \pi$, and $0\leq \phi \leq 2\pi$, $\mathbb{I}$ is the identity matrix, and $\vec{\sigma}$ is a vector of Pauli matrices, then the $H_E$ term becomes the Laplace-Beltrami operator on $S^3$
\begin{equation}\label{eq:EE}
    E^2 = -\frac{1}{4}\nabla^2_{S^3}.
\end{equation}
The only other pure gauge term in~\cref{eq:Ham_all_constants} involves multiplying links, which can be performed using any parametrisation.

As for the flexible ansatz: first the links are transformed equivalently through the use of two configuration-to-configuration parametrised layers (by configuration-to-configuration we mean that the entire lattice of links is input, and a new, valid, entire lattice of links is also the output of these transformations); secondly, this output configuration is fed into a physics-informed, gauge invariant final layer that outputs a single complex number. The first of these layers converts every link into a plaquette, uses a convolutional neural network (CNN) to update the eigenvalue of these plaquettes, and then finally an updated link is recovered by combining the new plaquette with the inverse of the original plaquette. This transformation was originally proposed in~\cite{kanwar2020equivariant} and can be written with the plaquette update as
\begin{equation}
    P_{\mu, \nu}(\vec{n}) = V e^{i \lambda} V^\dagger \to P'_{\mu, \nu}(\vec{n}) = V f(\lambda,\vec{W}) V^\dagger  ,  
\end{equation}
and the subsequent link update as
\begin{equation}
    U_\mu(\vec{n}) \to U'_\mu(\vec{n}) = P'_{\mu,\nu}(\vec{n}) P_{\mu,\nu}(\vec{n})^\dagger U_\mu(\vec{n}).
    \label{eq:app:link_equivariant_equations-2}
\end{equation}
Here $\lambda = [\lambda_1, \lambda_2]$ is a vector of the sorted eigenvalues of $P$, $V$ are the corresponding eigenvectors, and $f$ is a CNN architecture taking all invariant traced plaquettes, $\vec{W}$, as input. The second transformation considers all untraced plaquettes that start and end at $\vec{n}$, \textit{i.e.}\ $C_{\mu, \nu}^i(\vec{n}) = \{P_{\mu,\nu}(\vec{n}), P_{\mu,-\nu}(\vec{n}), P_{-\mu,\nu}(\vec{n}),  P_{-\mu,-\nu}(\vec{n})\}^i$ and uses a parametrised combination to update a single link:
\begin{align}
    \epsilon_\mu(\vec{n}) &= e^{i\sum_{i}\xi_{\mu,i} [C_{\mu, \nu}^i(\vec{n})]_{aH}}  
    \label{eq:app:node_equivariant_equations-1}
    \\
    U_\mu(\vec{n}) &\to U'_\mu(\vec{n}) = \epsilon_\mu(\vec{n}) U_\mu(\vec{n}),
    \label{eq:app:node_equivariant_equations-2}
\end{align}
where $\xi$ are variational parameters and $aH$ is shorthand for the anti-Hermitian component; this transformation was introduced in Ref.~\cite{favoni2022lattice}. These layers take this form to remain equivariant to gauge transformations. To take this output down to a single scalar, a Jastrow ansatz~\cite{PhysRev.98.1479} is used:
\begin{align}
    \Psi_{Jastrow}(U) &= \prod_{\mu < \nu, \vec{n}} e^{\alpha_\mu W_{\mu, \nu}(\vec{n})} .
\label{eq:app:plaquette_model}
\end{align}
Here, $W_{\mu, \nu}(\vec{n}) = \frac{1}{2}\text{Tr}{P_{\mu, \nu}(\vec{n})}$, and $\alpha$ are complex variational parameters; the product runs over every plaquette on the lattice. This is special case of the final ansatz used in~\cite{spriggs_PRL} that only considers single plaquettes; we chose this since there is now no need for any extra parameters when scaling to larger systems.

All of the variational parameters, those of the CNN, $\xi$, and $\alpha$, are considered the pure gauge parameters $\theta_G$ spoken of in the main text and in~\cref{fig:workflow_figure}. The composition of both equivariant layers~\cref{eq:app:link_equivariant_equations-2},~\cref{eq:app:node_equivariant_equations-2}, and the invariant layer~\cref{eq:app:plaquette_model} are the parametrised distribution $\Psi_G(U,\theta_G)$ from~\cref{eq:formal_form_of_ansatz}, and thus this is, up to a square, the function from which we want to sample gauge fields.

To collect this ensemble of gauge fields drawn from $|\Psi_G(U,\theta_G)|^2$ we opt for a Metropolis-Hastings algorithm~\cite{Metropolis:1953am,Hastings:1970aa} to collect a Markov chain of configurations, with $|\Psi_G(U,\theta_G)|^2$ acting as the accept/reject probability. We propose new updates by generating an independent random matrix near the identity for each site and then multiply these with the current configuration; we can tweak how close this random perturbation is to the identity in order to tune the acceptance rate, aiming for an acceptance rate of $\sim57\%$.

\section{Fermionic Gaussian States} \label[app]{sec:app:FGS}
There are several key features of fermionic Gaussian states (FGS) that we will exploit in this work. Whilst this will not be a complete introduction, we will try and bring readers up to speed with this toolkit before defining the elements that we use. We also point the reader to Ref.~\cite{Surace_2022} for further reading.

\subsection{Analytic Example}\label[app]{sec:app:analytic_FGS}
Whilst this paradigmatic example is not of use in this work, it may still be instructive to show how the basics of FGS work. We will consider a system without colour, defined on the same lattice as the main text, but with a Hamiltonian containing only fermionic bilinear terms. We will denote this toy Hamiltonian $\mathbb{H}_\text{toy}$ and it takes the general form:
\begin{equation}
    \mathbb{H}_\text{toy} = \sum_{\vec{n},\vec{m}\in\Lambda}\chi^\dagger_{\vec{n}} \mathbbm{h}_{\vec{n},\vec{m}}\chi_{\vec{m}}.
\end{equation}
We will stick with this notation throughout: capital $H$s being the full Hamiltonian, and lowercase $h$s for the version that sits between the fermionic operators.

Say we want to find the ground state energy of this system at specific number of fermions, $N_{f}$, the key is to find a basis that diagonalises $\mathbbm{h}$. Assuming that this can be done (that this matrix is not prohibitively large), we can use the unitary rotations that diagonalise $\mathbbm{h}$ to perform a Bogoliubov-Valatin transform of the original fermions (to maintain gauge invariance, we do not mix creation operators with annihilation operators in this transformation). If we denote these new fermionic creation and annihilation operators as $\psi^\dagger, \psi$, then this process goes as
\begin{equation}
\begin{split}
    \mathbb{H}_\text{toy} &= \sum_{\vec{n},\vec{m}\in\Lambda}\chi^\dagger_{\vec{n}} \mathbbm{h}_{\vec{n},\vec{m}}\chi_{\vec{m}} = \sum_{\vec{n},\vec{m}\in\Lambda}\chi^\dagger_{\vec{n}} (V^\dagger \tilde{\mathbbm{h}}V )_{\vec{n},\vec{m}}\chi_{\vec{m}}\\ 
    &= \sum_{\vec{n},\vec{m}\in\Lambda}(\chi^\dagger V^\dagger)_{\vec{n}} \tilde{\mathbbm{h}}_{\vec{n},\vec{m}} (V\chi)_{\vec{m}} = \sum_{\vec{n}\in\Lambda}\psi^\dagger_{\vec{n}} \tilde{\mathbbm{h}}_{\vec{n},\vec{n}}\psi_{\vec{n}},
\end{split}
\end{equation}
where the final sum over $\vec{m}$ can be done as we know that $\tilde{\mathbbm{h}}$ is diagonal by construction. So, by performing the rotations $\chi \rightarrow V\chi \equiv \psi, \chi^\dagger \rightarrow \chi^\dagger V^\dagger\equiv\psi^\dagger$ we have found a basis in which these new fermionic modes are no longer coupled to each other. In this new basis we can write the expectation value (with respect to an unknown ground state $\ket{\text{GS}}$) as
\begin{equation}
    E_\text{GS} := \bra{\text{GS}}\mathbb{H}_\text{toy}\ket{\text{GS}} = \sum_{\vec{x},\vec{y}\in\Lambda}\tilde{\mathbbm{h}}_{\vec{x},\vec{y}}  \bra{\text{GS}} \psi^\dagger_{\vec{x}} \psi_{\vec{y}}\ket{\text{GS}} = \sum_{\vec{x},\vec{y}\in\Lambda}\tilde{\mathbbm{h}}_{\vec{x},\vec{y}} P^{\psi}_{\vec{y}, \vec{x}} = \Tr\left[\tilde{\mathbbm{h}}\cdot P^\psi\right],
\label{eq:app:trace_FGS_analytic}
\end{equation}
where $P^{\psi}_{\vec{y}, \vec{x}}:=\bra{\text{GS}} \psi^\dagger_{\vec{x}} \psi_{\vec{y}}\ket{\text{GS}}$ is the covariance matrix of the ground state in the rotated basis of the $\psi$ operators, which tells us which of the possible fermionic modes are occupied. The reason we do this is that we know exactly which modes are occupied in this decoupled basis: it is simply the first $N_{f}$ modes. As the modes do not interact, filling one has no effect on the energy levels of the others, so the way to create the lowest energy state is just to fill up the lowest energy modes. Therefore, $P^{\psi}_{\vec{y}, \vec{x}} = \text{diag}(1,1,..,0,0)$, where the first $N_f$ entries are 1 (occupied mode), and the rest are 0 (unoccupied). The trace in~\cref{eq:app:trace_FGS_analytic} can then be computed to give the ground state energy; one can see that this is simply the sum of the lowest $N_f$ eigenvalues of $\mathbbm{h}$, a rather unsurprising result.

\subsection{Variational Case} \label[app]{sec:app:variational_FGS}
The Hamiltonian considered in this work is a sum of fermionic bilinear terms, but also of terms that contain gauge fields but no fermions at all. As a result, the treatment outlined in~\cref{sec:app:analytic_FGS} does not necessarily solve the whole problem: the ground state of the fermionic terms knows nothing of the pure-gauge terms, while we want to find the ground state of the Hamiltonian in its totality. However, we can still exploit the analytic properties of FGS. In this Section we will outline how to parametrise the family of states that FGS can represent, and give some key expressions that will comprise the local estimators reported in the main text (\cref{eq:all_local_estimators}).

We start by relating the correlation matrix of a fixed reference state to the correlation matrix of a unitary rotation of that state -- specifically a rotation of the form~\cref{eq:unitary_rotation_definition}. Defining the former correlation matrix,
\begin{equation}
    P^{D}_{\vec{x},\alpha, \vec{y},\beta} = \bra{D}\chi^\dagger_{\vec{y},\beta} \chi_{\vec{x},\alpha}\ket{D},
\label{eq:app:P^D_definition}
\end{equation}
the unitary rotation as
\begin{equation}
    \ket{\Psi_F} = e^{iM}\ket{D},
\label{eq:app:unitary_rotation_redefinition}
\end{equation}
for a Hermitian $M$ given by
\begin{equation}
    M = \sum_{\vec{x},\alpha, \vec{y},\beta} \chi^\dagger_{\vec{x},\beta}F_{\vec{x},\alpha, \vec{y},\beta}\chi_{\vec{y},\beta},
\label{eq:app:M_ito_F}
\end{equation}
we want to find the rotated correlation matrix
\begin{equation}
    P^{\Psi}_{\vec{x},\alpha, \vec{y},\beta} = \bra{\Psi_F}\chi^\dagger_{\vec{y},\beta} \chi_{\vec{x},\alpha}\ket{\Psi_F}.
\label{eq:app:rotated_correlation_matrix}
\end{equation}
In the main text (\cref{eq:chebychev_form_of_F}) we give a specific form of $F$, however such detail will not be needed here. All we need to note is that $F$ contains gauge field dependence and some free parameters but no fermionic operators. Inserting the rotation~\cref{eq:app:unitary_rotation_redefinition} into the correlation matrix expression~\cref{eq:app:rotated_correlation_matrix} yields
\begin{equation}
    P^{\Psi}_{\vec{x},\alpha, \vec{y},\beta} = \bra{D}e^{-iM}\chi^\dagger_{\vec{y},\beta} \chi_{\vec{x},\alpha}e^{iM}\ket{D} = \bra{D}e^{-iM}\chi^\dagger_{\vec{y},\beta} e^{iM}e^{-iM}\chi_{\vec{x},\alpha}e^{iM}\ket{D}.
\end{equation}
Here we have introduced a factor of 1 in the form of $e^{iM}e^{-iM}$ to arrive at a form amenable to a very useful pair of FGS identities~\cite{deMelo:2013zle}:
\begin{equation}
\begin{split}
    e^{-iM}\chi_{\vec{x},\alpha}e^{iM} &= \sum_{\vec{k},\delta}\left[e^{iF}\right]_{\vec{x},\alpha,\vec{k},\delta}\chi_{\vec{k},\delta},\\
    e^{-iM}\chi^\dagger_{\vec{y},\beta}e^{iM} &= \sum_{\vec{l},\gamma} \chi^\dagger_{\vec{l},\gamma}\left[e^{-iF}\right]_{\vec{l},\gamma,\vec{y},\beta}. \\
\end{split}
\label{eq:app:FGS_rotation_identities}
\end{equation}
We can insert these into the correlation matrix expression, giving
\begin{equation}
\begin{split}
    P^{\Psi}_{\vec{x},\alpha, \vec{y},\beta} &= \sum_{\vec{k},\delta}\sum_{\vec{l},\gamma}
    \bra{D}\chi^\dagger_{\vec{l},\gamma}\left[e^{-iF}\right]_{\vec{l},\gamma,\vec{y},\beta}\left[e^{iF}\right]_{\vec{x},\alpha,\vec{k},\delta}\chi_{\vec{k},\delta}\ket{D}\\
    &=\sum_{\vec{k},\delta}\sum_{\vec{l},\gamma}
    \left[e^{iF}\right]_{\vec{x},\alpha,\vec{k},\delta}\bra{D}\chi^\dagger_{\vec{l},\gamma}\chi_{\vec{k},\delta}\ket{D}\left[e^{-iF}\right]_{\vec{l},\gamma,\vec{y},\beta}\\
    &=\sum_{\vec{k},\delta}\sum_{\vec{l},\gamma}
    \left[e^{iF}\right]_{\vec{x},\alpha,\vec{k},\delta}
    P^D_{\vec{k},\delta,\vec{l},\gamma}
    \left[e^{-iF}\right]_{\vec{l},\gamma,\vec{y},\beta}\\
    &=
    \left[e^{iF} \cdot     P^D \cdot     e^{-iF}\right]_{\vec{x},\alpha,\vec{y},\beta}.\\
\end{split}
\end{equation}
So, rather simply, the correlation matrix of the reference state is just related to the rotated correlation matrix through the rotation $F$ itself:
\begin{equation}
    P^{\Psi} = e^{iF} \cdot     P^D \cdot     e^{-iF}.
\label{eq:app:FGS_P_ito_PD}
\end{equation}
Importantly, however, there are no fermionic operators in $F$, and so once $P^D$ is known, $P^\Psi$ can be computed using only the gauge fields. As $P^D$ is the correlation matrix of a pre-determined reference state, it is trivially known beforehand.

By analogy with ~\cref{eq:app:trace_FGS_analytic} showing that expectation values are often traces of operators multiplied by the correlation matrix, one can variationally search for the ground state by altering the parameters implicit in $F$ until $\Tr[P^\Psi h]$ is minimised (for a given Hamiltonian). Varying $F$, either through changing the parameters, or the gauge field themselves changing, alters the FGS ansatz, and~\cref{eq:app:FGS_P_ito_PD} relates these changes to changes in measured observables.

What this has given us, then, is a way to parametrise the whole family of FGS, and the way to explore within this variational family that only involves changing the parameters within $F$, without needing complicated manipulations of fermionic operators. As we do not expect the ground state of the fermionic sector to be the ground state of the whole Hamiltonian, representing the whole family of states allows our ansatz to balance the fermionic and gauge sectors during training.

\section{Derivations of Reduced Observables}\label[app]{sec:app:reduced_observables}
Many stages of the process of turning each term in the Hamiltonian (\cref{eq:Ham_all_constants}) into a local estimator (\cref{eq:all_local_estimators}) are very similar. Of the four terms, the electric term, $H_E$, is by far the most involved, followed far behind by $H_{GM}$, then $H_M$ and $H_B$. In light of this, we will fully detail the steps from $H_{GM}$ to $H_{GM,loc}$ and then present the more complicated path from $H_E$ to $H_{E,loc}$ in a slightly reduced notation. The final two, and most straightforward, terms will be stated briefly at the end. All expectation values will be cast as the expectation value over a local estimator, $H_{loc}$, with~\cref{sec:app:H_GM_loc} explaining the origin of this.

This Section will rely on some of the concepts elucidated in~\cref{sec:app:FGS}.

\subsection{$\expval{H_{GM}}$}\label[app]{sec:app:H_GM_loc}
The term $H_{GM}$ contains non-trivial combinations of link variables and fermionic operators. However, its treatment is quite straightforward given the properties of the FGS ansatz. We will walk through how to compute the expectation value of this term in order to highlight how we can use sampling and make contact with the machinery of VMC. The expectation value we need is:
\begin{equation}
\begin{split}
    \expval{H_{GM}}& = \frac{\bra{\Psi(\theta_F,\theta_{G})} H_{GM}\ket{\Psi(\theta_F,\theta_{G})}}{\bra{\Psi(\theta_F,\theta_{G})}\ket{\Psi(\theta_F,\theta_{G})}} \\
    &=\frac{\int_{U}\mathcal{D}U \sum\limits_{\substack{\vec{n},\vec{m}\in\Lambda\\ \alpha,\beta=1,2}}  \bra{\Psi_F(U; \theta_F)}\bra{U} \Psi^*_G(U;\theta_G)   \chi^\dagger_{\alpha}(\vec{n}) h_{GM}(U)_{\vec{n},\vec{m}, \alpha, \beta}\chi_\beta(\vec{m})    \Psi_G(U;\theta_G) \ket{U} \ket{\Psi_F(U; \theta_F)}}
    {\int_{U'}\mathcal{D}U' \bra{\Psi_F(U'; \theta_F)}\bra{U'} \Psi^*_G(U';\theta_G) \Psi_G(U';\theta_G) \ket{U'} \ket{\Psi_F(U'; \theta_F)}}.
\end{split}
\end{equation}
Two immediate simplifications can be made: firstly, the FGS ansatz and the magnetic basis elements are normalised by construction, so the denominator can be simplified, and amplitudes $\Psi_G(U)$ can be pulled out of the fermionic expectation. This leaves
\begin{equation}
    \expval{H_{GM}} = 
    \frac{\int_{U}\mathcal{D}U |\Psi_G(U)|^2 }
    {\int_{U'}\mathcal{D}U'  |\Psi^*_G(U')|^2 } \sum\limits_{\substack{\vec{n},\vec{m}\in\Lambda\\ \alpha,\beta=1,2}}  \bra{\Psi_F(U)}\bra{U}    \chi^\dagger_{\alpha}(\vec{n}) h_{GM}(U)_{\vec{n},\vec{m}, \alpha, \beta}\chi_\beta(\vec{m})    \ket{U} \ket{\Psi_F(U)}.
\label{eq:partially_simplified_HGM_exp}
\end{equation}
To simplify the sum we employ some of the analytic properties of FGS -- analogous to~\cref{eq:app:trace_FGS_analytic} -- to remove the creation and annihilation operators in favour of the correlation matrix of $\ket{\Psi_F(U)}$, denoted $P^\Psi_{\vec{n},\alpha, \vec{m},\beta}$. This simplifies 
\begin{equation}
    \sum\limits_{\substack{\vec{n},\vec{m}\in\Lambda\\ \alpha,\beta=1,2}}  \bra{\Psi_F(U)}\bra{U}    \chi^\dagger_{\alpha}(\vec{n}) h_{GM}(U)_{\vec{n},\vec{m}, \alpha, \beta}\chi_\beta(\vec{m})    \ket{U} \ket{\Psi_F(U)} = \Tr[P^\Psi \cdot h_{GM}(U)].
\end{equation}
This is how the variational parameters, $\theta_F$, that we assigned to the fermionic ansatz appear in the observables, despite the observables being computed on the gauge fields: they are contained in $P^\Psi$ through~\cref{eq:app:FGS_P_ito_PD}. Returning to the expectation value, we can insert this trace into~\cref{eq:partially_simplified_HGM_exp} giving
\begin{equation}
    \expval{H_{GM}} = 
    \frac{\int_{U}\mathcal{D}U |\Psi_G(U)|^2 }
    {\int_{U'}\mathcal{D}U'  |\Psi^*_G(U')|^2 } \Tr[P^\Psi \cdot h_{GM}(U)].
\end{equation}
Written in this form, and with the understanding that $|\Psi_G(U)|^2$ is an unnormalised probability distribution, we can approximate this integral over the continuous group of SU(2) by importance sampling over a finite ensemble. So, by using Markov chain Monte Carlo, with our neural network ansatz acting as the accept/reject step, we can gather an ensemble of gauge field configurations distributed under $|\Psi_G(U)|^2$, and thus approximate $\expval{H_{GM}}$ with the finite sum:
\begin{equation}
    \expval{H_{GM}} = \mathbb{E}_{U\sim |\Psi_G(U)|^2} \left[ \Tr [P^\Psi \cdot h_{GM}(U)]\right] \approx \frac{1}{N_{s}}\sum_{U\sim |\Psi_G(U)|^2}\Tr [P^\Psi \cdot h_{GM}(U)].
\label{eq:app:H_GM_loc_final}
\end{equation}
As $\Tr [P^\Psi \cdot h_{GM}(U)]$ is something measured locally, meaning on a single configuration, we will refer to this as a \textit{local estimator}.

\subsection{$\expval{H_E}$}\label[app]{sec:app:H_E}
Computing $\expval{H_E}$ follows a similar pattern to $\expval{H_{GM}}$. The biggest difference, and the cause in the increase of complexity, is the derivative operators. In this Section we will show the full computation of $H_{E,loc}$ as it appears in~\cref{eq:all_local_estimators}. In another aid to keep the notation clear, we will derive some key results first, and then refer to them later when we show the final form of $H_{E,loc}$.

We will reuse the notation established in~\cref{sec:app:variational_FGS}, specifically  \cref{eq:app:P^D_definition,eq:app:unitary_rotation_redefinition,,eq:app:rotated_correlation_matrix,eq:app:M_ito_F,eq:app:FGS_P_ito_PD}.

\subsubsection{Fermionic Derivatives}
We will start with the first derivative of the fermionic part of the ansatz. We will already assume the derivative is with respect to the Euler angles of the links, and so, here and throughout this section, when $i$ and $j$ appear \textit{as indices} these will be shorthand for: a lattice site, a direction, and an Euler angle for a single link, \textit{i.e.} $i=(\vec{n},\mu, \phi_a)$. Thus the derivative is denoted
\begin{equation}
    \partial^i\ket{\Psi_F(U)} = \partial^ie^{iM}\ket{D} = (\partial^i e^{iM})e^{-iM} e^{iM}\ket{D} = iO^i\ket{\Psi_F(U)},
\end{equation}
where we have introduced the Hermitian operator
\begin{equation}
    iO^i = (\partial^i e^{iM})e^{-iM}.
\end{equation}
As $M$ does not commute with $\partial^iM$, this does not collapse to simply $i(\partial^iM)$. Instead, we exploit the Duhamel formula:
\begin{equation}
    \partial^i e^{A} = \int_0^1 \dd t\, e^{tA} [\partial^i A] e^{(1-t) A},
\end{equation}
which, by multiplying both side by $e^{-A}$ and then setting $A=iM$ yields
\begin{equation}
    (\partial^i e^{iM})e^{-iM} = \int_0^1 \dd t\, e^{itM} [\partial^i iM] e^{-it M}.
\end{equation}
As there is no link dependence in the fermionic operators, the derivative of $iM$ can be pushed through to $F$:
\begin{equation}
    \partial^i (iM) = i\sum_{\textbf{x},\alpha;\textbf{y},\beta} \chi^\dagger_{\textbf{x},\alpha} [\partial^i F]_{\textbf{x},\alpha;\textbf{y},\beta} \chi_{\textbf{y}, \beta}.
\end{equation}
We will focus on the integrand itself for the moment, which now becomes
\begin{equation}
    e^{itM} [\partial^i iM] e^{-it M} = \sum_{\textbf{x},\alpha;\textbf{y},\beta}  e^{itM} \chi^\dagger_{\textbf{x},\alpha} [\partial^i F]_{\textbf{x},\alpha;\textbf{y},\beta} \chi_{\textbf{y}, \beta} e^{-it M}.
\end{equation}
Into this expression we can introduce a factor of $1=e^{-itM}e^{itM}$ and again exploit the identities in~\cref{eq:app:FGS_rotation_identities} to give
\begin{equation}
\begin{split}
    e^{itM} [\partial^i iM] e^{-it M} &= i\sum_{\textbf{x},\alpha;\textbf{y},\beta} [\partial^i F]_{\textbf{x},\alpha;\textbf{y},\beta} \left( e^{itM} \chi^\dagger_{\textbf{x},\alpha} e^{-itM} \right) \left( e^{itM} \chi_{\textbf{y}, \beta} e^{-itM} \right) \\
    &= i \sum_{\textbf{z},\gamma; \textbf{w},\delta} \chi^\dagger_{\textbf{z},\gamma} \left( \sum_{\textbf{x},\alpha;\textbf{y},\beta} \left[ e^{i t F} \right]_{\textbf{z},\gamma; \textbf{x},\alpha} \left[\partial^i F\right]_{\textbf{x},\alpha;\textbf{y},\beta} \left[ e^{-i t F} \right]_{\textbf{y},\beta; \textbf{w},\delta} \right) \chi_{\textbf{w},\delta} \\
    &= i \sum_{\textbf{x},\alpha; \textbf{y},\beta} \chi^\dagger_{\textbf{x},\alpha} \left[ e^{i t F(U)} \cdot \partial^i F\cdot e^{-i t F(U)} \right]_{\textbf{x},\alpha; \textbf{y},\beta} \chi_{\textbf{y},\beta}.
\end{split}
\end{equation}
We can then put this back into the integral and use the same Duhamel formula but in reverse to solve the integral:
\begin{equation}
    \begin{split}
    (\partial^i e^{iM}) e^{-iM}& = i \sum_{\textbf{x},\alpha; \textbf{y},\beta} \chi^\dagger_{\textbf{x},\alpha} \left[\int_0^1 \dd t\, e^{i t F} \cdot \partial^i F\cdot e^{-i t F} \right]_{\textbf{x},\alpha; \textbf{y},\beta} \chi_{\textbf{y},\beta} \\
    &= i \sum_{\textbf{x},\alpha; \textbf{y},\beta} \chi^\dagger_{\textbf{x},\alpha} \left[ \frac{1}{i} (\partial^i e^{iF}) e^{-i F}\right]_{\textbf{x},\alpha; \textbf{y},\beta} \chi_{\textbf{y},\beta}  \\
    &= i\sum_{\textbf{x},\alpha; \textbf{y},\beta} \chi^\dagger_{\textbf{x},\alpha} Q^i_{\textbf{x},\alpha; \textbf{y},\beta} \chi_{\textbf{y},\beta} \\
    &= i\vec{\chi}^\dagger \cdot Q^i \cdot \vec{\chi}.
    \end{split}
\end{equation}
where
\begin{equation}
    Q^i = -i(\partial^i e^{iF}) \cdot e^{-i F},
\label{eq:app:Qi_final}
\end{equation}
So, in short:
\begin{equation}
    O^i = \vec{\chi}^\dagger \cdot Q^i \cdot \vec{\chi}.
\end{equation}
Whilst~\cref{eq:app:Qi_final} looks as formidable as our starting point, since there are no fermionic operators in $F$ but rather just parametrised functions of links, this derivative, and thus the whole of $Q^i$, can be computed using automatic differentiation.

The next key term that will occur later is the second derivative of the fermionic part of the ansatz. Relying on the shorthands just established, this is simply
\begin{equation}
\begin{split}
    \partial^i \partial^j \ket{\Psi_F} &= \partial^i\left( i O^j \ket{\Psi_F} \right) \\
     &= i \partial^i O^j \ket{\Psi_F} + i  O^j \partial^i \ket{\Psi_F} \\
     &= \left[i \partial^i O^j -   O^j  O^i\right] \ket{\Psi_F}.
\end{split}
\end{equation}

\subsubsection{Expectation Values of Fermionic Derivatives}
We have written the derivatives of the fermionic ansatz as operators $O^i$ and $O^jO^i$, and whilst this is beneficial because the $Q^i$s living inside these can be computed with automatic differentiation, these operators still contain fermionic creation and annihilation operators. We will now compute the expectation value of $O^i$ and $O^jO^i$ with respect to the fermionic part of the ansatz, as we can reuse these results later. 

The first is straightforward as it is already quadratic in fermionic operators:
\begin{equation}
\begin{split}
    \mel{\Psi_F}{O^i}{\Psi_F} & = \bra{\Psi_F}\sum_{\textbf{x},\alpha; \textbf{y},\beta} \chi^\dagger_{\textbf{x},\alpha} Q^i_{\textbf{x},\alpha; \textbf{y},\beta} \chi_{\textbf{y},\beta} \ket{\Psi_F} \\
    &= \sum_{\textbf{x},\alpha; \textbf{y},\beta} Q^i_{\textbf{x},\alpha; \textbf{y},\beta} \bra{\Psi_F} \chi^\dagger_{\textbf{x},\alpha} \chi_{\textbf{y},\beta} \ket{\Psi_F} \\
    &= \sum_{\textbf{x},\alpha; \textbf{y},\beta} Q^i_{\textbf{x},\alpha; \textbf{y},\beta} P^\Psi_{\vec{y},\beta,\vec{x},\alpha} \\
    &= \Tr\left[P^\Psi Q^i\right].
\end{split}
\end{equation}
We will thus define the shorthand
\begin{equation}
    A_1^i :=  i\mel{\Psi_F}{O^i}{\Psi_F} = i\Tr\left[P^\Psi Q^i\right],
\end{equation}
to be used in~\cref{sec:app:H_E_Loc}.

The operator $O^jO^i$ is not yet quadratic in the fermionic operators, and so we will use Wick's theorem to make it so. We will briefly make the letters $a,b,c,d$ each shorthand for a lattice site and colour index, so as to keep notation lighter. So, starting with 
\begin{equation}
    \mel{\Psi_F}{O^j O^i}{\Psi_F} := \expval{O^j O^i} = \sum_{a,b, c,d} Q^j_{cd} Q^i_{ab} \expval{\chi^\dagger_c \chi_d \chi^\dagger_a \chi_b}, 
\label{eq:app:OjOi_starting_point}
\end{equation}
we decompose the expectation value into all possible 2-point correlators:
\begin{equation}
     \expval{\chi^\dagger_c \chi_d \chi^\dagger_a \chi_b} = \expval{\chi^\dagger_c \chi_d}\expval{\chi^\dagger_a \chi_b} + \expval{\chi^\dagger_c \chi_b}\expval{\chi_d \chi^\dagger_a}.
\label{eq:app:4-point_correlator}
\end{equation}
Note here the sign of the second term: moving $\chi_b$ to be adjacent to $\chi^\dagger_c$ requires two swaps ($d$ then $a$). To evaluate $\expval{\chi_d \chi^\dagger_a}$, we use the anticommutation relation $\{\chi_d, \chi^\dagger_a\} = \delta_{da}$:
\begin{equation}
    \expval{\chi_d \chi^\dagger_a} = \delta_{da} - \expval{\chi^\dagger_a \chi_d} = \delta_{da} - P^\Psi_{da} = (\mathbb{I} - P^\Psi)_{da}.
\end{equation}
The second contraction in~\cref{eq:app:4-point_correlator} thus becomes:
\begin{equation}
    \expval{\chi^\dagger_c \chi_b}\expval{\chi_d \chi^\dagger_a} = P^\Psi_{bc} (\mathbb{I} - P^\Psi)_{da}.
\end{equation}
Substituting these back into~\cref{eq:app:OjOi_starting_point} yields
\begin{equation}
    \expval{O^j O^i} = \sum_{\substack{a,b \\ c,d}} Q^j_{cd} Q^i_{ab} \left( P^\Psi_{dc} P^\Psi_{ba} + P^\Psi_{bc} (\mathbb{I} - P^\Psi)_{da} \right),
\end{equation}
where the first term separates into two independent traces,
\begin{equation}
    \sum_{c,d} Q^j_{cd} P^\Psi_{dc} \sum_{a,b} Q^i_{ab} P^\Psi_{ba} = \Tr[Q^j P^\Psi] \Tr[Q^i P^\Psi] = \expval{O^j} \expval{O^i},
\end{equation}
and the second term forms a single connected trace (we reorder the terms to match the matrix multiplication chain):
\begin{equation}
    \sum_{a,b,c,d} P^\Psi_{bc} Q^j_{cd} (\mathbb{I} - P^\Psi)_{da} Q^i_{ab} = \Tr[P^\Psi Q^j (\mathbb{I} - P^\Psi] Q^i).
\end{equation}
Thus, the final expression is:
\begin{equation}
    \expval{O^j O^i} = \expval{O^j}\expval{O^i} + \Tr\left[ P^\Psi Q^j (\mathbb{I} - P^\Psi) Q^i \right].
\end{equation}
We will give this the shorthand
\begin{equation}
    A_2^{ij} := -\mel{\Psi_F}{O^j O^i}{\Psi_F} =- \left( \Tr[P^\Psi Q^j]\Tr[P^\Psi Q^i] + \Tr\left[ P^\Psi Q^j (\mathbb{I} - P^\Psi) Q^i \right] \right).
\end{equation}

\subsubsection{$H_{E,loc}$} \label[app]{sec:app:H_E_Loc}
In this Section we will show how to convert the electric term in the Hamiltonian into a local estimator that can be computed purely on gauge fields. The expectation value that we are after is
\begin{equation}
    \expval{\frac{g^2}{2}\sum_{\mu,a} E_{\mu,a}(\vec{n}) E_{\mu,a}(\vec{n})} = -\frac{g^2}{8}\expval{ \sum_{\mu,a} \nabla^2_{S^{3},\mu,a}}.
\label{eq:app:expval_H_eloc_ito_LapB}
\end{equation}
Writing the Laplace-Beltrami operator in terms of the metric gives
\begin{equation}
    \begin{split}
    \nabla_{S^{3}}^2 &= \frac{1}{\sqrt{\det \mathfrak{g}}} \partial^i \left(\sqrt{\det \mathfrak{g}} \mathfrak{g}_{ij} \partial^j \right) \\
    &= \mathfrak{g}_{ij} \partial^i \partial^j +  \frac{1}{\sqrt{\det \mathfrak{g}}} \partial^i \left(\sqrt{\det \mathfrak{g}} \mathfrak{g}_{ij}  \right) \partial^j \\
    &= \mathfrak{g}_{ij} \left[ \partial^i \partial^j +  \Gamma^{ij}_k \partial^k \right],
    \end{split}
\end{equation}
where $\mathfrak{g}_{ij} = \left[\mathfrak{g}^{-1}\right]^{ij}$. Some subtlety is now required as we have combined many indices into $i$ and $j$, whereas the metric is only of size $3\times 3$. This is the metric for the curved space caused by the angular representation we chose for the gauge links, and thus in this context it is really only the index of this angle that determines the element of $\mathfrak{g}_{ij}$, the other indices (for lattice site and direction) keep track of which link we are acting on. Clarification aside, as we saw in~\cref{sec:app:H_GM_loc}, we want to compute the action of this operator on our ansatz, and so we will focus on 
\begin{equation}
    \begin{split}
        \nabla^2_{S^{3}} (\ket{\Psi_F} \Psi_G\ket{U}) &= \mathfrak{g}_{ij} \left[ \partial^i \partial^j +  \Gamma^{ij}_k \partial^k \right] \ket{\Psi_F} \Psi_G\ket{U} \\
    &= \mathfrak{g}_{ij} \left[ \partial^i \partial^j \ket{\Psi_F} +  \Gamma^{ij}_k \partial^k \ket{\Psi_F} \right] \Psi_G\ket{U} \\
    &+ \mathfrak{g}_{ij} \left[ \partial^i \partial^j (\Psi_G\ket{U}) +  \Gamma^{ij}_k \partial^k( \Psi_G\ket{U}) \right] \ket{\Psi_F} \\
    &+ \mathfrak{g}_{ij} \left[ \partial^i (\Psi_G\ket{U}) \partial^j \ket{\Psi_F} + \partial^i \ket{\Psi_F}  \partial^j (\Psi_G\ket{U}) \right],\\
    &= \mathfrak{g}_{ij}\left[\left(i \partial^jO^i - O^jO^i\right) -i\Gamma^{ik}_kO^k  \right]\ket{\Psi_F}\Psi_G\ket{U} \\
    &+ \mathfrak{g}_{ij}\left[ \partial^i\partial^j \Psi_G\ket{U} + \Gamma_k^{ij}\partial^k\Psi_G\ket{U} \right]\ket{\Psi_F} \\
    &+ \mathfrak{g}_{ij}\left[ \partial^i\Psi_G\ket{U}iO^j\ket{\Psi_F} + iO^i\ket{\Psi_F}\partial^j\Psi_G\ket{U} \right].
    \end{split}
\end{equation}
$\Psi_G$ is merely a complex number, the output of the gauge field neural network, and so $\partial^i \Psi_G$ can be computed using automatic differentiation. We will pause to consider two parts of this equation:
\begin{equation}
    \mathfrak{g}_{ij}\left[i \partial^jO^i\right]\ket{\Psi_F}\Psi_G\ket{U}  - \mathfrak{g}_{ij}\left[i \Gamma^{ik}_kO^k  \right]\ket{\Psi_F}\Psi_G\ket{U}.
\end{equation}
In the expectation, there will be a factor of $\Psi_G^*$ to make $\Psi_G$ into the purely real $|\Psi_G|^2$, leaving only purely imaginary terms: $\expval{\partial^jO^i} = \Tr[P^\Psi\partial^jQ^i] \in \mathbb{R}$ and $\expval{O^i} = \Tr[P^\Psi Q^i] \in \mathbb{R}$, so both terms are of the form ``$i\times \mathbb{R}$''\footnote{Both $P^\Psi$ and $Q^i$ are Hermitian, and so the trace is a sum over real eigenvalues.}, \textit{i.e.} pure imaginary. The expectation value $\expval{H_E}$ is purely real as $H_E$ is Hermitian, and so these imaginary terms cannot contribute; it will help keep the notation clear to drop these now. Thus
\begin{equation}
    \begin{split}
        \nabla^2_{S^{3}} (\ket{\Psi_F} \Psi_G\ket{U}) &= -\mathfrak{g}_{ij}O^jO^i\ket{\Psi_F}\Psi_G\ket{U} \\
    &+ \mathfrak{g}_{ij}\left[ \partial^i\partial^j \Psi_G\ket{U} + \Gamma_k^{ij}\partial^k\Psi_G\ket{U} \right]\ket{\Psi_F} \\
    &+ \mathfrak{g}_{ij}\left[ \partial^i\Psi_G\ket{U}\partial^j\ket{\Psi_F} + iO^i\ket{\Psi_F}\partial^j\Psi_G\ket{U} \right]\\
    &= -\mathfrak{g}_{ij}O^jO^i\ket{\Psi_F}\Psi_G\ket{U} \\
    &+ \ket{\Psi_F}\nabla^2_{S^{3}}\Psi_G\ket{U} \\
    &+ \mathfrak{g}_{ij}\left[ \partial^i\Psi_G\ket{U}iO^j\ket{\Psi_F} + iO^i\ket{\Psi_F}\partial^j\Psi_G\ket{U} \right].
    \end{split}
\label{eq:app:end_of_lapl_on_ansatz}
\end{equation}

In~\cref{sec:app:H_GM_loc} we showed the full treatment of the expectation value, with the formal integrals and all dependencies, and then showed how the structure leads to  an importance sampling procedure (\cref{eq:app:H_GM_loc_final}). What was required for that importance sampling procedure was the form
\begin{equation}
    \expval{H_{E}} = 
    \frac{\int_{U}\mathcal{D}U |\Psi_G(U)|^2 }
    {\int_{U'}\mathcal{D}U'  |\Psi^*_G(U')|^2 } H_{E,loc}(U).
\end{equation}
However, by acting upon the ansatz with the Laplace-Beltrami operator, like in~\cref{eq:app:end_of_lapl_on_ansatz}, there is not always a factor of $\Psi_G(U)$, needed to form the $|\Psi_G(U)|^2$, remaining on the right hand side. Accordingly to force our expressions into this form we multiply top and bottom by $|\Psi_G(U)|^2$ (valid as any sample with zero weight would not appear in our Markov chain), meaning that the local estimator is actually:
\begin{equation}
\begin{split}
    H_{E,loc}(U) :=& \frac{\bra{U}\bra{\Psi_F(U)}\nabla^2_{S^{3}}(\ket{\Psi_F(U)}\Psi_G(U)\ket{U})}{\Psi_G(U)}\\
    =& -\mathfrak{g}_{ij}\bra{\Psi_F}O^jO^i\ket{\Psi_F} + \frac{\nabla^2_{S^{3}}\Psi_G}{\Psi_G} + \mathfrak{g}_{ij}\left[\frac{\partial^i\Psi_G}{\Psi_G}\bra{\Psi_F}iO^j\ket{\Psi_F} + \frac{\partial^j\Psi_G}{\Psi_G}\bra{\Psi_F}iO^i\ket{\Psi_F}\right]\\
    =& \mathfrak{g}_{ij}A_2^{ij} + \frac{\nabla^2_{S^{3}}\Psi_G}{\Psi_G} + \mathfrak{g}_{ij}\left[ \frac{\partial^i\Psi_G}{\Psi_G}A_1^j + \frac{\partial^j\Psi_G}{\Psi_G}A_1^i\right].
\end{split}
\end{equation}
The metric for the $S^{3}$ is diagonal, and takes the form:
\begin{equation}
    \mathfrak{g}^{i} = \left[ \frac{1}{4}, \sin^2\left(\frac{\rho}{2}\right), \sin^2\left(\frac{\rho}{2}\right)\sin^2\zeta  \right],
\end{equation}
meaning that the local estimator simplifies to
\begin{equation}
    H_{E,loc}(U) = \frac{\nabla^2_{S^{3}}\Psi_G}{\Psi_G} + (\mathfrak{g}^{i})^{-1}A_2^{ii} +  2(\mathfrak{g}^{i})^{-1}\left[ \frac{\partial^i\Psi_G}{\Psi_G}A_1^i\right].
\end{equation}
The first term is thus unchanged from the pure case case of Ref.~\cite{spriggs_PRL}. As in that work, the output of our variational ansatz is in fact $\log\Psi_G$, rather than $\Psi_G$, so it can better handle the various orders of magnitudes that are involved. Therefore, in terms of $\log\Psi_G$, the local estimator is
\begin{equation}
    H_{E,loc}(U) = \nabla^2_{S^{3}}\log\Psi_G + |\nabla_{S^{3}}\log\Psi_G|^2 + (\mathfrak{g}^{i})^{-1}A_2^{ii} +  2(\mathfrak{g}^{i})^{-1}\left[ \partial^i \log\Psi_GA_1^i\right].
\label{eq:app:E_loc_final_compact}
\end{equation}
The derivatives of the Euler angles are derived in Appendix C of Ref.~\cite{spriggs_PRL}, with the final results being:
\begin{equation}
\begin{split}
    \nabla^2_{S^{3}} &=  4 \left(
\frac{\partial^2}{\partial \rho^2} + \cot \left(\frac{\rho}{2}\right) \frac{\partial}{\partial \rho} + \frac{1}{4\sin^2 (\frac{\rho}{2})} \left[
\frac{\partial^2}{\partial \zeta^2} + \cot \zeta \frac{\partial}{\partial \zeta} +  \frac{1}{\sin^2 \zeta}\frac{\partial^2}{\partial \phi^2}
\right]
\right), \\
    |\nabla_{S^{3}}|^2 &= 4 \left( \left(\frac{\partial }{\partial \rho}\right)^2 +  \left(\frac{1}{2\sin \frac{\rho}{2}}\frac{\partial }{\partial \zeta}\right)^2 + \left(\frac{1}{2\sin \frac{\rho}{2} \sin \zeta}\frac{\partial }{\partial \phi}\right)^2  \right).
\end{split}
\end{equation}
Inserting these forms into~\cref{eq:app:E_loc_final_compact} and inserting the ignored prefactor of $-g^2/8$ from~\cref{eq:app:expval_H_eloc_ito_LapB} gives the expression for the local estimator of $H_E$ shown in~\cref{eq:all_local_estimators} of the main text.

\subsection{$\expval{H_M}$}
The treatment of this term is analogous to $\expval{H_{GM}}$. As the operator $H_M$ is quadratic in the fermionic operators, they can be integrated out via:
\begin{equation}
\begin{split}
    &\bra{\Psi_F}m\sum_{\substack{\vec{n}\in\Lambda \\ \alpha=1,2}} (-1)^{\vec{n}}\chi^\dagger_\alpha(\vec{n})\chi_\alpha(\vec{n})\ket{\Psi_F}\\
    =& m\sum_{\substack{\vec{n},\vec{m}\in\Lambda \\ \alpha,\beta=1,2}} (-1)^{\vec{n}}\delta_{\vec{n}\vec{m}}\delta_{\alpha\beta}\bra{\Psi_F}\chi^\dagger_\alpha(\vec{n})\chi_\beta(\vec{m})\ket{\Psi_F}\\
    =& m \sum_{\substack{\vec{n},\vec{m}\in\Lambda \\ \alpha,\beta=1,2}}\varepsilon_{\vec{m},\beta,\vec{n},\alpha} P^\Psi_{\vec{n},\alpha,\vec{m},\beta} \\
    =& m \Tr[P^\Psi \cdot \varepsilon].
\end{split}
\end{equation}
As none of this interacts with the gauge fields, the local estimator is simply 
\begin{equation}
    H_{M,loc} =  m \Tr[P^\Psi \cdot \varepsilon].
\end{equation}

\subsection{$\expval{H_B}$}
As this term contains no fermionic operators at all, then $[\Psi_F,H_B]=0$, and as $\braket{\Psi_F}=1$, the fermionic part of the ansatz can be removed completely:
\begin{equation}
\begin{split}
    \expval{H_{B}}& = \frac{\bra{\Psi(\theta_F,\theta_{G})} H_{B}\ket{\Psi(\theta_F,\theta_{G})}}{\bra{\Psi(\theta_F,\theta_{G})}\ket{\Psi(\theta_F,\theta_{G})}} \\
     &=\frac{\int_{U}\mathcal{D}U  \bra{U} \Psi^*_G(U;\theta_G) H_B  \Psi_G(U;\theta_G) \ket{U}}
    {\int_{U'}\mathcal{D}U' \bra{U'} \Psi^*_G(U';\theta_G) \Psi_G(U';\theta_G) \ket{U'}},\\
    &=\frac{\int_{U}\mathcal{D}U  |\Psi_G(U;\theta_G)|^2}
    {\int_{U'}\mathcal{D}U' |\Psi_G(U';\theta_G)|^2} H_B.
\end{split}
\end{equation}
Thus, the local estimator is just $H_B$ measured on each configuration,
\begin{equation}
    H_{B,loc} = \frac{4}{g^2} \sum_{x, \nu>\mu} \left[1 - \frac{1}{2}\text{Tr} \mathcal{P}_{\mu,\nu}(x)\right].
\end{equation}

\subsection{Meson Correlation Function}\label[app]{sec:app:meson_correlator_local_estimator}
In~\cref{sec:intermediate_g} we presented a meson correlation function along with the corresponding local estimator. Here we will show the path from one to the other. To lighten notation, and to make this more general, we will consider the correlation function between two general points, $\vec{n}, \vec{m}$; specialising to the specific correlator in~\cref{eq:meson_correlator} is achieved through $C_{loc}(r) = \sum_R \left(C_{\vec{n}, (n_1+r, n_2+R)} + C_{\vec{n}, (n_1+R, n_2+r)}\right)$. Starting with the number operator, $\mathfrak{n}_{\vec{n}}=\sum_{\alpha=1,2}\chi^\dagger_\alpha(\vec{n})\chi_\alpha(\vec{n})$, we are interested in the local estimator for
\begin{equation}
    C_{\vec{n},\vec{m}} = \frac{1}{2L^2} \sum_{\vec{n},\vec{m}\in \Lambda } \left( \big\langle \mathfrak{n}_{\vec{n}} \mathfrak{n}_{\vec{m}}\big\rangle - \big\langle  \mathfrak{n}_{\vec{n}} \big\rangle \big\langle \mathfrak{n}_{\vec{m}}\big\rangle \right).
\end{equation}
Immediately we can see that, similar to $H_M$, this term contains no gauge fields and is purely fermionic. Therefore, the local estimator comes only from the fermionic part of the wavefunction and we are thus free to consider only how this correlator interacts with the fermionic part of the ansatz. This is as follows
\begin{equation}
\begin{split}
    C_{\vec{n},\vec{m}} &= \frac{1}{2L^2} \sum_{\vec{n},\vec{m}\in \Lambda } \left( \big\langle \mathfrak{n}_{\vec{n}} \mathfrak{n}_{\vec{m}}\big\rangle - \big\langle  \mathfrak{n}_{\vec{n}} \big\rangle \big\langle \mathfrak{n}_{\vec{m}}\big\rangle \right)\\
    & = \frac{1}{2L^2} \sum_{\substack{\vec{n},\vec{m}\in \Lambda \\ \alpha, \beta = 1,2}} \left( \bra{\Psi_F} \chi^\dagger_{\vec{n},\alpha}\chi_{\vec{n},\alpha}\chi^\dagger_{\vec{m},\beta}\chi_{\vec{m},\beta} \ket{\Psi_F}
    - \bra{\Psi_F} \chi^\dagger_{\vec{n},\alpha}\chi_{\vec{n},\alpha}\ket{\Psi_F}
    \bra{\Psi_F} \chi^\dagger_{\vec{m},\beta}\chi_{\vec{m},\beta} \ket{\Psi_F}
    \right)\\
    & = \frac{1}{2L^2} \sum_{\substack{\vec{n},\vec{m}\in \Lambda \\ \alpha, \beta = 1,2}} \left( \bra{\Psi_F} \chi^\dagger_{\vec{n},\alpha}\chi_{\vec{n},\alpha}\chi^\dagger_{\vec{m},\beta}\chi_{\vec{m},\beta} \ket{\Psi_F}
    - P^{\Psi}_{\vec{n}, \alpha, \vec{n}, \alpha}P^{\Psi}_{\vec{m}, \beta, \vec{m}, \beta}
    \right).
\end{split}
\end{equation}
We then perform Wick contractions on the first term, yielding
\begin{equation}
\begin{split}
    C_{\vec{n},\vec{m}} = \frac{1}{2L^2} \sum_{\substack{\vec{n},\vec{m}\in \Lambda \\ \alpha, \beta = 1,2}} 
    &\Big( 
    \bra{\Psi_F}\chi^\dagger_{\vec{n}, \alpha}\chi_{\vec{m}, \beta}\ket{\Psi_F}
    \bra{\Psi_F}\chi_{\vec{n}, \alpha}\chi^\dagger_{\vec{m}, \beta}\ket{\Psi_F}
    +  
    \bra{\Psi_F}\chi^\dagger_{\vec{n}, \alpha}\chi_{\vec{n},\alpha}\ket{\Psi_F}
    \bra{\Psi_F}\chi^\dagger_{\vec{m}, \beta}\chi_{\vec{m}, \beta}\ket{\Psi_F} \\
    &- P^{\Psi}_{\vec{n}, \alpha, \vec{n}, \alpha}P^{\Psi}_{\vec{m}, \beta, \vec{m}, \beta}
    \Big)\\
    = \frac{1}{2L^2} \sum_{\substack{\vec{n},\vec{m}\in \Lambda \\ \alpha, \beta = 1,2}} 
    &\left( 
    \bra{\Psi_F}\chi^\dagger_{\vec{n}, \alpha}\chi_{\vec{m}, \beta}\ket{\Psi_F}
    \bra{\Psi_F}\chi_{\vec{n}, \alpha}\chi^\dagger_{\vec{m}, \beta}\ket{\Psi_F}
    + 
    P^{\Psi}_{\vec{n}, \alpha, \vec{n}, \alpha}P^{\Psi}_{\vec{m}, \beta, \vec{m}, \beta}
    - P^{\Psi}_{\vec{n}, \alpha, \vec{n}, \alpha}P^{\Psi}_{\vec{m}, \beta, \vec{m}, \beta}
    \right)\\
    = \frac{1}{2L^2} \sum_{\substack{\vec{n},\vec{m}\in \Lambda \\ \alpha, \beta = 1,2}} 
    &\left( 
    P^{\Psi}_{\vec{m},\beta,\vec{n}, \alpha}
    \bra{\Psi_F}
    \delta_{\vec{n}\vec{m}}\delta_{\alpha \beta} - \chi^\dagger_{\vec{m}, \beta}\chi_{\vec{n}, \alpha}
    \ket{\Psi_F}
    \right)\\
    = \frac{1}{2L^2} \sum_{\substack{\vec{n},\vec{m}\in \Lambda \\ \alpha, \beta = 1,2}} 
    &\left( 
    P^{\Psi}_{\vec{m},\beta,\vec{n}, \alpha}\delta_{\vec{n}\vec{m}}\delta_{\alpha \beta}
    - P^{\Psi}_{\vec{m},\beta,\vec{n}, \alpha}P^{\Psi}_{\vec{n},\alpha,\vec{m}, \beta}
    \right).
\end{split}
\end{equation}
The first term is thus dropped when considering correlators at different lattice sites. Leaving, for $\vec{n}\neq \vec{m}$
\begin{equation}
    C_{\vec{n},\vec{m}} = -\frac{1}{2L^2} \sum_{\substack{\vec{n},\vec{m}\in \Lambda \\ \alpha, \beta = 1,2}} 
     P^{\Psi}_{\vec{m},\beta,\vec{n}, \alpha}P^{\Psi}_{\vec{n},\alpha,\vec{m}, \beta}.
\end{equation}

\section{Gauge Invariance}\label[app]{sec:app:gauge_invariant}

\begin{figure}
    \centering
    \includegraphics{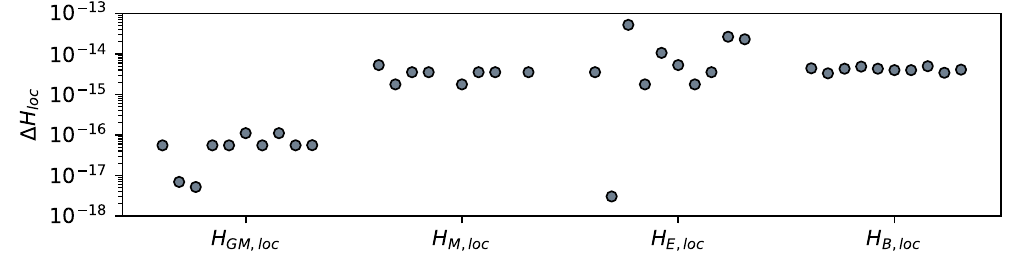}
    \caption{The difference between local estimators measured on two samples that vary only by gauge transformations, $\Delta H_{loc} := |H_{loc}(U) - H_{loc}(U')|$, for each of the local estimators derived from the Hamiltonian, shown in~\cref{eq:all_local_estimators}. The gauge transformed samples, $U'$ were transformed from $U$ by applying a different gauge transformation at every node once, and each of the 10 data for the same local estimator are from a different seed. Some data are missing where the difference was exactly 0. All simulations were performed on $4\times 4$ lattices with $m=g=1$.}
    \label{fig:app:gauge_invariance}
\end{figure}

In this Section we demonstrate the gauge invariance of the ansatz. The terms in the Hamiltonian are, \textit{a priori}, gauge invariant. However, when we integrate out the fermions, the gauge transformation properties of the ansatz affect those of the local estimator that remains: an ansatz that is not invariant can cause the observables not to be gauge invariant either. In~\cref{fig:app:gauge_invariance} we show what happens if we take two samples, $U$ and $U'$ -- where we apply a different gauge transformation in every node of $U$ to arrive at $U'$ -- and then measure the difference of each local estimator measured on the two samples: $\Delta H_{loc} := |H_{loc}(U) - H_{loc}(U')|$, for each of the local estimators in~\cref{eq:all_local_estimators}. From this Figure it is clear that the difference is negligible and likely due to finite numerical precision. We show this for multiple repeated sets of gauge transformations, repeating each measurement with 10 random seeds (for $H_{M,loc}$ some data are missing where the difference was reported exactly 0).

\section{Optimisation Configuration and System Scaling}\label[app]{sec:app:optimisation_details}

To clarify the training-specific details that relate to the hyperparameter choices for the ansatz or any of the optimisation-related settings, we have gathered them into~\cref{tab:app:all_constant_hyperparams}. We will also briefly explain these choices now. In this Section we will also cover the time scaling of this algorithm.

For the optimisation parameters, the main choice is often the optimiser itself. In previous work~\cite{spriggs_PRL} we have used stochastic reconfiguration (SR) to update the parameters~\cite{PhysRevLett.80.4558}. SR changes how the parameters of the ansatz are updated to ensure that the fidelity between the wavefunction before and after the updates is large, this ensures that small updates to the parameters do not cause large updates to the wavefunction the ansatz represents. However, in this work, whilst we did implement SR -- which is non-trivial as the fermionic parameters are in the observable, and conventional SR does not consider this -- it was less numerically stable than just using stochastic gradient descent (SGD). We therefore opted to use SGD throughout. Despite the increased robustness from this simpler optimiser, for the largest and smallest $g$s we had to implement a clipping to the gradient to avoid the parameters changing too drastically in a single iteration: clipping the gradient to be a maximum of 10 (for any element in the gradient vector), which is still a rather large value. This further improved the robustness of the training. Most of the exploration of the parameters occurs in the smallest system: this is where simulations are cheapest and thus it makes sense to cast the net wide here. Therefore, we implement a varying learning rate (LR) to balance this exploration (starting small and then growing large) with exploitation (decaying from the large value back down to a small value). Subsequent runs do not need this ``warm-up'' phase and so we use a constant LR for $L>4$; using the varying LR did not yield better results, and the value chosen for the constant LR was the most consistent out of $5\times10^{-4},5\times10^{-3},$ and $5\times10^{-2}$: too large and the parameters occasionally changed too drastically and the optimal state was lost.

\begin{table}[]
\centering
\footnotesize

\begin{tabular*}{\linewidth}{@{\extracolsep{\fill}}cccccccc@{}}
\toprule
\multicolumn{8}{c}{\textbf{Optimisation}\cellcolor[HTML]{EFEFEF}} \\ \cmidrule(rl){1-8}
& \multicolumn{4}{c}{$L=4$} & \multicolumn{2}{c}{$L>4$} \\ \cmidrule(rl){2-5} \cmidrule(rl){6-7} 
\textbf{Optimiser} & \textbf{LR Scheduler} & \textbf{Initial Value} & \textbf{Peak Value} & \textbf{Final value} & \textbf{LR Scheduler} & \textbf{Value} & \textbf{Gradient Clipping} \\ \midrule
SGD & \texttt{cosine\_one\_cycle} & $5\times 10^{-4}$ & $5\times 10^{-2}$ & $5\times 10^{-3}$ & constant & $5\times 10^{-3}$ & 0 if $0.4\geq g^2 \geq 8 $ else 10  \\ \bottomrule
\end{tabular*}

\vspace{1em}

\begin{tabular*}{\linewidth}{@{\extracolsep{\fill}}cccc@{}}
\toprule
\multicolumn{4}{c}{\textbf{Sampling}\cellcolor[HTML]{EFEFEF}} \\ \cmidrule(rl){1-4}
\textbf{Number of samples} & \textbf{Number of Markov chains} & \textbf{Discarded samples per chain} & \textbf{Thinning factor} \\ \midrule
1,024 & 16 & $5$ & $2\times L\times L$ \\ \bottomrule
\end{tabular*}

\vspace{1em}

\begin{tabular*}{\linewidth}{@{\extracolsep{\fill}}ccc@{}}
\toprule
\multicolumn{3}{c}{\textbf{Ansatz}\cellcolor[HTML]{EFEFEF}} \\ \cmidrule(rl){1-3}
 \textbf{CNN kernel size} & \textbf{Chebyshev polynomial order} & \textbf{$\alpha$ Initialisation} \\ \midrule
3 & 3 & Table 1~\cite{chin1988exact} \\ \bottomrule
\end{tabular*}

\vspace{1em}

\begin{tabular*}{\linewidth}{@{\extracolsep{\fill}}ccc@{}}
\toprule
\multicolumn{3}{c}{\textbf{Runtime}\cellcolor[HTML]{EFEFEF}} \\ \cmidrule(rl){1-3}
\textbf{L} & \textbf{Number of training iterations} & \textbf{Number of samples handled in parallel} \\ \midrule
4 & 2,000 & 128 \\ \midrule
6 & 500 & 32 \\ \midrule
8 & 250 & 4 \\ \midrule
10 & 25 & 1 \\ \bottomrule
\end{tabular*}

\caption{Hyperparameters used throughout this work. LR = learning rate, SGD = stochastic gradient descent, CNN = convolutional neural network. $\texttt{cosine\_one\_cycle}$ is a varying learning rate (LR) scheduler from \texttt{Optax}~\cite{deepmind2020jax} based on~\cite{smith2019super}. Further explanations of the quantities mentioned are given in~\cref{sec:app:optimisation_details}.}
\label{tab:app:all_constant_hyperparams}
\end{table}

When sampling, we run several Markov chains in parallel to speed up the computation. We also discard the first 5 samples at the start of each chain, and then only accept every $(2\times L \times L)^{\text{th}}$ sample from then on -- ``thinning out'' the chain; the first is to discard any samples that may not have thermalised to the new distribution and the second is to reduce auto-correlation. As the change in the distribution between parameter updates is small, the thermalisation period was also small. The number of discards was increased and the thinning factor decreased until the Gelman-Rubin metric, $\hat{R}$, was in the range $1.0 \leq \hat{R} \leq 1.1$. This metric measures both the correlations between parallel Markov chains and the auto-correlation within the individual chains themselves~\cite{10.1214/ss/1177011136}, with the range $1.0 \leq \hat{R} \leq 1.1$ roughly equating to minimal correlations. Note that throughout this work the sampling was much more often in the range $1.00 \leq \hat{R} \leq 1.01$, only extending towards $1.1$ at small $g^2$ and large systems, and, as mentioned in the main text, slightly above $1.1$ for $g^2=0.1$ and $L>4$. In this final case there are likely some auto-correlations present in the samples used. 

The ansatz parameters pertaining to the sampling of the gauge fields was mostly unchanged from~\cite{spriggs_PRL}, with the exception of using the system-size-invariant final layer shown in~\cref{eq:app:plaquette_model}. The order of the Chebyshev polynomial was increased until no numerical benefit could be found. We found this sweet-spot to be 3.

\begin{figure}
    \centering
    \includegraphics{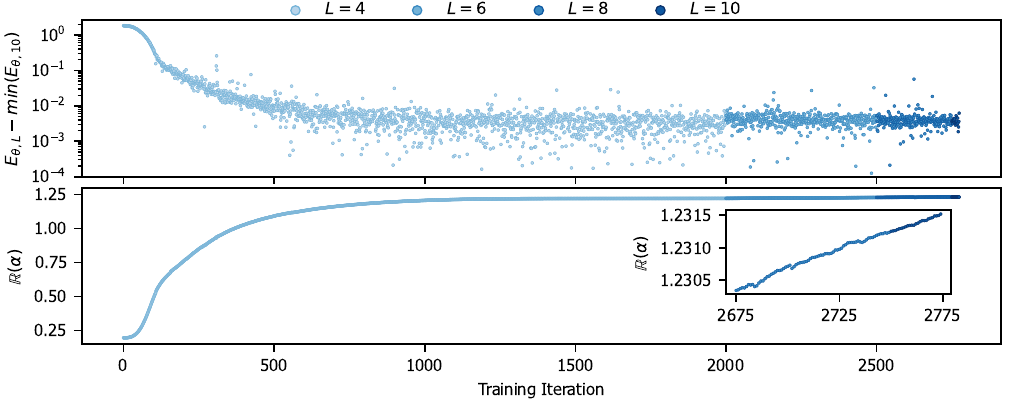}
    \caption{Training curves tracking the variational energy relative to the lowest energy found on the $10\times 10$ lattice (top) and the real component of an example ansatz parameter, $\alpha$ (from~\cref{eq:app:plaquette_model}), (bottom) over the entire training. The ansatz parameters from smaller lattices are carried over to the ansatz when applied to larger lattices. Data shown for $g^2=1$.}
    \label{fig:app:training_curve}
\end{figure}

To scale to larger systems requires more expensive computations. However, by design, there are no new parameters needed to simulate at larger systems. There are, however, still increased costs due to the configurations being larger. Not only does larger system size increase runtime because there are more computations to perform, it also requires more memory. Therefore, the number of configurations that are handled in parallel -- when computing observables -- is reduced with increased system size. The number of training iterations one each lattice size was a balance of runtime constraints and effect: the energies did not seem to meaningfully change with increased system size, yet we wanted to allow enough training iterations to ensure this is the case. An example of training over the full range of lattices is shown in~\cref{fig:app:training_curve}. From this Figure it is clear that most of the training occurs on the smallest lattice, and that the variational parameters are barely changing by the time training is stopped. We chose the real part of the $\alpha$ parameter in the final layer of the gauge field sampler (shown in~\cref{eq:app:plaquette_model}) as a representative parameter; there is clearly still a trend in $\alpha$, but not in a way that is making a meaningful contribution to the energy.

\begin{figure}
    \centering
    \includegraphics{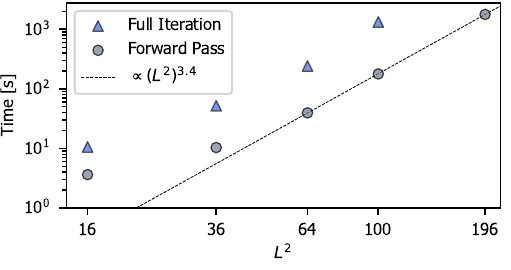}
    \caption{Time elapsed for a single iteration of: just the sampling and computation of the energy expectation value (forward pass, grey circles) or the combination of the forward pass and the updating of the variational parameters through computing gradients of the energy (full iteration, blue triangles). A linear fit to the log-log data for the forward pass yields the time scaling of $\mathcal{O}((L^2)^{3.4})$ for $L^2$ lattice sites; this fit was performed on the three largest volumes. The error bars are too small to contribute meaningfully on this scale and were thus omitted.}
    \label{fig:app:time_scaling}
\end{figure}

\begin{figure}
    \centering
    \includegraphics{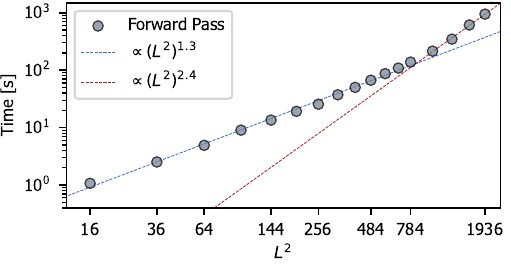}
    \caption{Time taken to compute the expectation value of the meson correlation function (\cref{eq:meson_correlator} for $r=1$) at various system sizes. The blue fit is performed on systems up to and including $L=28$ ($L^2=784$) and the red fit on all data above this. The error bars are too small to contribute meaningfully on this scale and were thus omitted.}
    \label{fig:app:time_scaling_correlator}
\end{figure}

Given that the ansatz can be used on systems that it has not been trained on, it makes sense to draw a distinction between the \textit{forward pass} containing: sampling a full set of field configurations and computing the expectation value of the energy, and the \textit{backwards pass}: computing the gradients of the energy to the variational parameters and updating them. A full iteration of training contains both the forward pass and the backwards pass, but to compute expectation values with an already trained ansatz only requires the forward pass. In~\cref{fig:app:time_scaling} we show the length of time elapsed in a single iteration of the forward pass as well as for the full training iteration at various system sizes. For this Figure we did not employ any parallelisation to assess the worst-case scaling. The data for the full iteration does not appear to yet tend towards a significant enough line to extract a fit, but it seems to be roughly a constant factor larger than the forward pass. Using the largest three simulations the runtime of the forward pass scales as $N^{3.4}$, where $N$ is number of nodes on the lattice -- alternatively, $(L^2)^{3.4}$. The data for the full iteration are averaged over 2000, 500, 250, and 25 iterations for $L=4,6,8,$ and $10$ respectively, and the data for the forward pass are all averaged over 10 iterations. Despite the limited statistics, the time per iteration is very consistent and the error bars are not meaningfully visible on the logarithmic scale and thus omitted in~\cref{fig:app:time_scaling}. The electric term in the Hamiltonian can easily be identified as the expensive term: it involves Laplacian-like computations and lots of automatic differentiation of matrix exponentials, which scale as $\mathcal{O}(N^3)$, therefore it is interesting to see the scaling of the computation of an observable that does not contain this term. In~\cref{fig:app:time_scaling_correlator} we show the time taken to compute the expectation value of the meson correlation function from~\cref{eq:meson_correlator} for $r=1$. Clearly this can scale well beyond the regime that the Hamiltonian was limited to, with the largest system considered being a $44 \times 44$ lattice. Here there seems to be two regimes: for $L\leq 28$ the time scales as $(L^2)^{1.3}$, and for $L>28$ it scales as $(L^2)^{2.4}$. This suggests that perhaps there are memory limitations occurring at the largest lattices, with possibly an expensive step that can no longer be vectorised. Regardless, this is a much more favourable scaling than for the Hamiltonian. Whilst a full study of the optimisations needed to lower the scaling for the Hamiltonian lies outside the scope of this work, one could try to explore a form for the fermionic component where $\partial e^{iF}$ can be computed without relying on automatic differentiation, or one could see if some of the calculations of the Jacobians, like $\partial e^{iF}$, could be replaced by Jacobi-vector products, which removes the need for the full Jacobian to be computed and stored in full.

\begin{figure} 
    \centering
    \includegraphics{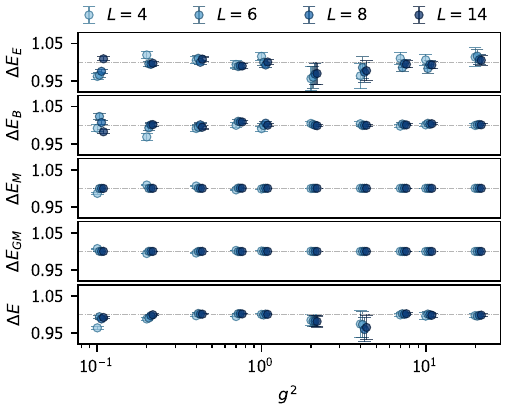}
    \caption{The relative change in the energy from different contributions to the Hamiltonian at different system sizes. All data are shown relative to the values from the $L=10$ simulations, the largest system on which the ansatz was trained, thus $\Delta E_i = E_i^{L=L}/E_i^{L=10}$. For $L=4,6,$ and $8$, the variational ansatz was trained for 2,000, 500, and 250 iterations respectively, with each larger system starting from the end-point of the smaller system's training, whereas the $L=14$ data are computed with the variational parameters unchanged from the $L=10$ case. Each row is a single term in the Hamiltonian of~\cref{eq:Ham_all_constants}, with the bottom row corresponding to the total energy, and the data are slightly offset in $g^2$ only for clarity. $m=0.5$ throughout.}
    \label{fig:larger_systems_intermediate_g}
\end{figure}

In~\cref{sec:intermediate_g} we presented the energy at $L=14$. Here we will show that despite capturing long-range correlations in the ansatz, the Hamiltonian did not appear to be particularly sensitive to long-range effects. \cref{fig:larger_systems_intermediate_g} shows the relative change in energy at different system sizes. It shows how the various terms in the Hamiltonian change after training on larger systems (from $L=4,6,$ and $8$) as well as how it changes when the ansatz is applied to a larger system upon which it was not trained ($L=14$). All data are shown relative to the data from $L=10$ in the form $\Delta E_i = E_i^{L=L}/E_i^{L=10}$. Clearly there are fluctuations, and even some that appear systematic, but none are both systematic and larger than the error estimates. We therefore suggest that the Hamiltonian may not be sensitive enough to long range correlations to completely validate the quality of the wavefunction representation.

\section{Staggered Fermions in $2+1$ Dimensions} \label[app]{sec:app:staggered_fermions}

There are well-known difficulties in writing down relativistic fermions on discrete lattices. The Nielsen–Ninomiya no-go theorem prohibits formulating a theory of fermions on a lattice with the associated global symmetries without extra, unwanted, fermions known as \textit{doublers}~\cite{NIELSEN1981219,NIELSEN198120,NIELSEN1981173}. What has been developed since is a variety of different prescriptions of lattice fermions, each containing non-physical features -- to avoid confronting the Nielsen–Ninomiya theorem -- but allowing for a theory of lattice fermions to be written down: the hope is that the non-physical features can be controlled. One such prescription is \textit{staggered fermions}. This formulation, originally proposed by Kogut and Susskind ~\cite{PhysRevD.11.395} and subsequently refined by Susskind~\cite{PhysRevD.16.3031} (and hence also called \textit{Susskind fermions}) keeps a remnant of the symmetry associated with massless fermions, and accepts the presence of some doublers, but fewer doublers than a naive discretisation would predict. Whilst much is understood of the effects of these unphysical features in the context of Euclidean spacetimes in conventional lattice QCD, the implications are less well-developed in the Hamiltonian literature, particularly for 2+1$d$ theories. In this Section we will derive the staggered fermion terms in the Hamiltonian in~\cref{eq:Ham_all_constants} and provide a mapping from this form to another commonly used form, similar to the Euclidean Kawamoto-Smit form~\cite{Kawamoto:1981hw}. Such a map will help clear up when alternative descriptions of the same Hamiltonian are physically either equivalent, or distinct.

\subsection{From the Continuum to Staggered Fermions}\label[app]{sec:app:staggered_derivation}
We will now walk through how to go from the continuum Lagrangian density of spinors in $2+1d$ to the fermionic part of the Hamiltonian in~\cref{eq:Ham_all_constants}. This will follow the original approach of Susskind~\cite{PhysRevD.16.3031}, albeit ending at a form that is equivalent only after a redefinition of fields. 

The Lagrangian density for a Dirac field in the presence of gauge fields is
\begin{equation}
    \mathcal{L} = \bar{\psi}(x)(i\gamma^\mu D_\mu - m)\psi(x),
\end{equation}
where $D_\mu = \partial_\mu + i gA_\mu$ for continuum gauge fields $A_\mu$, $\bar{\psi} = \psi^\dagger\gamma^0$, and $\psi$ is a two component spinor and $\gamma^\mu$ are chosen to be in the representation such that:
\begin{equation}
    \gamma^0 = \sigma^z, \hspace{3em} \gamma^1 = -i\sigma^y, \hspace{3em} \gamma^2=i\sigma^x.
\label{eq:app:gamma_mu_convention}
\end{equation}
Here, $\sigma^{x,y,z}$ are the Pauli matrices, and this choice ensures that $(\gamma^0)^2=1$ and $(\gamma^i)^2=-1$. Using the Legendre transformation, for the conjugate momentum $\pi=\dfrac{\partial \mathcal{L}}{\partial(\partial_0\psi)} = i\psi^\dagger$, to convert this into the Hamiltonian yields
\begin{equation}
\begin{split}
    \mathcal{H}(x)& = \pi \partial_0\psi(x) - \mathcal{L}(x)\\
    & = i\psi^\dagger(x)\partial_0\psi(x) - \psi^\dagger(x)\gamma^0\left(i\gamma^0D_0  + i\gamma^iD_i - m  \right)\psi(x)\\
    & = - \psi^\dagger(x)\left( -igA_0 + i\gamma^0\gamma^iD_i - \gamma^0m \right)\psi(x).
\end{split}
\end{equation}
If we choose the axial gauge, meaning that $A_0=0$ \footnote{This choice still leaves the gauge freedom in space discussed in~\cref{sec:gauge_transformations}.}, we are left with 
\begin{equation}
    \mathcal{H} = \psi^\dagger(x)\left( -i\gamma^0\gamma^iD_i + \gamma^0m \right)\psi(x).
\end{equation}

To write this on a discrete lattice we introduce the finite version of the covariant derivative
\begin{equation}
    D_\mu\psi(\vec{n}) = \frac{1}{2a_s}\left[ U_\mu(\vec{n})\psi(\vec{n}+\hat{\mu}) - U_{-\mu}(\vec{n})\psi(\vec{n}-\hat{\mu}) \right],
\end{equation}
in order to recover the fermionic part (dropping any pure gauge terms) of the `naive' Hamiltonian for Dirac fermions interacting with gauge fields
\begin{equation}
\begin{split}
    H_{GM} + H_M =& \\
    &\frac{-i}{2a_s}\sum_{\substack{j=1,2\\ \vec{n}\in\Lambda\\ \alpha,\beta=1,2 \\ A,B,C=1,2}}
    \psi_{A,\alpha}^\dagger(\vec{n})(\gamma^0)_{A,B}\left((\gamma^j)_{B,C}U_{j, \alpha, \beta}(\vec{n})\psi_{C,\beta}(\vec{n}+\hat{j}) - (\gamma^j)_{B,C} U_{-j,\alpha, \beta}(\vec{n})\psi_{C,\beta}(\vec{n}-\hat{j})\right)\\
    &+ \sum_{\substack{\vec{n}\in\Lambda\\ \alpha,\beta=1,2 \\ A,B=1,2}}m\psi^\dagger_{A,\alpha}(\vec{n})(\gamma^0)_{A,B}\delta_{\alpha, \beta}\psi_{B,\beta}(\vec{n}).
\end{split}
\end{equation}
It is worth lingering for a moment on the new indices here: $A,B,C$. These are spinor indices that we will now deliberately remove in order to arrive at the staggered fermion formulation. If we explicitly do the implicit sum over $j$, we get
\begin{equation}
\begin{split}
    H_{GM} + H_M =& \\
    &\frac{-i}{2a_s}\sum_{\substack{\vec{n}\in\Lambda\\ \alpha,\beta=1,2 \\ A,B,C=1,2}}\psi^\dagger_{A,\alpha}(\vec{n})(\gamma^0)_{A,B}\Big[(\gamma^1)_{B,C}U_{1,\alpha, \beta}(\vec{n})\psi_{C,\beta}(\vec{n}+\hat{1}) - (\gamma^1)_{B,C} U_{-1,\alpha, \beta}(\vec{n})\psi_{C,\beta}(\vec{n}-\hat{1}) \\
    &+ (\gamma^2)_{B,C}U_{2,\alpha, \beta}(\vec{n})\psi_{C,\beta}(\vec{n}+\hat{2}) - (\gamma^2)_{B,C} U_{-2,\alpha, \beta}(\vec{n})\psi_{C,\beta}(\vec{n}-\hat{2}) \Big]\\
    &+ \sum_{\substack{\vec{n}\in\Lambda\\ \alpha,\beta=1,2 \\ A,B=1,2}}m\psi^\dagger_{A,\alpha}(\vec{n})(\gamma^0)_{A,B}\delta_{\alpha, \beta}\psi_{B,\beta}(\vec{n}).\\
\end{split}
\label{eq:app:Hamiltonian_ito_spinors}
\end{equation}

This is a rather formidable expression. The point is, though, that we can now write out the sum over the spinor indices. Following the prescription of~\cite{PhysRevD.16.3031}, we introduce odd and even lattice sites. We split our two component spinors into one component objects that live on either an odd or and even site. Thus:
\begin{equation}
    \psi_{A,\alpha}(\vec{n}) = \begin{pmatrix} \chi_{Even, \alpha}(\vec{n})\\\chi_{Odd, \alpha}(\vec{n}) \end{pmatrix},
\end{equation}
where $\chi$ are fermionic operators that no longer have spinor indices. Since these are independent fields, we are free to say that both $\chi_{Even}$ and $\chi_{Odd}$ can be just denoted $\chi$.

The mass term is the simplest to write this sum out explicitly for. Let's start by considering the mass term in~\cref{eq:app:Hamiltonian_ito_spinors} for the case where $\vec{n}$ denotes the even sublattice:
\begin{equation}
\begin{split}
    H_M &= \sum_{\substack{\vec{n}\in\Lambda\\ \alpha,\beta=1,2 \\ A,B=1,2}}m\chi^\dagger_{A,\alpha}(\vec{n})(\gamma^0)_{A,B}I_{\alpha, \beta}\chi_{B,\beta}(\vec{n})\\
    &=\sum_{\substack{\vec{n}\in\Lambda\\ \alpha,\beta=1,2\\ A,B=1,2}}m \begin{pmatrix} \chi^\dagger_{ \alpha}(\vec{n})&0\end{pmatrix}_A \begin{pmatrix} 1&0\\0&-1\end{pmatrix}_{A,B}I_{\alpha, \beta}\begin{pmatrix} \chi_{\beta}(\vec{n})\\0 \end{pmatrix}_B\\
    &=\sum_{\substack{\vec{n}\in\Lambda\\ \alpha,\beta=1,2}}m \chi^\dagger_{\alpha}(\vec{n})I_{\alpha, \beta}\chi_{\beta}(\vec{n})\\
    &=\sum_{\substack{\vec{n}\in\Lambda\\ \alpha=1,2}}m \chi^\dagger_{\alpha}(\vec{n})\chi_{\alpha}(\vec{n}).
\end{split}
\end{equation}
Now if $\vec{n}$ denotes the odd sublattice
\begin{equation}
\begin{split}
    H_M &= \sum_{\substack{\vec{n}\in\Lambda\\ \alpha,\beta=1,2 \\ A,B=1,2}}m\chi^\dagger_{A,\alpha}(\vec{n})(\gamma^0)_{A,B}I_{\alpha, \beta}\chi_{B,\beta}(\vec{n})\\
    &=\sum_{\substack{\vec{n}\in\Lambda\\ \alpha,\beta=1,2\\ A,B=1,2}}m \begin{pmatrix} 0& \chi^\dagger_{\alpha}(\vec{n})\end{pmatrix}_A \begin{pmatrix} 1&0\\0&-1\end{pmatrix}_{A,B}I_{\alpha, \beta}\begin{pmatrix} 0\\ \chi_{\beta}(\vec{n}) \end{pmatrix}_B\\
    &=\sum_{\substack{\vec{n}\in\Lambda\\ \alpha,\beta=1,2}}m \chi^\dagger_{\alpha}(\vec{n})(-1)I_{\alpha, \beta}\chi_{\beta}(\vec{n})\\
    &=\sum_{\substack{\vec{n}\in\Lambda\\ \alpha=1,2}}(-1) m \chi^\dagger_{\alpha}(\vec{n})\chi_{\alpha}(\vec{n}).
\end{split}
\end{equation}
These can trivially be combined, so that $\vec{n}$ sums over every lattice site so long as we introduce the staggered sign $(-1)^{\vec{n}}$. Thus we arrive at the form in~\cref{eq:Ham_all_constants}:
\begin{equation}
    H_M = m\sum_{\substack{\vec{n}\in\Lambda\\ \alpha=1,2}}(-1)^{\vec{n}} \chi^\dagger_{\alpha}(\vec{n})\chi_{\alpha}(\vec{n}).
\label{eq:app:H_M_spinor}
\end{equation}

The term $H_{GM}$ has more contributions, but we simply employ the same technique and turn the screw. Denoting $H_{GM} = H_1 + H_{-1} + H_2 + H_{-2}$ owing to which direction the link in each of the four terms is pointing, we will perform the same odd/even sublattice split to show the final form of $H_1$ and $H_2$ once the spinor indices have been summed over (the others can be done analogously or recovered through taking the Hermitian conjugates of $H_1$ and $H_2$). Starting with $H_1$:
\begin{equation}
\begin{split}
    H_1 &= \frac{-i}{2a_s}\sum_{\substack{\vec{n}\in\Lambda\\ \alpha,\beta=1,2 \\ A,B,C=1,2}}\psi^\dagger_{A,\alpha}(\vec{n})(\gamma^0)_{A,B}(\gamma^1)_{B,C}U_{1,\alpha, \beta}(\vec{n})\psi_{C,\beta}(n+\hat{1})\\
    &= \frac{i}{2a_s}\sum_{\substack{\vec{n}\in\Lambda\\ \alpha,\beta=1,2 \\ A,C=1,2}}\psi^\dagger_{A,\alpha}(\vec{n})\begin{pmatrix} 0&1\\1&0\end{pmatrix}_{A,C}U_{1,\alpha, \beta}(\vec{n})\psi_{C,\beta}(\vec{n}+\hat{1}).\\
\end{split}
\end{equation}
For $\vec{n}$ being even this means that $\vec{n}+\hat{1}$ must be odd. Therefore we get 
\begin{equation}
\begin{split}
    H_1 &= \frac{i}{2a_s}\sum_{\substack{\vec{n}\in\Lambda\\ \alpha,\beta=1,2\\A,C=1,2}}\begin{pmatrix} \chi^\dagger_{\alpha}(\vec{n}) & 0 \end{pmatrix}_A \begin{pmatrix} 0&1\\1&0\end{pmatrix}_{A,C} U_{1,\alpha, \beta}(\vec{n})\begin{pmatrix} 0 \\ \chi_{\beta}(\vec{n}+\hat{1}) \end{pmatrix}_C\\
    &= \frac{i}{2a_s}\sum_{\substack{\vec{n}\in\Lambda\\ \alpha,\beta=1,2}}\chi^\dagger_{\alpha}(\vec{n})U_{1,\alpha, \beta}(\vec{n})\chi_{\beta}(\vec{n}+\hat{1}).\\
\end{split}
\end{equation}
Considering $\vec{n}$ odd we get
\begin{equation}
\begin{split}
    H_1 &= \frac{i}{2a_s}\sum_{\substack{\vec{n}\in\Lambda\\ \alpha,\beta=1,2\\ A,C=1,2}}\begin{pmatrix} 0 & \chi^\dagger_{\alpha}(\vec{n}) \end{pmatrix}_A \begin{pmatrix} 0&1\\1&0\end{pmatrix} _{A,C}U_{1,\alpha, \beta}(\vec{n})\begin{pmatrix} \chi_{\beta}(\vec{n}+\hat{1}) \\ 0 \end{pmatrix}_C\\
    &= \frac{i}{2a_s}\sum_{\substack{\vec{n}\in\Lambda\\ \alpha,\beta=1,2}}\chi^\dagger_{\alpha}(\vec{n})U_{1,\alpha, \beta}(\vec{n})\chi_{\beta}(\vec{n}+\hat{1}).\\
\label{eq:app:H_1}
\end{split}
\end{equation}
As the expression for these is the same regardless of which sublattice $\vec{n}$ is on, no staggered sign is needed.

As for $H_2$:
\begin{equation}
    \begin{split}
        H_2 &= \frac{-i}{2a_s}\sum_{\substack{\vec{n}\in\Lambda\\ \alpha,\beta=1,2 \\ A,B,C=1,2}}\psi^\dagger_{A,\alpha}(\vec{n})(\gamma^0)_{A,B}(\gamma^2)_{B,C}U_{2,\alpha,\beta}(n)\psi_{C,\beta}(\vec{n}+\hat{2})\\
        &=\frac{-i}{2a_s}\sum_{\substack{\vec{n}\in\Lambda\\ \alpha,\beta=1,2 \\ A,C=1,2}}\psi^\dagger_{A,\alpha}(\vec{n})i\begin{pmatrix} 0&-1\\1&0 \end{pmatrix}_{A,C}U_{2,\alpha,\beta}(\vec{n})\psi_{C,\beta}(\vec{n}+\hat{2})\\
        &=\frac{1}{2a_s}\sum_{\substack{\vec{n}\in\Lambda\\ \alpha,\beta=1,2 \\ A,C=1,2}}\psi^\dagger_{A,\alpha}(\vec{n})\begin{pmatrix} 0&-1\\1&0 \end{pmatrix}_{A,C}U_{2,\alpha,\beta}(\vec{n})\psi_{C,\beta}(\vec{n}+\hat{2}).\\
    \end{split}
\end{equation}
Consider $\vec{n}$ even (thus $\vec{n}+\hat{2}$ odd)
\begin{equation}
    \begin{split}
        H_2 &= \frac{1}{2a_s}\sum_{\substack{\vec{n}\in\Lambda\\ \alpha,\beta=1,2 \\ A,C=1,2}}
        \begin{pmatrix}\chi_{\alpha}^\dagger(\vec{n}) & 0 \end{pmatrix}_A\begin{pmatrix} 0&-1\\1&0 \end{pmatrix}_{A,C}U_{2,\alpha,\beta}(\vec{n})\begin{pmatrix}0\\\chi_{\beta}(\vec{n}+\hat{2})\end{pmatrix}_C.\\
        &= \frac{1}{2a_s}\sum_{\substack{\vec{n}\in\Lambda\\ \alpha,\beta=1,2}}
        (-1)\chi_{\alpha}^\dagger(\vec{n})U_{2,\alpha,\beta}(\vec{n})\chi_{\beta}(n+\hat{2}).\\
    \end{split}
\end{equation}
Likewise for $\vec{n}$ odd
\begin{equation}
    \begin{split}
        H_2 &= \frac{1}{2a_s}\sum_{\substack{\vec{n}\in\Lambda\\ \alpha,\beta=1,2 \\ A,C=1,2}}\begin{pmatrix}0& \chi^\dagger_{\alpha}(\vec{n})\end{pmatrix}_A\begin{pmatrix} 0&-1\\1&0 \end{pmatrix}_{A,C}U_{2,\alpha,\beta}(n)\begin{pmatrix}\chi_{\beta}(\vec{n}+\hat{2}) \\ 0\end{pmatrix}_C.\\
        &= \frac{1}{2a_s}\sum_{\substack{\vec{n}\in\Lambda\\ \alpha,\beta=1,2}}\chi^\dagger_{\alpha}(\vec{n})U_{2,\alpha,\beta}(\vec{n})\chi_{\beta}(\vec{n}+\hat{2}).\\
    \end{split}
\end{equation}
Like the mass term, these can be combined using the same staggered term. Thus:
\begin{equation}
        H_2 = \frac{1}{2a_s}\sum_{\substack{\vec{n}\in\Lambda\\ \alpha,\beta=1,2}}(-1)^{\vec{n}}\chi^\dagger_{\alpha}(\vec{n})U_{2,\alpha,\beta}(\vec{n})\chi_{\beta}(\vec{n}+\hat{2}).
\label{eq:app:H_2}
\end{equation}

Between~\cref{eq:app:H_1,eq:app:H_2}, their Hermitian conjugates and~\cref{eq:app:H_M_spinor}, this derives the staggered fermion contributions to the Hamiltonian in~\cref{eq:Ham_all_constants}.

In closing, it is worth noting that the choice of representation for $\gamma^\mu$ in~\cref{eq:app:gamma_mu_convention} is not unique, and alternative choices lead to alternative final forms of the Hamiltonian. These can be related to each other through field redefinitions, an example of which is given in the following Section.

\subsection{Reinterpretation in Terms of Spinors} \label[app]{sec:app:spinorflavor}
We have just shown one way to write a discrete version of a continuum theory of chiral fermions. The resulting theory does not have the same properties as the original continuum formulation. By spreading out a single spinor over the even and odd sublattices we have removed the spinor algebra -- as desired -- but lost touch which exactly what continuum quantum numbers we are dealing with. In this Section we will rewrite the lattice Hamiltonian \cref{eq:Ham_all_constants} in terms of fields indexed in the same way as continuum spinors; in so doing we will explore which, if any, features of the original theory were lost. 

In order to understand the physical content of the model it is clearly important to interpret the fermion operators appearing in \cref{eq:Ham_all_constants} in terms of continuum spinor (and possibly flavour) degrees of freedom. Here we will focus on the case at hand, namely a 2+1$d$ field theory with two discretised dimensions. To begin we first define a new fermion basis via the space-dependent unitary operation $\chi(\vec{n})=(-i)^{n_1\,{\rm mod}2}(-1)^{n_2(1-n_1)}\tilde\chi(\vec{n})$, so that $H_{GM}+H_M=\sum\tilde\chi^\dagger \tilde h\tilde\chi$ with (for convenience $U_\mu$ is set to unity throughout this Section)
\begin{equation}
    \tilde h_{\vec{n},\vec{m}}={1\over2a_s}\biggl[(-1)^{n_1+n_2}\left(\delta_{\vec{m},\vec{n}+\hat1}-\delta_{\vec{m},\vec{n}-\hat1}\right)
    +(-1)^{n_2}\left(\delta_{\vec{m},\vec{n}+\hat2}-\delta_{\vec{m},\vec{n}-\hat2}\right)\biggr]+m(-1)^{n_1+n_2}\delta_{\vec{m},\vec{n}}.
    \label{eq:HKS}
\end{equation}
The $\tilde\chi$-basis has  a space-dependent real sign $\eta(\vec{n},\vec{n}+\hat\mu)$ associated with each link hopping, reminiscent of the Kawamoto-Smit basis used for staggered fermions in Euclidean lattice field theory. Unlike the Euclidean version the factor is necessarily oriented, with 
the backwards link $\eta(\vec{n}+\hat\mu,\vec{n})=-\eta(\vec{n},\vec{n}+\hat\mu)$. However the key property, namely that the ordered product of $\eta$s around any elementary plaquette in the plane equals $-1$, is retained. 

The kernel $\tilde h$ has a translational symmetry only under shifts of an even number of lattice spacings; its reformulation in a basis with explicit spinor indices follows a path well-known in the Euclidean literature~\cite{Kluberg-Stern:1983lmr}. First, relabel the fields $\tilde\chi_A(\vec{y})=\tilde\chi(2\vec{n}+\vec{A})$ where $\vec{y}$ labels a site on a lattice of spacing $2a_s$ and $\vec{A}\in\{(0,0),(0,1),(1,0),(1,1)\}$. After a little manipulation the Hamiltonian reads
\begin{equation}
    H = \sum_{\vec{y},\vec{A}}\tilde\chi^\dagger_A(\vec{y})(-1)^{A_1+A_2}[\Delta_1+(-1)^{A_1}\dd_1^2]\tilde\chi_{\hat A}(\vec{y})
    +\tilde\chi^\dagger_A(\vec{y})(-1)^{A_2}[\Delta_2+(-1)^{A_2}\dd_2^2]\tilde\chi_{\tilde A}(\vec{y})
    +m(-1)^{A_1+A_2}\tilde\chi^\dagger_A(\vec{y})\tilde\chi_A(\vec{y}),
    \label{eq:HchiA}
\end{equation}
with $\hat{\vec{A}}\equiv\vec{A}+(1,0)\,{\rm mod}2$, $\tilde{\vec{A}}\equiv\vec{A}+(0,1)\,{\rm mod}2$, and the finite difference operators
\begin{eqnarray}
\Delta_\mu f(\vec{y})&=&{{f(\vec{y}+\hat\mu)-f(\vec{y}-\hat\mu)}\over4a_s}\sim\partial_\mu,\label{eq:Delta}\\
\dd^2_\mu f(\vec{y})&=&{{2f(\vec{y})-f(\vec{y}+\hat\mu)-f(\vec{y}-\hat\mu)}\over4a_s}\sim-a_s\partial^2_\mu.
\end{eqnarray}
The $\sim$ denotes the long wavelength limit $a_s\partial\to0$, where formally $\dd^2_\mu$ is irrelevant. 
Next define a new field variable $q(\vec{y})$:
\begin{equation}
q^{\alpha a}(\vec{y})={1\over\sqrt{2}}\sum_A\Gamma_A^{\alpha a}\tilde\chi_A(\vec{y});\;\;\;
\tilde\chi_A(\vec{y})=\sqrt{2}\Gamma_A^{\dagger a\alpha}q^{\alpha a}(\vec{y}),
\end{equation}
with the $2\times2$ matrix $\Gamma_A\equiv\sigma_1^{A_1}\sigma_2^{A_2}$,
with $\sigma_\mu$ hermitian Pauli matrices satisfying
$\{\sigma_\mu,\sigma_\nu\}=2\delta_{\mu\nu}$,
$[\sigma_\mu,\sigma_\nu]=2i\varepsilon_{\mu\nu\lambda}\sigma_\lambda$. Important orthogonality relations follow:
\begin{equation}
{1\over2}\sum_A\Gamma_A^{\alpha a}\Gamma_A^{\dagger
b\beta}=\delta^{\alpha\beta}\delta^{ab};\;\;\;
{1\over2}\Gamma_A^{\dagger b\beta}\Gamma_{A^\prime}^{\beta
b}=\delta_{A,A^\prime}, 
\label{eq:ortho}
\end{equation}
with summation over repeated indices understood. So, for example, the first term in \cref{eq:HchiA} is recast using \cref{eq:ortho} as
\begin{eqnarray}
2\sum_Aq^{\dagger a \alpha}\Gamma_A^{\alpha a}(-)^{A_1+A_2}\Delta_1\Gamma_{\hat
A}^{\dagger b\beta}q^{\beta b}
&=&2\sum_{\hat A}q^{\dagger a\alpha}(\sigma_1\Gamma_{\hat A})^{\alpha
a}(-)^{A_1+A_2}\Gamma_{\hat A}^{\dagger b\beta}\Delta_1q^{\beta b}\nonumber\\
=2\sum_{\hat A}q^{\dagger a\alpha}(\sigma_1\sigma_3\Gamma_{\hat A}\sigma_3)^{\alpha
a}\Gamma_{\hat A}^{\dagger b\beta}\Delta_1q^{\beta b}
&=&4q^{\dagger
a\alpha}(\sigma_1\sigma_3)^{\alpha\beta}\sigma_3^{ba}\Delta_1q^{\beta
b}
= 4q^\dagger(\sigma_1\sigma_3\otimes\bar\sigma_3)\Delta_1q
\end{eqnarray}
where $\bar\sigma_\mu\equiv(\sigma_\mu)^*$.
The factor of 4 can be
reabsorbed into the volume element since $\sum_{\vec{n}}a_s^2\sim4\sum_{\vec{y}}a_s^2$. Repeating similar
steps for the other terms and suppressing spatial arguments we arrive at
\begin{equation}
H=\sum_{\vec{y},\mu}q^\dagger(\sigma_\mu\sigma_3\otimes\bar\sigma_3)\Delta_\mu
q+q^\dagger(\mathbbm{1}\otimes\bar\sigma_\mu)\dd^2_\mu
q+m\sum_yq^\dagger(\sigma_3\otimes\bar\sigma_3)q.\label{eq:HKSq}
\end{equation}

In lattice QCD, it is customary to regard the first matrix in the tensor product as
acting on spinor indices (denoted by Greek symbols), and the second on ``flavour'' or ``taste'', indexed by Latin.
From this point of view $H$ describes two flavours of
two-component spinor in two spatial dimensions.
However, 2+1$d$ theories can also accommodate four-component spinors, which
encourages us to identify $4\times4$ matrices via:
\begin{equation}
\gamma_0=\sigma_3\otimes\bar\sigma_3;\;\;
\gamma_1=-\sigma_1\otimes\mathbbm{1}_2;\;\;
\gamma_2=-\sigma_2\otimes\mathbbm{1}_2;\;\;
\gamma_3=\sigma_3\otimes\bar\sigma_2,\label{eq:gammaID1}
\end{equation}
whence
\begin{equation}
\gamma_5\equiv\gamma_0\gamma_1\gamma_2\gamma_3=-\sigma_3\otimes\bar\sigma_1;\;\;
\gamma_0\gamma_3=i\mathbbm{1}_2\otimes\bar\sigma_1;\;\;
\gamma_0\gamma_5=i\mathbbm{1}_2\otimes\bar\sigma_2;\;\;
\gamma_3\gamma_5=-i\mathbbm{1}_2\otimes\bar\sigma_3.\label{eq:gammaID2}
\end{equation}
These obey the relations associated  with hermitian Euclidean Dirac matrices,
viz. $\gamma_\mu^\dagger=\gamma_\mu$ and
$\{\gamma_\mu,\gamma_\nu\}=2\delta_{\mu\nu}$ for $\mu\in\{0,1,2,3,5\}$.
We can now rewrite $H$ in terms of a four-component spinor field $\psi(\vec{y})$:
\begin{equation}
H=\sum_{\vec{y}}\psi^\dagger\gamma_0({\textstyle\sum_{\mu=0,1,2}}\gamma_\mu\Delta_\mu)\psi
-i\psi^\dagger\gamma_0(\gamma_3\dd^2_1+\gamma_5\dd^2_2)\psi+m\psi^\dagger\gamma_0\psi.
\label{eq:HKSpsi}
\end{equation}
Dropping the irrelevant terms and using \cref{eq:Delta}, we recover the expected
continuum form 
\begin{equation}
H\approx H_{\rm cont}=\int d^2y\,\bar\psi(\gamma_\mu\partial_\mu+m)\psi,
\label{eq:Hlongwavelenth}
\end{equation}
describing a single four-component relativistic fermion flavour,
with the identification $\bar\psi=\psi^\dagger\gamma_0$.

Now, in the limit $m\to0$, $H_{\rm cont}$ remains invariant under two distinct global rotations $\psi\mapsto e^{i\alpha\gamma_3}\psi$ and 
$\psi\mapsto e^{i\alpha\gamma_5}\psi$. 
These rotations together with $\psi\mapsto e^{i\alpha}\psi$ and 
$\psi\mapsto e^{\gamma_3\gamma_5}\psi$ 
generate a global U(2) symmetry protecting the fermions from acquiring mass through perturbative quantum corrections; 
for $m\not=0$ the $\gamma_3$ and $\gamma_5$ rotations are no longer invariances and the symmetry is reduced to 
U(1)$\otimes$U(1). In the presence of gauge interactions which respect U(2) symmetry we can be confident the massless limit of the theory does indeed correspond to choosing $m=0$. However, the presence of the irrelevant $\dd^2_\mu$ terms in $H$, which would 
induce gauge-fermion interactions once link variables $U_\mu$ are reintroduced, spoils this. The condition for a symmetry generated by \textit{e.g.} $\psi\mapsto e^{i\alpha\Gamma}\psi$ to be an invariance of the Hamiltonian is $[\Gamma,h]=0$. Write $h=h_\Delta+h_{\dd}+h_m$. For $h_\Delta$
the non-trivial relations needed are 
\begin{equation}
    [\sigma_3\otimes\bar\sigma_2,\sigma_\mu\sigma_3\otimes\bar\sigma_3]\sim[\gamma_3,\gamma_0\gamma_\mu]=0;\;\;\;
[\sigma_3\otimes\bar\sigma_1,\sigma_\mu\sigma_3\otimes\bar\sigma_3]\sim[\gamma_5,\gamma_0\gamma_\mu]=0;\;\;\;
[i\mathbbm{1}\otimes\bar\sigma_3,\sigma_\mu\sigma_3\otimes\bar\sigma_3]\sim[\gamma_3\gamma_5,\gamma_0\gamma_\mu]=0,
\end{equation}
where we show the required relations in both $q$- and $\psi$-bases. $H_\Delta$ therefore respects the full U(2) symmetry. For $h_m$ we find
\begin{equation}
    [\sigma_3\otimes\bar\sigma_2,\sigma_3\otimes\bar\sigma_3]\sim[\gamma_3,\gamma_0]\not=0;\;\;\;
[\sigma_3\otimes\bar\sigma_1,\sigma_3\otimes\bar\sigma_3]\sim[\gamma_5,\gamma_0]\not=0;\;\;\;
[i\mathbbm{1}\otimes\bar\sigma_3,\sigma_3\otimes\bar\sigma_3]\sim[\gamma_3\gamma_5,\gamma_0]=0;
\end{equation}
here the non-vanishing commutators signify the invariance of $H_m$ is limited to the U(1)$\otimes$U(1) subgroup generated 
by $\psi\mapsto e^{i\alpha}\psi$, $\psi\mapsto e^{\beta\gamma_3\gamma_5}\psi$. 

For $h_{\dd}$ however we find
\begin{equation}
[\sigma_3\otimes\bar\sigma_2,\mathbbm{1}\otimes\bar\sigma_1]\sim[\gamma_3,\gamma_0\gamma_3]\not=0;\;\;\;
[\sigma_3\otimes\bar\sigma_1,\mathbbm{1}\otimes\bar\sigma_2]\sim[\gamma_5,\gamma_0\gamma_5]\not=0;\;\;\;
[i\mathbbm{1}\otimes\bar\sigma_3,\mathbbm{1}\otimes\bar\sigma_\mu]\sim[\gamma_3\gamma_5,\gamma_0\gamma_3]\not=0
\end{equation}
The formally irrelevant $h_{\dd}$ spoils things, moreover in a way which
distinguishes $\dd^2_1$ from $\dd^2_2$.
$H_{\dd}$ has many similarities with the Wilson term added to remove doubler contributions in orthodox lattice
field theory, and we anticipate similar issues will arise in this case -- in an interacting theory quantum corrections
induced by $H_{\dd}$ will induce mass-generating terms (\cref{eq:m3,eq:m5})
so that the location of the massless limit is {\it a priori\/}
unknown and must be found by introducing extra Hamiltonian terms $H_{M3},H_{M5}$ with fine-tuned parameters. Only at the symmetric point would it be
possible, say, for massless Goldstone states resulting, say, from spontaneous breaking of U(2)$\to$U(1)$\otimes$U(1) to be observed.
\footnote{Euclidean staggered fermions
have a U(1)$\otimes$U(1)$_\varepsilon$ symmetry in any dimension, with the
U(1)$_\varepsilon$ a proxy for ``chiral symmetry'' protecting against mass generation whose spontaneous breaking
yields exactly one massless Goldstone.
With 4 discrete dimensions~\cite{Kluberg-Stern:1983lmr} the equivalent
Wilson-like term has spin/flavour structure
$\mathbbm{1}_4\otimes\bar\gamma_\mu\bar\gamma_5$, and the residual U(1)$_\varepsilon$
symmetry is generated by $\gamma_5\otimes\bar\gamma_5$ such that
$\{\gamma_5\otimes\bar\gamma_5,\mathbbm{1}\otimes\bar\gamma_\mu\bar\gamma_5\}=0$.
For 3 discrete dimensions~\cite{Burden:1986by} the Wilson-like
term has spin/flavour structure 
$\gamma_3\otimes\bar\sigma_\mu$, and the residual U(1)$_\varepsilon$
symmetry is generated by $\gamma_5\otimes\mathbbm{1}_2$. In neither case is fine tuning required to recover the massless limit.}

Next consider parity, defined in 2 spatial dimensions by inversion of just one of the space axes:
\begin{equation}
    x_1\mapsto-x_1;\;\;\;x_2\mapsto x_2.
\end{equation}
There are two distinct ways to invert a square lattice through one direction. The first
choice maps odd sites to odd sites and even to even:
\begin{equation}
n_1\mapsto-n_1;\;\;\;n_2\mapsto n_2.
\label{eq:paritynaive}
\end{equation}
It is readily checked that in the original $\tilde\chi$-basis \cref{eq:HKS}, $H$, including the term proportional to $m$,
remains invariant if the fermions
transform as $\tilde\chi\mapsto(-1)^{n_1}\tilde\chi$. In the $q$-basis this transformation
looks like $q\mapsto(\sigma_2\otimes\bar\sigma_2)q$. However, the $\vec{y}$ assignments required for the passage $\tilde\chi\to\tilde\chi_A$
are mixed up under \cref{eq:paritynaive}, making the parity transformation of the $\dd^2_1$ term inconsistent with the expected behaviour of a second derivative. A better choice is to invert in the axis bisecting adjacent sites:
\begin{equation}
n_1\mapsto1-n_1;\;\;\;n_2\mapsto n_2,
\label{eq:parity}
\end{equation}
which maps odd to even sites and {\em vice versa}. In $\tilde\chi$-basis the kinetic
terms in \cref{eq:HKS} remain invariant if $\tilde\chi(n_1,n_2)\mapsto\tilde\chi(1-n_1,n_2)$, but in this case the mass term maps
to $m\tilde\chi^\dagger(1-n_1,n_2)(-1)^{n_1+n_2+1}\tilde\chi(1-n_1,n_2)$ and thus changes sign. In $q$-basis
the corresponding transformation is $q\mapsto(\sigma_1\otimes\mathbbm{1})q$ and in $\psi$-basis
$\psi\mapsto\gamma_1\psi$. The component analysis reads:
\begin{equation}
    h_\Delta:\;\;\;
    \{\sigma_1\otimes\mathbbm{1},\sigma_1\sigma_3\otimes\bar\sigma_3\}\sim\{\gamma_1,\gamma_0\gamma_1\}=0;\;\;\;
    [\sigma_1\otimes\mathbbm{1},\sigma_2\sigma_3\otimes\bar\sigma_3]\sim[\gamma_1,\gamma_0\gamma_2]=0
    \label{eq:hDelta}
\end{equation}
\begin{equation}
h_{\dd}:\;\;\;
[\sigma_1\otimes\mathbbm{1},\mathbbm{1}\otimes\bar\sigma_\mu]\sim[\gamma_1,\gamma_0\gamma_3]=[\gamma_1,\gamma_0\gamma_5]=0
\label{eq:hdelta}
\end{equation}
but
\begin{equation}
h_m:\;\;\;
\{\sigma_1\otimes\mathbbm{1},\sigma_3\otimes\bar\sigma_3\}\sim\{\gamma_1,\gamma_0\}=0
\label{eq:hmparity}
\end{equation}
The transformation \cref{eq:parity} thus preserves the desired structure of the kinetic terms \cref{eq:hDelta,eq:hdelta} under
relabelling from $\vec{n}$ to $\vec{y}$, but at the price of making the local mass term
$m\tilde\chi^\dagger(-1)^{n_1+n_2}\tilde\chi$ parity-odd, as confirmed by the anticommutators in \cref{eq:hmparity}. In 2+1$d$ gauge theory 
this has profound consequences; the theory is no longer protected from a Chern-Simons term induced by quantum corrections,
altering the infra-red gauge field dynamics.

It is possible to engineer parity-invariant mass terms of the form (\textit{Cf.} (\cref{eq:m3,eq:m5}))
\begin{equation}
\psi^\dagger i\gamma_0\gamma_3\psi,\,\psi^\dagger i\gamma_0\gamma_5\psi\;\sim\;
q^\dagger(\mathbbm{1}\otimes\bar\sigma_1)q,\,q^\dagger(\mathbbm{1}\otimes\bar\sigma_2)q\;\sim\;
\tilde\chi^\dagger(\vec{n})(-1)^{n_2}\tilde\chi(\vec{n}\pm\hat1),\tilde\chi^\dagger(\vec{n})\tilde\chi(\vec{n}\pm\hat2).
\end{equation}
This requires the mass term to be formed from field operators separated by a spatial link. 
Experience from Euclidean lattice gauge theory suggests that lattice artifacts are
mitigated if multi-link composites are averaged over forwards and backwards
directions, though this obscures the relation between $\vec{n}$ and $\vec{y}$-indexed
lattices.

Perhaps a more elegant route to a parity-invariant theory, this time with a local mass term, is via 
the introduction a second fermion species, doubling the number of degrees of freedom, so that the field is now
labelled $\tilde\chi_u,\tilde\chi_d$. The two species are allotted masses of opposite
sign, \textit{i.e.}
\begin{equation}
H_m=\sum m(-1)^{n_1+n_2}[\tilde\chi_u^\dagger\tilde\chi_u-\tilde\chi_d^\dagger\tilde\chi_d]
=\sum mq^\dagger(\sigma_3\otimes\bar\sigma_3\otimes\tau_3)q=\sum m\psi^\dagger(\gamma_0\otimes\tau_3)\psi,
\end{equation}
where Pauli matrices $\tau$ act in the $(u,d)$-space.
$H$ is now invariant under a parity transformation which flips the
$u$ and $d$ components:
\begin{equation}
q\mapsto(\sigma_1\otimes\mathbbm{1}\otimes\tau_1)q;\;\;\
\psi\mapsto(\gamma_1\otimes\tau_1)\psi.
\end{equation}

In summary, the symmetries of \cref{eq:Ham_all_constants} are as follows: the original global U(2) symmetry of continuum massless reducible fermions in 2+1$d$ is explicitly broken by the ${\rm d}^2$ terms down to a residual U(1) generated by 
$\chi\mapsto e^{i\alpha}\chi$. U(2) is recovered with the introduction of $H_{M3},H_{M5}$ (\cref{eq:m3,eq:m5})  by fine-tuning the parameters $m_3,m_5$. In addition, a parity Z$_2$ is explicitly broken by setting the parameter $m\not=0$.\footnote{or implicitly via a particular FGS ansatz choice such as $\vert D\rangle$ in~\cref{eq:|D>}}
Thus, it is possible to identify spinor degrees of freedom for the 2+1$d$ Susskind Hamiltonian \cref{eq:Ham_all_constants}
such that a single four-component relativistic spinor emerges in the long-wavelength limit described by \cref{eq:Hlongwavelenth}. However, with two discretised dimensions there are just four fermion components per site on the $\vec{y}$-lattice, so the resulting algebra is not rich enough to 
accommodate a symmetry protecting the fermion from additive mass renormalisation induced by formally irrelevant terms. Furthermore the local mass term $H_M$ changes sign under the most natural definition of parity. The first issue is technical in nature and potentially not much more severe than that routinely encountered using Wilson lattice fermions. The second problem is more fundamental, and deserves wider recognition among the community exploring 2+1$d$ lattice gauge theories using a Hamiltonian formulation.

\subsection{Positive and negative fermion masses} \label[app]{sec:app:positive_negative_mass}
One can perform the following unitary transformation to~\cref{eq:Ham_all_constants}, $\chi(n_1,n_2)\rightarrow (-1)^{n_2}\chi(n_1+1, n_2)$, with the only change being that $H_M \rightarrow -H_M$ (equivalent to $m\rightarrow-m)$. As a unitary rotation of the Hamiltonian does not change the spectrum, we can say that the ground state energy should be unchanged under taking $m \rightarrow -m$. Note that such a transformation relabels odd (even) sites into even (odd), and so it is non-trivial to interpret this in terms of continuum spinors like in the previous Section.

\section{Strong Coupling Perturbative Expansion} \label[app]{sec:app:strong_pert}
In the main text we presented a spin Hamiltonian that captures the behaviour of the SU(2) lattice gauge theory with staggered fermions. Originally formulated in~\cite{rouxinol2026neural}, this Hamiltonian arises from a perturbative expansion of the full Hamiltonian. However, we were unable to  reproduce the same result as~\cite{rouxinol2026neural} and so we present our calculation in detail here. The final result is the effective Hamiltonian shown in~\cref{eq:spin_Hamiltonian}.

We begin by stating the full Hamiltonian that we start with. We will use the exact form from~\cite{rouxinol2026neural} for consistency (it also has an easier sign structure to deal with), but it should be noted that both forms are physically equivalent and can be reached by a field redefinition of $\chi(n) \rightarrow (-1)^{n_1}(i)^{n_2\text{mod}2}\chi'(n)$. By and large, we will be closely following the derivation and notation from~\cite{rouxinol2026neural}, with the differences between the two calculations appearing in the second order term of the expansion. The form of the Hamiltonian from that work is given by
\begin{equation}
    \begin{split}
        H =& H_E + H_B + H_M + H_{GM};\\
        H_E =&\frac{g^2}{2}\sum_{\mu,a} E_{\mu,a}(\vec{n}) E_{\mu,a}(\vec{n}), \\
        H_B =&\frac{4}{g^2} \frac{1}{a_s^2} \sum_{\substack{\vec{n}\in\Lambda\\ \nu>\mu}} \left[1 - \frac{1}{2}\text{Tr} \mathcal{P}_{\mu,\nu}(\vec{n})\right],\\
        H_M = &m\sum_{\substack{\vec{n}\in\Lambda\\ \alpha=1,2}}(-1)^{\vec{n}}\chi^\dagger_{\alpha}(\vec{n})\chi_{\alpha}(\vec{n}),\\
        H_{GM} =&-\frac{it}{2a_s}\left(\sum_{\substack{\vec{n}\in\Lambda\\ \alpha,\beta=1,2\\\mu=0,1}}\chi^\dagger_{\alpha}(\vec{n})U_{\mu,\alpha, \beta}(\vec{n})\chi_{\beta}(\vec{n}+\hat{\mu})\eta(\vec{n})_{\mu} - \text{H.c.}\right).
    \end{split}
\label{eq:Ham_all_constants_patrick_form}
\end{equation}
The difference of the field redefinition thus only appears in the final term: the staggered sign is given by $\eta(\vec{n})_{1} = (-1)^{n_{1}}$ and $\eta(\vec{n})_{0} = 1$, and a free parameter $t$ is introduced. In the term $H_B$ there is a constant factor of $4 L^2/(g^2a_s^2)$ that we will ignore going forward. We will also, as in the main text, set $a_s=1$.

To study the limit where $g^2\gg m,t$, we will start by considering the unperturbed Hamiltonian to be the electric term, $H^{(0)} = H_E$. We will also consider only a single link, thus cleaning up the notation significantly. It will be convenient to use a basis of eigenstates of the electric term (see~\cite{Davoudi:2022xmb} for an introduction to treating Hamiltonian lattice gauge theories in this basis); we will represent the link variables in the fundamental representation of SU(2) using an angular momentum basis: for a single link we use $\ket{j, m_L, m_R}$. $j$ is the quantum number for the flux on the link related to the electric operator $E^2$ (where $E^2\ket{j, m_L, m_R} = j(j+1)\ket{j, m_L, m_R}$), and $m_L,m_R$ are the quantum numbers associated to the left (L) and right (R) ends of the link, eigenvalues of the $E^{(3)}_{L/R}$ operator (as we only deal with the Casimir operator $E^2$ in the rest of this work we have not introduced left and right electric field operators, but one can consider $E^{(3)}_{L/R}$ as the analogy of the $S^z$ operator in quantum mechanics, acting on either the left- or right-hand side of the link). The lowest energy link configuration for $H^{(0)}$ is thus $\ket{0,0,0}$ with energy $E^{(0)} = 0$. Under the same Hamiltonian, the two next lowest energy configurations are the colour singlets $\ket{0}_{\vec{n}}$ and $\ket{2}_{\vec{n}}$, \textit{i.e.} no fermions, or doubly occupied with fermions, for each site $\vec{n}$. The doubly occupied state can also be written as $\frac{1}{2}\varepsilon_{\gamma,\delta}\chi^\dagger_{\vec{n},\gamma}\chi^\dagger_{\vec{n},\delta}\ket{0}_{\vec{n}}$, where $\varepsilon_{\gamma,\delta}$ is the two-dimensional, anti-symmetric Levi-Civita symbol, with the convention that $\varepsilon_{1,2} = 1$. The full basis of a single link with two end-points is thus $\ket{j, m_L, m_R}\otimes\ket{a}_{\vec{n}}\otimes\ket{b}_{\vec{m}}$, where $a,b = 0, \alpha, 2$, with $\alpha$ denoting a one-fermion state in one of the two colours. From now on, the $\otimes$ will be implicit.

We then consider the first perturbation to this Hamiltonian. The perturbation will be the remaining terms in the Hamiltonian
\begin{equation}
    V = H_B + H_M + H_{GM},
\end{equation}
and we will also define the projector onto the degenerate ground states of $H^{(0)}$ as
\begin{equation}
    P = \ket{0,0,0}\bra{0,0,0} \Big(  \ket{0}_{\vec{n}}\bra{0}_{\vec{n}} + \ket{2}_{\vec{n}}\bra{2}_{\vec{n}} \Big) \Big( \ket{0}_{\vec{m}}\bra{0}_{\vec{m}} + \ket{2}_{\vec{m}}\bra{2}_{\vec{m}}
    \Big).
\end{equation}
The first order Hamiltonian, given by a Schrieffer-Wolff transformation~\cite{PhysRev.149.491}, is
\begin{equation}
    H^{(1)}_{\text{eff}} = PVP.
\end{equation}
$H_B$ and $H_{GM}$ do not contribute at this order as they project into an excited state of the link variables and fermions respectively, which has no overlap with the ground state projector. Thus what remains is $PH_MP$. The full projector is expanded to
\begin{equation}
    P =  -\ket{0,0,0}\bra{0,0,0} \Big(
          \ket{0}_{\vec{n}} \ket{0}_{\vec{m}} \bra{0}_{\vec{n}}\bra{0}_{\vec{m}}
        + \ket{2}_{\vec{n}} \ket{0}_{\vec{m}} \bra{2}_{\vec{n}}\bra{0}_{\vec{m}}
        + \ket{0}_{\vec{n}} \ket{2}_{\vec{m}} \bra{0}_{\vec{n}}\bra{2}_{\vec{m}}
        + \ket{2}_{\vec{n}} \ket{2}_{\vec{m}} \bra{2}_{\vec{n}}\bra{2}_{\vec{m}}
    \Big),
    \label{eq:app:full_projector}
\end{equation}
with the minus arising from reordering fermionic states. It helps to understand the action of $H_M$: destroy and then create a fermion on the same site. Therefore, there must already be a fermion on one of the sites for this to act and not annihilate the state. Thus the only non-zero terms come from 
\begin{equation}
    \ket{0,0,0}\bra{0,0,0} \Big(
        \ket{2}_{\vec{n}} \ket{0}_{\vec{m}} \bra{2}_{\vec{n}}\bra{0}_{\vec{m}}
        + \ket{0}_{\vec{n}} \ket{2}_{\vec{m}} \bra{0}_{\vec{n}}\bra{2}_{\vec{m}}
        + \ket{2}_{\vec{n}} \ket{2}_{\vec{m}} \bra{2}_{\vec{n}}\bra{2}_{\vec{m}}
    \Big).
\end{equation}
Thus the action of $H_M$ on $P$ is given by
\begin{equation}
\begin{split}
    H_M P &= -m\sum_{\substack{\vec{x}\in\vec{n}\vec{m}\\ \alpha=1,2}}(-1)^{\vec{x}}\chi^\dagger_{\alpha}(\vec{x})\chi_{\alpha}(\vec{x})\ket{0,0,0}\bra{0,0,0} \Big(
        \ket{2}_{\vec{n}} \ket{0}_{\vec{m}} \bra{2}_{\vec{n}}\bra{0}_{\vec{m}}
        + \ket{0}_{\vec{n}} \ket{2}_{\vec{m}} \bra{0}_{\vec{n}}\bra{2}_{\vec{m}}
        + \ket{2}_{\vec{n}} \ket{2}_{\vec{m}} \bra{2}_{\vec{n}}\bra{2}_{\vec{m}}
    \Big)\\
    &= -m (-1)^{\vec{n}}\chi^\dagger_{\alpha}(\vec{n})\chi_{\alpha}(\vec{n})\ket{0,0,0}\bra{0,0,0} \Big(
        \ket{2}_{\vec{n}} \ket{0}_{\vec{m}} \bra{2}_{\vec{n}}\bra{0}_{\vec{m}}
        + \ket{0}_{\vec{n}} \ket{2}_{\vec{m}} \bra{0}_{\vec{n}}\bra{2}_{\vec{m}}
        + \ket{2}_{\vec{n}} \ket{2}_{\vec{m}} \bra{2}_{\vec{n}}\bra{2}_{\vec{m}}
    \Big) \\
    &-m (-1)^{\vec{m}}\chi^\dagger_{\alpha}(\vec{m})\chi_{\alpha}(\vec{m})\ket{0,0,0}\bra{0,0,0} \Big(
        \ket{2}_{\vec{n}} \ket{0}_{\vec{m}} \bra{2}_{\vec{n}}\bra{0}_{\vec{m}}
        + \ket{0}_{\vec{n}} \ket{2}_{\vec{m}} \bra{0}_{\vec{n}}\bra{2}_{\vec{m}}
        + \ket{2}_{\vec{n}} \ket{2}_{\vec{m}} \bra{2}_{\vec{n}}\bra{2}_{\vec{m}}
    \Big) \\
\end{split}
\end{equation}
We will assume for now that site $\vec{n}$ is even (and thus site $\vec{m}$ is odd). Thus,
\begin{equation}
\begin{split}
    H_M P &=  -m \ket{0,0,0}\bra{0,0,0} \Big(
        \chi^\dagger_{\alpha}(\vec{n})\chi_{\alpha}(\vec{n})\ket{2}_{\vec{n}} \ket{0}_{\vec{m}} \bra{2}_{\vec{n}}\bra{0}_{\vec{m}}
        + \chi^\dagger_{\alpha}(\vec{n})\chi_{\alpha}(\vec{n})\ket{2}_{\vec{n}} \ket{2}_{\vec{m}} \bra{2}_{\vec{n}}\bra{2}_{\vec{m}}
    \Big) \\
    & +m \ket{0,0,0}\bra{0,0,0} \Big(
        \chi^\dagger_{\alpha}(\vec{m})\chi_{\alpha}(\vec{m})\ket{0}_{\vec{n}} \ket{2}_{\vec{m}} \bra{0}_{\vec{n}}\bra{2}_{\vec{m}}
        + \chi^\dagger_{\alpha}(\vec{m})\chi_{\alpha}(\vec{m})\ket{2}_{\vec{n}} \ket{2}_{\vec{m}} \bra{2}_{\vec{n}}\bra{2}_{\vec{m}}
    \Big) \\
    &=  -m \ket{0,0,0}\bra{0,0,0} \Big(
        2\ket{2}_{\vec{n}} \ket{0}_{\vec{m}} \bra{2}_{\vec{n}}\bra{0}_{\vec{m}}
        + 2\ket{2}_{\vec{n}} \ket{2}_{\vec{m}} \bra{2}_{\vec{n}}\bra{2}_{\vec{m}}
    \Big) \\
    & +m \ket{0,0,0}\bra{0,0,0} \Big(
        2\ket{0}_{\vec{n}} \ket{2}_{\vec{m}} \bra{0}_{\vec{n}}\bra{2}_{\vec{m}}
        + 2\ket{2}_{\vec{n}} \ket{2}_{\vec{m}} \bra{2}_{\vec{n}}\bra{2}_{\vec{m}}
    \Big) \\
    &=  -2m \ket{0,0,0}\bra{0,0,0} \Big(
        \ket{2}_{\vec{n}} \ket{0}_{\vec{m}} \bra{2}_{\vec{n}}\bra{0}_{\vec{m}}
        - \ket{0}_{\vec{n}} \ket{2}_{\vec{m}} \bra{0}_{\vec{n}}\bra{2}_{\vec{m}}
    \Big). \\
\end{split}
\end{equation}
Projecting again from the left contributes and overall minus sign, but leaves all else unchanged.

We can construct a two-particle, spin-$\frac{1}{2}$ basis for the two sites by mapping $\ket{0}\rightarrow \ket{\downarrow}; \ket{2}\rightarrow\ket{\uparrow}$ and assuming the order $\vec{n},\vec{m}$. In that basis we can write $H^{(1)}_{\text{eff}}$ as
\begin{equation}
    PH_MP
    = 2m\begin{pmatrix}
        \ket{\uparrow\uparrow} \\
        \ket{\uparrow\downarrow} \\ 
        \ket{\downarrow\uparrow} \\ 
        \ket{\downarrow\downarrow} 
    \end{pmatrix}
    \begin{pmatrix}
        0 & 0 & 0 & 0\\
        0 & 1 & 0 & 0\\
        0 & 0 & -1 & 0\\
        0 & 0 & 0 & 0\\
    \end{pmatrix} 
    \begin{pmatrix}
        \bra{\uparrow\uparrow} \\
        \bra{\uparrow\downarrow} \\ 
        \bra{\downarrow\uparrow} \\ 
        \bra{\downarrow\downarrow} 
    \end{pmatrix}
        = m\begin{pmatrix}
        \ket{\uparrow\uparrow} \\
        \ket{\uparrow\downarrow} \\ 
        \ket{\downarrow\uparrow} \\ 
        \ket{\downarrow\downarrow} 
    \end{pmatrix}
\left( \sigma^z_{\vec{n}}\mathbb{I} - \mathbb{I}\sigma^z_{\vec{m}} \right)
    \begin{pmatrix}
        \bra{\uparrow\uparrow} \\
        \bra{\uparrow\downarrow} \\ 
        \bra{\downarrow\uparrow} \\ 
        \bra{\downarrow\downarrow} 
    \end{pmatrix}
     = \begin{pmatrix}
        \ket{\uparrow\uparrow} \\
        \ket{\uparrow\downarrow} \\ 
        \ket{\downarrow\uparrow} \\ 
        \ket{\downarrow\downarrow} 
    \end{pmatrix}
     m\sum_{\vec{n}}(-1)^{\vec{n}}\sigma^z_{\vec{n}}
    \begin{pmatrix}
        \bra{\uparrow\uparrow} \\
        \bra{\uparrow\downarrow} \\ 
        \bra{\downarrow\uparrow} \\ 
        \bra{\downarrow\downarrow}
    \end{pmatrix}.
\end{equation}
Here $\sigma^z$ is the Pauli-z operator. Had we assumed that $\vec{n}$ was odd then this would have been reconciled in this final step, leaving the same result. As the lattice has an even number of sites, we are free to introduce a $1$ inside the bracket as this will sum to 0, leaving the system unchanged but matching Ref.\cite{rouxinol2026neural}:
\begin{equation}
    H^{(1)}_{\text{eff}} = m\sum_{\vec{n}}(-1)^{\vec{n}}(1+\sigma^z_{\vec{n}}).
    \label{eq:app:first_order_pert}
\end{equation}

Now we turn to the second order in perturbation theory. The appropriate Schrieffer-Wolff projection for this order is
\begin{equation}
    H^{(2)}_{\text{eff}} = -P V \frac{(1-P)}{H^{(0)} - E^{(0)}}V P.
\end{equation}
Once again we can identify one dominant term in $V$, this time $H_{GM}$; $H_BH_{GM}$ and $H_{GM}H_B$ terms excite the link and thus have no overlap with the left-hand projector $P$, and $H_BH_B$ comes with a prefactor $g^{-6}$ and is thus heavily suppressed (2 negative powers from each $H_B$, and 2 more from the $H^{(0)}$ in the denominator). This is a slight difference with~\cite{rouxinol2026neural} but inconsequential as both works deem the only relevant term to be $V=H_{GM}$.

We have already established that $E^{(0)}=0$ and so this can be dropped. $H^{(0)}$ acts once we have already applied the excitation from $H_{GM}$, and so we will start with finding $H_{GM}P$. Note that as there are always two powers of $H_{GM}$ in the final expression for $H^{(2)}_{\text{eff}}$, the staggered sign structure always reduces simply to +1, and so we will drop this going forward. To work towards finding $H_{GM}P$ let us establish a shorthand
\begin{equation}
    H_{GM} = \frac{-it}{2}\left( A - A^\dagger \right),
\end{equation}
where 
\begin{equation}
    A = \chi^\dagger_{\vec{n},\alpha}U^{\alpha, \beta}_{\vec{n},\mu} \chi_{\vec{n}+\mu, \beta}.
\end{equation}
We have raised the colour indices here and going forward to keep notation compact. Thus 
\begin{equation}
    A^\dagger = \left(\chi^\dagger_{\vec{n},\alpha}U^{\alpha, \beta}_{\vec{n},\mu} \chi_{\vec{n}+\mu, \beta}\right)^\dagger = \chi^\dagger_{\vec{n}+\mu, \beta}\left(U^{\alpha, \beta}_{\vec{n},\mu}\right)^\dagger\chi_{\vec{n},\alpha} .
\end{equation}
But as we index the $\alpha,\beta^\text{th}$ element \textit{before} we take the dagger, this means that really we are daggering a number, not a matrix, so we just need the complex conjugate and we do not need to swap the indices. Thus
\begin{equation}
    A^\dagger =  \chi^\dagger_{\vec{n}+\mu, \beta}U^{*,\alpha, \beta}_{\vec{n},\mu}\chi_{\vec{n},\alpha}.
\end{equation}
Again for compactness, we identify $\vec{n} + \mu \rightarrow \vec{m}$.

Let's start by finding out which projectors have non-zero overlap with $A$ or $A^\dagger$. In full, the projector is again given by~\cref{eq:app:full_projector}. Where we will again be interested in which terms survive interaction with $A$ and $A^\dagger$. $A$ moves a fermion from site $\vec{m}$ to $\vec{n}$, therefore, $\vec{m}$ must be doubly occupied and $\vec{n}$ empty (\textit{doubly occupied} as no singularly occupied fermionic states exist in the projector). Therefore the only non-zero term is 
\begin{equation}
    A \ket{0}_{\vec{n}} \ket{2}_{\vec{m}} \bra{0}_{\vec{n}}\bra{2}_{\vec{m}}     \ket{0,0,0}\bra{0,0,0} \neq 0.
\end{equation}
Likewise, $A^\dagger$ moves a fermion from $\vec{n}$ to $\vec{m}$, requiring a full site $\vec{n}$ and an empty $\vec{m}$. Thus the only non-zero term is
\begin{equation}
    A^\dagger \ket{2}_{\vec{n}} \ket{0}_{\vec{m}} \bra{2}_{\vec{n}}\bra{0}_{\vec{m}}\ket{0,0,0}\bra{0,0,0} \neq 0.
\end{equation}
To see what happens when $A,A^\dagger$ act from the right, we will use $\bra{Y}X = (X^\dagger\ket{Y})^\dagger$. So, to establish which of the following are non-zero:
\begin{equation*}
\begin{split}
    &\ket{0}_{\vec{n}} \ket{0}_{\vec{m}} \bra{0}_{\vec{n}}\bra{0}_{\vec{m}}A\\
    &\ket{2}_{\vec{n}} \ket{0}_{\vec{m}} \bra{2}_{\vec{n}}\bra{0}_{\vec{m}}A\\
    &\ket{0}_{\vec{n}} \ket{2}_{\vec{m}} \bra{0}_{\vec{n}}\bra{2}_{\vec{m}}A\\
    &\ket{2}_{\vec{n}} \ket{2}_{\vec{m}} \bra{2}_{\vec{n}}\bra{2}_{\vec{m}}A,\\
\end{split}
\end{equation*}
we really need  to focus on 
\begin{equation*}
\begin{split}
    &\ket{0}_{\vec{n}} \ket{0}_{\vec{m}} \left(A^\dagger\ket{0}_{\vec{n}}\ket{0}_{\vec{m}}\right)^\dagger\\
    &\ket{2}_{\vec{n}} \ket{0}_{\vec{m}} \left(A^\dagger\ket{2}_{\vec{n}}\ket{0}_{\vec{m}}\right)^\dagger\\
    &\ket{0}_{\vec{n}} \ket{2}_{\vec{m}} \left(A^\dagger\ket{0}_{\vec{n}}\ket{2}_{\vec{m}}\right)^\dagger\\
    &\ket{2}_{\vec{n}} \ket{2}_{\vec{m}} \left(A^\dagger\ket{2}_{\vec{n}}\ket{2}_{\vec{m}}\right)^\dagger,\\
\end{split}
\end{equation*}
and thus, from the previous analysis, we know the only non-zero term is the second one. Thus, when $A$ acts on the right, the only non-zero term is
\begin{equation}
    \ket{0,0,0}\bra{0,0,0} \;\ket{2}_{\vec{n}} \ket{0}_{\vec{m}} \bra{2}_{\vec{n}}\bra{0}_{\vec{m}}A \neq 0.
\end{equation}
Likewise, we can establish that, for $A^\dagger$ acting from the right, the only non-zero term is
\begin{equation}
    \ket{0,0,0}\bra{0,0,0} \;\ket{0}_{\vec{n}} \ket{2}_{\vec{m}} \bra{0}_{\vec{n}}\bra{2}_{\vec{m}}A^\dagger \neq 0.
\end{equation}
To summarise:
\begin{equation}
    \begin{split}
        &PA = \ket{0,0,0}\bra{0,0,0} \;\ket{2}_{\vec{n}} \ket{0}_{\vec{m}} \bra{2}_{\vec{n}}\bra{0}_{\vec{m}}A \\
        &PA^\dagger = \ket{0,0,0}\bra{0,0,0} \;\ket{0}_{\vec{n}} \ket{2}_{\vec{m}} \bra{0}_{\vec{n}}\bra{2}_{\vec{m}}A^\dagger \\
        &AP =A \ket{0}_{\vec{n}} \ket{2}_{\vec{m}} \bra{0}_{\vec{n}}\bra{2}_{\vec{m}}     \ket{0,0,0}\bra{0,0,0} \\
        &A^\dagger P =  A^\dagger \ket{2}_{\vec{n}} \ket{0}_{\vec{m}} \bra{2}_{\vec{n}}\bra{0}_{\vec{m}}\ket{0,0,0}\bra{0,0,0} .
    \end{split}
\label{eq:app:collection_of_PlAs}
\end{equation}

It will prove prudent to simplify both $A \ket{0}_{\vec{n}} \ket{2}_{\vec{m}}\ket{0,0,0}$ and $A^\dagger \ket{2}_{\vec{n}} \ket{0}_{\vec{m}} \ket{0,0,0}$. For the former:
\begin{equation}
\begin{split}
    A\ket{0,0,0}\ket{0}_{\vec{n}}\ket{2}_{\vec{m}} &= A\ket{0,0,0}\ket{0}_{\vec{n}}\frac{1}{2}\epsilon_{\gamma,\delta}\chi^\dagger_{\vec{m},\gamma}\chi^\dagger_{\vec{m},\delta}\ket{0}_{\vec{m}} \\
    &=\chi^\dagger_{\vec{n},\alpha}U^{\alpha, \beta}_{\vec{n},\mu} \chi_{\vec{m}, \beta}\ket{0,0,0}\ket{0}_{\vec{n}}\frac{1}{2}\epsilon_{\gamma,\delta}\chi^\dagger_{\vec{m},\gamma}\chi^\dagger_{\vec{m},\delta}\ket{0}_{\vec{m}} \\
    &=\frac{1}{2}\epsilon_{\gamma,\delta}\chi^\dagger_{\vec{n},\alpha}U^{\alpha, \beta}_{\vec{n},\mu} \chi_{\vec{m}, \beta}\chi^\dagger_{\vec{m},\gamma}\chi^\dagger_{\vec{m},\delta}\ket{0,0,0}\ket{0}_{\vec{n}}\ket{0}_{\vec{m}} \\
    &=\frac{1}{2}\epsilon_{\gamma,\delta}\chi^\dagger_{\vec{n},\alpha}U^{\alpha, \beta}_{\vec{n},\mu} \left( \delta_{\gamma,\beta}-\chi^\dagger_{\vec{m},\gamma}\chi_{\vec{m}, \beta}\right)\chi^\dagger_{\vec{m},\delta}\ket{0,0,0}\ket{0}_{\vec{n}}\ket{0}_{\vec{m}} \\    
    &=\frac{1}{2}\epsilon_{\gamma,\delta}\left(\chi^\dagger_{\vec{n},\alpha}U^{\alpha, \gamma}_{\vec{n},\mu}\chi^\dagger_{\vec{m},\delta} - \chi^\dagger_{\vec{n},\alpha}U^{\alpha, \beta}_{\vec{n},\mu} \chi^\dagger_{\vec{m},\gamma}\chi_{\vec{m}, \beta}\chi^\dagger_{\vec{m},\delta}\right)\ket{0,0,0}\ket{0}_{\vec{n}}\ket{0}_{\vec{m}} \\   
    &=\frac{1}{2}\epsilon_{\gamma,\delta}\left(\chi^\dagger_{\vec{n},\alpha}U^{\alpha, \gamma}_{\vec{n},\mu}\chi^\dagger_{\vec{m},\delta} - \chi^\dagger_{\vec{n},\alpha}U^{\alpha, \beta}_{\vec{n},\mu} \chi^\dagger_{\vec{m},\gamma}\delta_{\beta,\delta}\right)\ket{0,0,0}\ket{0}_{\vec{n}}\ket{0}_{\vec{m}} \\   
    &=\frac{1}{2}\epsilon_{\gamma,\delta}\left(\chi^\dagger_{\vec{n},\alpha}U^{\alpha, \gamma}_{\vec{n},\mu}\chi^\dagger_{\vec{m},\delta} - \chi^\dagger_{\vec{n},\alpha}U^{\alpha, \delta}_{\vec{n},\mu} \chi^\dagger_{\vec{m},\gamma}\right)\ket{0,0,0}\ket{0}_{\vec{n}}\ket{0}_{\vec{m}}, \\   
\end{split}
\end{equation}
where we have used $\{\chi^\dagger_{\vec{m},\gamma},\chi^\dagger_{\vec{m},\beta}\} = \delta_{\gamma,\beta}$ and $\chi_{\vec{m}, \beta}\chi^\dagger_{\vec{m},\delta}\ket{0}_{\vec{m}} = \delta_{\delta,\beta}\ket{0}_{\vec{m}}$. We can also compute the action of $U$ on $\ket{0,0,0}$ using, for example, Eq.~(27) in~\cite{Davoudi:2022xmb}. Therefore, the simplification continues as follows
\begin{equation}
\begin{split}
    A\ket{0,0,0}\ket{0}_{\vec{n}}\ket{2}_{\vec{m}} &= \frac{1}{2}\epsilon_{\gamma,\delta}\left(\chi^\dagger_{\vec{n},\alpha}U^{\alpha, \gamma}_{\vec{n},\mu}\chi^\dagger_{\vec{m},\delta} - \chi^\dagger_{\vec{n},\alpha}U^{\alpha, \delta}_{\vec{n},\mu} \chi^\dagger_{\vec{m},\gamma}\right)\ket{0,0,0}\ket{0}_{\vec{n}}\ket{0}_{\vec{m}} \\   
    &=\frac{1}{2}\left(\epsilon_{\gamma,\delta}\frac{1}{\sqrt{2}}\ket{\frac{1}{2},\alpha, \gamma}\ket{\alpha}_{\vec{n}}\ket{\delta}_{\vec{m}} - \epsilon_{\gamma,\delta}\frac{1}{\sqrt{2}}\ket{\frac{1}{2},\alpha, \delta}\ket{\alpha}_{\vec{n}}\ket{\gamma}_{\vec{m}}\right)\\
    &=\frac{1}{2}\left(\epsilon_{\gamma,\delta}\frac{1}{\sqrt{2}}\ket{\frac{1}{2},\alpha, \gamma}\ket{\alpha}_{\vec{n}}\ket{\delta}_{\vec{m}} + \epsilon_{\delta,\gamma}\frac{1}{\sqrt{2}}\ket{\frac{1}{2},\alpha, \delta}\ket{\alpha}_{\vec{n}}\ket{\gamma}_{\vec{m}}\right)\\
    &=\frac{1}{2}\left(\epsilon_{\gamma,\delta}\frac{1}{\sqrt{2}}\ket{\frac{1}{2},\alpha, \gamma}\ket{\alpha}_{\vec{n}}\ket{\delta}_{\vec{m}} + \epsilon_{\gamma,\delta}\frac{1}{\sqrt{2}}\ket{\frac{1}{2},\alpha, \gamma}\ket{\alpha}_{\vec{n}}\ket{\delta}_{\vec{m}}\right)\\
    &=\frac{1}{\sqrt{2}}\epsilon_{\gamma,\delta}\ket{\frac{1}{2},\alpha, \gamma}\ket{\alpha}_{\vec{n}}\ket{\delta}_{\vec{m}} \\
    &=: \ket{\mathbb{A}},\\
\end{split}
\end{equation}
where first we used $\epsilon_{\gamma,\delta}=-\epsilon_{\delta,\gamma}$ and then we interchanged $\gamma$ with $\delta$ in the second term.

Now focus on $A^\dagger \ket{2}_{\vec{n}} \ket{0}_{\vec{m}} \ket{0,0,0}$:
\begin{equation}
    \begin{split}
        A^\dagger \ket{2}_{\vec{n}} \ket{0}_{\vec{m}} \ket{0,0,0} & = A^\dagger \frac{1}{2}\epsilon_{\gamma,\delta}\chi^\dagger_{\vec{n},\gamma}\chi^\dagger_{\vec{n},\delta} \ket{0}_{\vec{n}} \ket{0}_{\vec{m}} \ket{0,0,0} \\
        &= \frac{1}{2}\epsilon_{\gamma,\delta}\chi^\dagger_{\vec{m}, \beta}U^{*,\alpha, \beta}_{\vec{n},\mu}\chi_{\vec{n},\alpha}\chi^\dagger_{\vec{n},\gamma}\chi^\dagger_{\vec{n},\delta} \ket{0}_{\vec{n}} \ket{0}_{\vec{m}} \ket{0,0,0} \\
        &= \frac{1}{2}\epsilon_{\gamma,\delta}\chi^\dagger_{\vec{m}, \beta}U^{*,\alpha, \beta}_{\vec{n},\mu}\left(\delta_{\alpha, \gamma}- \chi^\dagger_{\vec{n},\gamma}\chi_{\vec{n},\alpha}\right)\chi^\dagger_{\vec{n},\delta} \ket{0}_{\vec{n}} \ket{0}_{\vec{m}} \ket{0,0,0}\\
        &= \frac{1}{2}\epsilon_{\gamma,\delta}\chi^\dagger_{\vec{m}, \beta}U^{*,\gamma, \beta}_{\vec{n},\mu}\chi^\dagger_{\vec{n},\delta} \ket{0}_{\vec{n}} \ket{0}_{\vec{m}} \ket{0,0,0}-\frac{1}{2}\epsilon_{\gamma,\delta}\chi^\dagger_{\vec{m}, \beta}U^{*,\alpha, \beta}_{\vec{n},\mu}\chi^\dagger_{\vec{n},\gamma}\chi_{\vec{n},\alpha}\chi^\dagger_{\vec{n},\delta} \ket{0}_{\vec{n}} \ket{0}_{\vec{m}} \ket{0,0,0}\\
        &= \frac{1}{2}\epsilon_{\gamma,\delta}\chi^\dagger_{\vec{m}, \beta}U^{*,\gamma, \beta}_{\vec{n},\mu}\chi^\dagger_{\vec{n},\delta} \ket{0}_{\vec{n}} \ket{0}_{\vec{m}} \ket{0,0,0}-\frac{1}{2}\epsilon_{\gamma,\delta}\chi^\dagger_{\vec{m}, \beta}U^{*,\alpha, \beta}_{\vec{n},\mu}\chi^\dagger_{\vec{n},\gamma}\delta_{\alpha,\delta}\ket{0}_{\vec{n}} \ket{0}_{\vec{m}} \ket{0,0,0}\\
        &= \frac{1}{2}\epsilon_{\gamma,\delta}\chi^\dagger_{\vec{m}, \beta}U^{*,\gamma, \beta}_{\vec{n},\mu}\chi^\dagger_{\vec{n},\delta} \ket{0}_{\vec{n}} \ket{0}_{\vec{m}} \ket{0,0,0}-\frac{1}{2}\epsilon_{\gamma,\delta}\chi^\dagger_{\vec{m}, \beta}U^{*,\delta, \beta}_{\vec{n},\mu}\chi^\dagger_{\vec{n},\gamma}\ket{0}_{\vec{n}} \ket{0}_{\vec{m}} \ket{0,0,0}.\\
    \end{split}
\end{equation}
The complex conjugate of an element of an SU(2) matrix can be related to an element in the non-conjugated matrix through $U^{*,\alpha,\beta} = \epsilon_{\alpha, \alpha'}\epsilon_{\beta,\beta'}U^{\alpha',\beta'}$. Thus we can continue with
\begin{equation}
    \begin{split}
        A^\dagger \ket{2}_{\vec{n}} \ket{0}_{\vec{m}} \ket{0,0,0} & =  \frac{1}{2}\epsilon_{\gamma,\delta}\chi^\dagger_{\vec{m}, \beta}U^{*,\gamma, \beta}_{\vec{n},\mu}\chi^\dagger_{\vec{n},\delta} \ket{0}_{\vec{n}} \ket{0}_{\vec{m}} \ket{0,0,0}-\frac{1}{2}\epsilon_{\gamma,\delta}\chi^\dagger_{\vec{m}, \beta}U^{*,\delta, \beta}_{\vec{n},\mu}\chi^\dagger_{\vec{n},\gamma}\ket{0}_{\vec{n}} \ket{0}_{\vec{m}} \ket{0,0,0}\\
         &=\frac{1}{2}\epsilon_{\gamma,\delta}\chi^\dagger_{\vec{m}, \beta}\epsilon_{\gamma,\gamma'}\epsilon_{\beta,\beta'}U^{\gamma', \beta'}_{\vec{n},\mu}\chi^\dagger_{\vec{n},\delta} \ket{0}_{\vec{n}} \ket{0}_{\vec{m}} \ket{0,0,0}-\frac{1}{2}\epsilon_{\gamma,\delta}\chi^\dagger_{\vec{m}, \beta}\epsilon_{\delta,\delta'}\epsilon_{\beta,\beta'}U^{\delta', \beta'}_{\vec{n},\mu}\chi^\dagger_{\vec{n},\gamma}\ket{0}_{\vec{n}} \ket{0}_{\vec{m}} \ket{0,0,0}\\
         &=-\frac{1}{2}\epsilon_{\gamma,\delta}\epsilon_{\gamma,\gamma'}\epsilon_{\beta,\beta'}U^{\gamma', \beta'}_{\vec{n},\mu}\chi^\dagger_{\vec{n},\delta} \ket{0}_{\vec{n}} \chi^\dagger_{\vec{m}, \beta}\ket{0}_{\vec{m}} \ket{0,0,0}+\frac{1}{2}\epsilon_{\gamma,\delta}\epsilon_{\delta,\delta'}\epsilon_{\beta,\beta'}U^{\delta', \beta'}_{\vec{n},\mu}\chi^\dagger_{\vec{n},\gamma}\ket{0}_{\vec{n}} \chi^\dagger_{\vec{m}, \beta}\ket{0}_{\vec{m}} \ket{0,0,0}\\
         &=-\frac{1}{2}\epsilon_{\gamma,\delta}\epsilon_{\gamma,\gamma'}\epsilon_{\beta,\beta'} \ket{\delta}_{\vec{n}} \ket{\beta}_{\vec{m}} \frac{1}{\sqrt{2}}\ket{\frac{1}{2},\gamma',\beta'}+\frac{1}{2}\epsilon_{\gamma,\delta}\epsilon_{\delta,\delta'}\epsilon_{\beta,\beta'}\ket{\gamma}_{\vec{n}} \ket{\beta}_{\vec{m}} \frac{1}{\sqrt{2}}\ket{\frac{1}{2},\delta',\beta'}\\
         &=-\frac{1}{2}\delta_{\gamma',\delta}\epsilon_{\beta,\beta'} \ket{\delta}_{\vec{n}} \ket{\beta}_{\vec{m}} \frac{1}{\sqrt{2}}\ket{\frac{1}{2},\gamma',\beta'}-\frac{1}{2}\epsilon_{\delta,\gamma}\epsilon_{\delta,\delta'}\epsilon_{\beta,\beta'}\ket{\gamma}_{\vec{n}} \ket{\beta}_{\vec{m}} \frac{1}{\sqrt{2}}\ket{\frac{1}{2},\delta',\beta'}\\
         &=-\frac{1}{2}\delta_{\gamma',\delta}\epsilon_{\beta,\beta'} \ket{\delta}_{\vec{n}} \ket{\beta}_{\vec{m}} \frac{1}{\sqrt{2}}\ket{\frac{1}{2},\gamma',\beta'}-\frac{1}{2}\delta_{\gamma,\delta'}\epsilon_{\beta,\beta'}\ket{\gamma}_{\vec{n}} \ket{\beta}_{\vec{m}} \frac{1}{\sqrt{2}}\ket{\frac{1}{2},\delta',\beta'}\\
         &=-\frac{1}{2}\epsilon_{\beta,\beta'} \ket{\delta}_{\vec{n}} \ket{\beta}_{\vec{m}} \frac{1}{\sqrt{2}}\ket{\frac{1}{2},\delta,\beta'}-\frac{1}{2}\epsilon_{\beta,\beta'}\ket{\gamma}_{\vec{n}} \ket{\beta}_{\vec{m}} \frac{1}{\sqrt{2}}\ket{\frac{1}{2},\gamma,\beta'}\\
         &=-\frac{1}{2}\epsilon_{\beta,\beta'} \ket{\delta}_{\vec{n}} \ket{\beta}_{\vec{m}} \frac{1}{\sqrt{2}}\ket{\frac{1}{2},\delta,\beta'}-\frac{1}{2}\epsilon_{\beta,\beta'}\ket{\delta}_{\vec{n}} \ket{\beta}_{\vec{m}} \frac{1}{\sqrt{2}}\ket{\frac{1}{2},\delta,\beta'}\\
         &=-\epsilon_{\beta,\beta'} \ket{\delta}_{\vec{n}} \ket{\beta}_{\vec{m}} \frac{1}{\sqrt{2}}\ket{\frac{1}{2},\delta,\beta'}\\
         &=-\epsilon_{\delta,\gamma} \ket{\alpha}_{\vec{n}} \ket{\delta}_{\vec{m}} \frac{1}{\sqrt{2}}\ket{\frac{1}{2},\alpha,\gamma}\\
         &=\epsilon_{\gamma,\delta} \ket{\alpha}_{\vec{n}} \ket{\delta}_{\vec{m}} \frac{1}{\sqrt{2}}\ket{\frac{1}{2},\alpha,\gamma}\\
         &=\ket{\mathbb{A}}.
    \end{split}
\end{equation}
Here, we have used $\{\chi^\dagger_{\vec{m}},\chi^\dagger_{\vec{n}}\}=0$ to move the creation operator for site $\vec{m}$ past those for site $\vec{n}$, and at the end we have relabelled $\beta\rightarrow\delta, \delta\rightarrow\alpha, \beta'\rightarrow\gamma$. 

We can soon bring these together to the final form, but first we must address the middle term: $\dfrac{(1-P)}{H^{(0)}}$. The numerator is the projector to the subspace not spanned by the ground state, thus after the application of $H_{GM}P$ we are already in this space; alternatively, $(1-P)H_{GM} P = H_{GM}P - P H_{GM} P = H_{GM} P$. Consequently the numerator can be replaced by the identity. For the denominator, after the application of $H_{GM}P$ there is one unit of electric flux in the resulting states ($\ket{\mathbb{A}}$). Therefore, $H^{(0)}\ket{\dfrac{1}{2}, \alpha, \beta}  = \dfrac{g^2}{2} E^2 \ket{\dfrac{1}{2}, \alpha, \beta} = \dfrac{g^2}{2} \dfrac{3}{4}\ket{\dfrac{1}{2}, \alpha, \beta}$, and so $\dfrac{1}{H^{(0)}}$ contributes a factor of $\dfrac{8}{3g^2}$. This leads to
\begin{equation}
    H^{(2)}_{\text{eff}} = \frac{-8}{3g^2}P H_{GM} H_{GM} P.
    \label{eq:app:H_eff_2_ito_Pl_H}
\end{equation}

To continue to work towards a simpler form of $H_{\text{eff}}^{(2)}$ we will introduce the shorthand $\ket{\vartheta_{02}} = \ket{0}_{\vec{n}} \ket{2}_{\vec{m}}\ket{0,0,0}$ and $\ket{\vartheta_{20}} = \ket{2}_{\vec{n}} \ket{0}_{\vec{m}}\ket{0,0,0}$. Thus, by combining~\cref{eq:app:H_eff_2_ito_Pl_H} with~\cref{eq:app:collection_of_PlAs} we have
\begin{equation}
\begin{split}
    H_{\text{eff}}^{(2)} &= \frac{8}{3g^2}\frac{t^2}{4}\left[\left( PA - PA^\dagger \right) \left(AP - A^\dagger P\right)\right]\\
    &= \frac{8}{3g^2}\frac{t^2}{4}\left[\left( \ket{\vartheta_{20}}\bra{\vartheta_{20}}A - \ket{\vartheta_{02}}\bra{\vartheta_{02}}A^\dagger \right) \left( A\ket{\vartheta_{02}}\bra{\vartheta_{02}} - A^\dagger\ket{\vartheta_{20}}\bra{\vartheta_{20}} \right)\right]\\
    &= \frac{8}{3g^2}\frac{t^2}{4}\left[\left( \ket{\vartheta_{20}}\left(A^\dagger\ket{\vartheta_{20}}\right)^\dagger - \ket{\vartheta_{02}}\left(A\ket{\vartheta_{02}}\right)^\dagger \right) \left( A\ket{\vartheta_{02}}\bra{\vartheta_{02}} - A^\dagger\ket{\vartheta_{20}}\bra{\vartheta_{20}} \right)\right]\\
    &= \frac{8}{3g^2}\frac{t^2}{4}\left[\bigg(\ket{\vartheta_{20}}\left(\ket{\mathbb{A}}\right)^\dagger - \ket{\vartheta_{02}}\left(\ket{\mathbb{A}}\right)^\dagger \bigg) \bigg( \ket{\mathbb{A}}\bra{\vartheta_{02}} - \ket{\mathbb{A}}\bra{\vartheta_{20}} \bigg)\right]\\
    &= \frac{8}{3g^2}\frac{t^2}{4}\left[\left( \ket{\vartheta_{20}}\bra{\mathbb{A}} - \ket{\vartheta_{02}}\bra{\mathbb{A}} \right) \left( \ket{\mathbb{A}}\bra{\vartheta_{02}} - \ket{\mathbb{A}}\bra{\vartheta_{20}} \right)\right]\\
    &= \frac{8}{3g^2}\frac{t^2}{4}\left[
    \ket{\vartheta_{20}}\bra{\mathbb{A}}\ket{\mathbb{A}}\bra{\vartheta_{02}} - 
    \ket{\vartheta_{20}}\bra{\mathbb{A}}\ket{\mathbb{A}}\bra{\vartheta_{20}} - 
    \ket{\vartheta_{02}}\bra{\mathbb{A}}\ket{\mathbb{A}}\bra{\vartheta_{02}} +
    \ket{\vartheta_{02}}\bra{\mathbb{A}}\ket{\mathbb{A}}\bra{\vartheta_{20}}
    \right].\\
\end{split}
\end{equation}
Clearly, then, we should compute $\braket{\mathbb{A}}$. It will now serve us to established that as our fermionic states, \textit{i.e.} $\ket{0}_{\vec{n}}$ and gauge field states, \textit{i.e.} $\ket{\frac{1}{2},\alpha,\gamma}$ are orthonormal, this means that $\bra{\alpha'}\ket{\alpha} = \delta_{\alpha', \alpha}$ and $\bra{\frac{1}{2},\alpha',\gamma'}\ket{\frac{1}{2},\alpha,\gamma} = \delta_{\alpha, \alpha'}\delta_{\gamma,\gamma'}$. Thus,
\begin{equation}
\begin{split}
    \braket{\mathbb{A}} &= \frac{1}{2}\epsilon_{\gamma',\delta'}\epsilon_{\gamma,\delta}  \bra{\alpha'}\ket{\alpha}_{\vec{n}} \bra{\delta'} \ket{\delta}_{\vec{m}}\bra{\frac{1}{2},\alpha',\gamma'}\ket{\frac{1}{2},\alpha,\gamma}\\
    &= \frac{1}{2}\epsilon_{\gamma',\delta'}\epsilon_{\gamma,\delta}  \delta_{\alpha',\alpha}\delta_{\delta',\delta}\delta_{\alpha',\alpha}\delta_{\gamma',\gamma},
\end{split}
\end{equation}
which is non-zero if and only if $\alpha=\alpha', \delta=\delta',\gamma=\gamma'$. Leaving
\begin{equation}
\begin{split}
    \braket{\mathbb{A}} &= \frac{1}{2}\epsilon_{\gamma,\delta}\epsilon_{\gamma,\delta}   \delta_{\alpha,\alpha}\delta_{\delta,\delta}\delta_{\alpha,\alpha}\delta_{\gamma,\gamma},\\
    &= \frac{1}{2}\delta_{\delta,\delta}\delta_{\alpha,\alpha}\delta_{\delta,\delta}\delta_{\alpha,\alpha},\\
    &= \frac{1}{2}\sum_{\alpha=1,2}\delta_{\alpha,\alpha}^2\sum_{\delta=1,2}\delta_{\delta,\delta}^2,\\
    &=2.
\end{split}
\end{equation}
This turns the effective Hamiltonian into 
\begin{equation}
\begin{split}
    H_{\text{eff}}^{(2)} &= \frac{4t^2}{3g^2}\left[
    \ket{\vartheta_{20}}\bra{\vartheta_{02}} - 
    \ket{\vartheta_{20}}\bra{\vartheta_{20}} - 
    \ket{\vartheta_{02}}\bra{\vartheta_{02}} +
    \ket{\vartheta_{02}}\bra{\vartheta_{20}}
    \right].\\
\end{split}
\end{equation}
To map this to a spin Hamiltonian, we can start by writing a vector of the state of the two sites, $\vec{n},\vec{m}$, as 
\begin{equation}
    \begin{pmatrix}
        \ket{00} \\ \ket{02} \\ \ket{20} \\ \ket{22}
    \end{pmatrix},
\end{equation}
we can then write $H_{\text{eff}}^{(2)}$ as 
\begin{equation}
    H_{\text{eff}}^{(2)} = \begin{pmatrix}
        \ket{00} \\ \ket{02} \\ \ket{20} \\ \ket{22}
    \end{pmatrix}
    \begin{pmatrix}
        0 & 0 & 0 & 0\\
        0 & -1 & 1 & 0\\
        0 & 1 & -1 & 0\\
        0 & 0 & 0 & 0\\
    \end{pmatrix} 
    \begin{pmatrix}
        \bra{00} \\ \bra{02} \\ \bra{20} \\ \bra{22}
    \end{pmatrix}.
\end{equation}
This central matrix can be expressed in terms of the Kronecker product of Pauli matrices. Namely
\begin{equation}
    \begin{pmatrix}
        0 & 0 & 0 & 0\\
        0 & -1 & 1 & 0\\
        0 & 1 & -1 & 0\\
        0 & 0 & 0 & 0\\
    \end{pmatrix} = \frac{1}{2} \left(\sigma^x\otimes\sigma^x + \sigma^y\otimes\sigma^y + \sigma^z\otimes\sigma^z - \mathbb{I}\otimes \mathbb{I}\right).
\end{equation}
Thus, the second order contribution to the effective Hamiltonian is
\begin{equation}
    H_{\text{eff}}^{(2)} = \frac{2t^2}{3g^2} \left( \vec{\sigma}_{\vec{n}} \cdot\vec{\sigma}_{\vec{n}+\mu} - \mathbb{I}_4\right). 
    \label{eq:app:second_order_pert}
\end{equation}
It is in this term that we deviate from~\cite{rouxinol2026neural}.

Combining~\cref{eq:app:first_order_pert} with~\cref{eq:app:second_order_pert} yields the effective Hamiltonian reported in~\cref{eq:spin_Hamiltonian}. 

As for the order at which corrections arrive, to second order in Schrieffer-Wolff there is an $\mathcal{O}(g^{-6})$ contribution from $P H_B \frac{(1-P)}{H_0-E_0} H_B P$, but one should expect a non-zero contribution at third order from $P H_{GM} \frac{(1-P)}{H_0-E_0} H_M \frac{(1-P)}{H_0-E_0} H_{GM}P$ (as $P H_{GM} \frac{(1-P)}{H_0-E_0} H_{GM}P$ is non-zero and $H_M$ acts fairly trivially in this occupation basis) appearing with corrections $\mathcal{O}(mt^2g^{-4})$.

\section{Supplementary Data to the Main Text}\label[app]{sec:app:data_in_tables}
In~\cref{sec:all_benchmarks} we presented comparisons between our variational ground states and two kinds of benchmark: analytically solvable, purely fermionic Hamiltonians in~\cref{sec:fermionic_sector_benchmark}, and a spin Hamiltonian that can be easily diagonalised for small systems in~\cref{sec:strong_coupling_benchmark}. In those Sections we showed the differences between the variational solutions and the reference energies. In~\cref{tab:app:data_for_benchmarks} we present the individual energies for the free theory and the strong coupling perturbative benchmark for reproducibility (the strong coupling results from~\cref{fig:fermion_sector} are for purely random gauge fields and are thus not physically relevant; although they are done with set seeds and thus can be reproduced in the provided code).

\begin{table}
\begin{tabular*}{\linewidth}{@{\extracolsep{\fill}}cccc@{}}
\toprule
\multicolumn{4}{c}{\textbf{Free Theory}\cellcolor[HTML]{EFEFEF}} \\
\cmidrule(rl){1-4}
$L$ &  $m$ & $E_{\text{exact}}$ & $E_\theta$ \\ \midrule
$4$ & $0.5$ & $-16.944271909999316$ & $-16.94427190999916$ \\
\bottomrule
\end{tabular*}

\vspace{1em}

\begin{tabular*}{\linewidth}{@{\extracolsep{\fill}}ccccccc@{}}
\toprule
\multicolumn{7}{c}{\textbf{Strong Coupling Effective Hamiltonian}\cellcolor[HTML]{EFEFEF}} \\
\cmidrule(rl){1-7}
$L$ & $g^2$ & $t$ & $m$ & $E_{\text{eff}}/L^2$ & $E_\theta/L^2$ & $\mathbbm{v}_\theta$ \\\midrule
$4$ & $20$ & $0.5$ & $1.0$ & $-1.03347$ & $-1.02651 \pm 0.00123$ & $0.00155$\\
$4$ & $20$ & $0.5$ & $0.5$ & $-0.53360$ & $-0.52878 \pm 0.00120$ & $0.00145$\\
$4$ & $20$ & $0.2$ & $1.0$ & $-1.00534$ & $-1.00525 \pm 0.00154$ & $0.00229$\\
$4$ & $20$ & $0.2$ & $0.5$ & $-0.50534$ & $-0.50505 \pm 0.00158$ & $0.00252$\\
$4$ & $20$ & $0.1$ & $1.0$ & $-1.00133$ & $-1.00141 \pm 0.00232$ & $0.00549$\\
$4$ & $20$ & $0.1$ & $0.5$ & $-0.50133$ & $-0.50150 \pm 0.00142$ & $0.00208$\\

\bottomrule
\end{tabular*}
\caption{The reference solutions, $E_{\text{exact}}$ and $E_{\text{eff}}$, along with the final variational energies, $E_\theta$ and variance, $\mathbbm{v}_\theta$, for the data in~\cref{fig:fermion_sector,fig:strong_coupling}.}
\label{tab:app:data_for_benchmarks}
\end{table}

\begin{figure}
    \centering
    \includegraphics{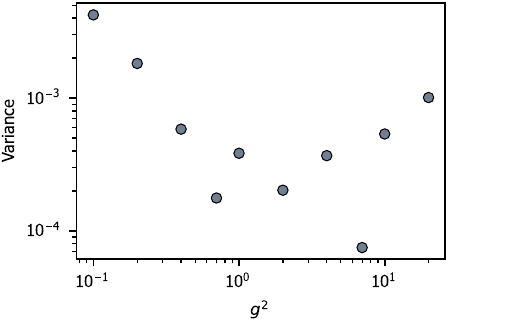}
    \caption{The variance in the local estimator of the energy for each of the ground state wavefunctions presented in~\cref{fig:final_g_sweep}.}
    \label{fig:app:variance}
\end{figure}

In~\cref{sec:intermediate_g} we showed the variational energies found by our ansatz at a range of intermediate couplings. As mentioned in~\cref{sec:VMC}, because we integrate out the fermions, the variance that we can measure on the remaining local estimator is only an underestimate of the total variance; it cannot be used to bound how far a state is from being an eigenstate of the system. Nevertheless, this quantity may still act as a useful proxy for the variance within the same system. In~\cref{fig:app:variance} one can see that this variance is fairly constant across the range of $g^2$ explored in~\cref{sec:intermediate_g}. This suggests that the algorithm is robust across this range. 

\end{document}